\documentclass[twocolumn]{aastex701}
\hypersetup{linkcolor=red,citecolor=blue,filecolor=cyan,urlcolor=magenta}
\newcommand{\twocites}[2]{%
\raisebox{-0.3\height}{%
\begin{tabular}{@{}l@{}}
#1 \\
#2
\end{tabular}}%
}

\usepackage{amsmath}
\usepackage{comment}
\usepackage{physics}
\usepackage{placeins}
\usepackage[dvipsnames]{xcolor}

\shorttitle{Bolometric light curves of Ibn SNe}

\graphicspath{{./}{figures/}}

\begin{document}

\title{Physical Properties of Type Ibn Supernovae and of Their Progenitor Circumstellar Material from Bolometric Light Curve Modeling}

\author[0000-0001-7513-6701]{Tom A. Ben-Ami}
\affiliation{Theoretical Physics III, Center for Electronic Correlations and Magnetism, Institute of Physics, University of Augsburg, D-86135 Augsburg, Germany}
\affiliation{The School of Physics and Astronomy, Tel Aviv University, Tel Aviv 69978, Israel}
\email[show]{tab63@cantab.ac.uk}

\author[0000-0001-7090-4898]{Iair Arcavi}
\affiliation{The School of Physics and Astronomy, Tel Aviv University, Tel Aviv 69978, Israel}
\email{arcavi@gmail.com} 

\begin{abstract}
Type Ibn supernovae (SNe) are a rare class of interacting H-poor SNe, whose progenitor systems have yet to be definitively identified. We construct the bolometric light curves of a sample of well documented Ibn SNe and infer their physical parameters using $^{56}$Ni radioactive-decay and circumstellar material (CSM) interaction models, considering both constant-shell and wind-type CSM profiles. 
We find that the bolometric light curves show homogeneity in their early-time decline rate ($10^{41}$--$10^{42}$\,erg\,s$^{-1}$\,day$^{-1}$) and peak bolometric luminosity ($10^{42}$--$10^{43}$\,erg\,s$^{-1}$), and that the emission cools on similar time scales as that of Type II SNe.
Our model fits show that radioactive decay alone cannot explain the light curves of Ibn SNe, and that CSM interaction is a dominant source of emission. 
We find typical ejecta masses of $\lesssim1M_{\odot}$, typical $^{56}$Ni masses of $\lesssim0.1M_{\odot}$ and typical CSM masses of $\lesssim0.5M_{\odot}$.
Compared to Type Ib/c supernovae, Ibn events show narrower distributions in ejecta and $^{56}$Ni mass, but a broader spread in the ratio of these quantities. 
While individual events clearly prefer either shell or wind CSM profiles, we find no clear global preference for a single CSM density profile across the sample. 
We derive $\gamma$-deposition histories for events with late-time observations, placing Ibn SNe between stripped-envelope and H-rich SNe. 
Pre-peak observations are critical for constraining CSM parameters, while late time measurements and precise explosion time estimates are necessary for constraining the radioactive decay parameters. Such observations for more events will help better characterize Type Ibn SNe, their physics, and their progenitor systems.  
\end{abstract}
\keywords{Supernovae (1668), Core-collapse supernovae (304), Massive Stars (732)}

\section{Introduction} \label{sec:intro}

``Interacting'' supernovae (SNe) are stellar explosions in which a significant part of the emission is powered by the interaction of the ejecta with circumstellar material (CSM). The CSM is typically attributed to mass ejected from the SN progenitor prior to explosion. If the ejecta and CSM are H-rich, the SN is denoted ``Type IIn'' \citep[e.g.][]{schlegel90,filippenko97,Kiewe2012}. Here `n' stands for the `narrow' spectral lines produced by the relatively slowly-moving CSM (which has yet to be accelerated by the SN ejecta) compared to the rapidly moving ejecta. When the ejecta and CSM are H-poor but He-rich, the event is called a ``Type Ibn'' SN \citep[e.g.][]{pastorello2007,Hosseinzadeh_2017}\footnote{Recently, new classes of interacting SNe that are H- and He-poor but C-rich have been dubbed ``Type Icn'' \citep[e.g.][]{Gal-Yam2022,Pellegrino2022} and those that are H-, He-, C- and O-poor but Si-rich have been dubbed ``Type Ien'', leaving a placeholder classification of ``Type Idn'' for events that are H-, He, C-poor but O-rich \citep{Gal-Yam2024}.}. Type Ibn SNe are characterized by H-poor spectra displaying narrow He lines, attributed to the He-rich CSM. 

Type Ibn SNe show puzzling properties which are different than their H-rich analogues. While Type IIn SNe show slowly decaying light curves (likely due to CSM interaction power prolonging the emission), most Type Ibn SNe show a rapid post-peak decline \citep{Hosseinzadeh_2017}. Additionally, Type IIn SNe show varied light-curve shapes \citep{Kiewe2012}, which is expected from varying CSM profiles, while Type Ibn SNe show surprisingly homogeneous light curves \citep{Hosseinzadeh_2017}. 

Pre-explosions outbursts have been observed for a handful of Type Ibn SNe \citep{pastorello2007, strotjohann2021bright}. Based on one such outburst \citep{pastorello2007} in SN\,2006jc, \cite{foley07} and \cite{pastorello2007} postulated that Wolf-Rayet (WR) stars could be Type Ibn SN progenitors. 
PS1-12sk \citep{sanders13}, however, is a Type Ibn that exploded in an elliptical brightest cluster galaxy, with no detected star formation down to the lowest limits observed for the environment of any core-collapse SN \citep{hosseinzadeh19}. 
This event thus raises the question of whether any or at least some Type Ibn SNe originate from non massive stars.
Indeed, the long-lasting precursor activity of SN2023fyq led \cite{dong24} to suggest the progenitor may be a low-mass He star with a compact companion.

With the lack of a clear progenitor picture, and with no direct detections of pregenitors in their quiescent states, some studies have turned to modeling the SN light curves to constrain the explosion, ejecta and CSM properties, and through them the progenitor systems. \cite{vallely18} and \cite{wang21} use the bolometric light curve of the extremely luminous Ibn SN\,ASASSN-14ms to deduce a combined $^{56}$Ni-decay and CSM-interaction power source. \cite{vallely18} infer a CSM mass of $\sim 0.5M_{\odot}$, an ejecta mass of $\sim 4.3M_{\odot}$, and a $^{56}$Ni mass of $0.23M_{\odot}$, while \cite{wang21} prefer a CSM mass of $\sim 1M_{\odot}$, an ejecta mass of $\sim9M_{\odot}$, and a $^{56}$Ni mass of $0.04M_{\odot}$. These differences might be related to the different models and fitting procedures used (while \citealt{vallely18} fit the bolometric light curve and assume a constant-density CSM shell, \citealt{wang21} also fit the temperature evolution and assume a constant-velocity wind CSM profile). For SN\,2019uo, \cite{Gangopadhyay_2020} also find a combined $^{56}$Ni-decay and CSM interaction power source, using the model of \cite{chatzopoulos12}. They infer a CSM mass of $0.73M_\odot$, an ejecta mass of $16.3M_\odot$, and a $^{56}$Ni mass of $0.01M_\odot$, preferring a constant-density CSM shell over a CSM wind profile. The \cite{chatzopoulos12} model was also fit to SN\,2019kbj by \cite{ben-ami2023}, requiring a CSM mass of $0.13M_\odot$, an ejecta mass of $0.76M_\odot$ and a $^{56}$Ni mass of $0.08M_\odot$. These results are quite varied, but since different fitting algorithms and, equally importantly, different priors, were used by the different studies, it is very difficult to compare them quantitatively. 
Recently, \cite{farias2026characterization} modeled the per-band light curves of a sample of 24 Type Ibn SNe. They find that most Ibn SNe have CSM masses of $\sim0.1M_{\odot}$, and ejecta masses of $\sim1.0M_\odot$, with characteristic expansion velocities of $\sim 5000$km/s. 
Finally, based on radiative-transfer simulations, \cite{dessart2022helium} and \cite{wang24nxt}, further postulate that Type Ibn progenitors are $< 4M_\odot$ stars.

Until now, sample studies of SN Ibn light curves focused on photometry in specific bands. The bolometric light curves, which might provide a more complete picture, were so far studied for single events as described above and by \cite{moriya2016circumstellar} for a small sample a decade ago. 
Since then no comprehensive studies have been conducted on the bolometric light curves of Ibn SNe, while the number of events with well-observed light curves has increased.

Here, we collect all published photometric data of Type Ibn SNe, produce bolometric light curves and model them to deduce explosion, ejecta, and CSM constraints in a uniform way. We present the SN sample in Section \ref{sec:samples} and the construction of the bolometric light curves and model fits in Section \ref{sec:methods}. Our results are presented in Section \ref{sec:res}, discussed in Section \ref{sec:disc} and summarized in Section \ref{sec:conc}. 

\section{SN Sample} \label{sec:samples}

\begin{figure}
    \includegraphics[width=\columnwidth]{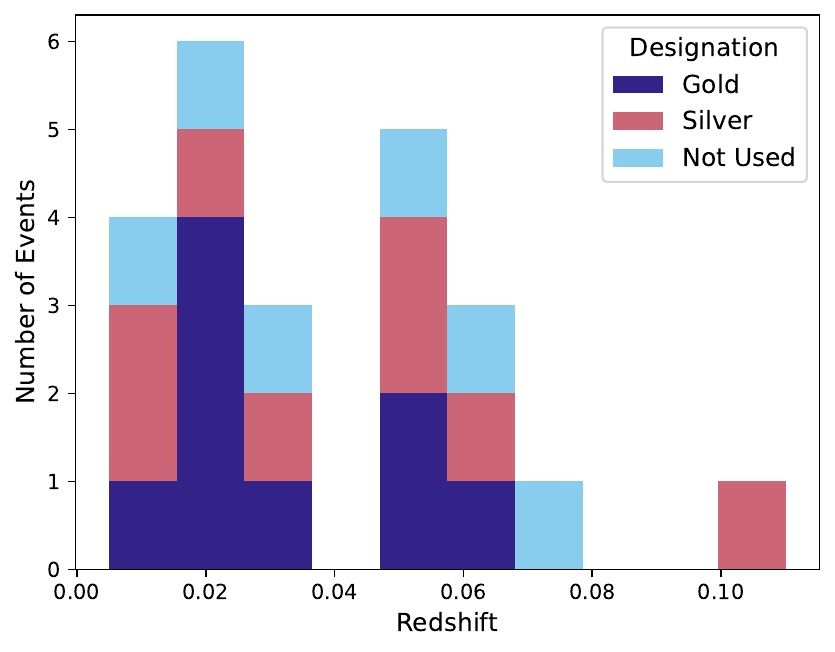}
    \caption{Redshift distribution of the events selected here.}
    \label{fig:redshift}
\end{figure}

We collect all spectroscopically-classified Ibn SNe compiled by \cite{Hosseinzadeh_2017} and published in subsequent works up to 2024. The full sample is listed in Table \ref{tab:samples} and its redshift distribution is presented in Figure \ref{fig:redshift}. 

We use the published photometry to produce a bolometric light curve for each event, which we then model. However, not all events have enough photometric coverage, either in wavelength or in time, to allow for robust bolometric light-curve modeling. In order to obtain a ``bolometric epoch'' for an SN, we require photometry in at least three bands to have been observed within one day of each other. We define `Silver' events as those with at least three bolometric epochs in the first 60 days from peak, and  
`Gold' events as those who fulfill this requirement and in addition have more than ten bolometric epochs up to 100 days after peak, and have at least one bolometric epoch before peak, or at least two bolometric epochs within three days from peak.

We are left with eight Silver and ten Gold events, and discard all events that do not fulfill either of the Gold or Silver criteria. We further focus here only on single-peak events, which are the majority of Type Ibn SNe. A few SNe Ibn show multiply-peaked light curves \citep{dong24, pastorello15a, gorbikov14}, possibly due to the presence of multiple CSM shells \citep{liu18}. We leave these for future work, as their modeling would require a larger number of free parameters. 

We use both the `Silver' and `Gold' events for calculating empirical light curve statistics, and only the `Gold' events for fitting physical models.

\setcounter{table}{0}
\tabletypesize{\scriptsize}
\begin{deluxetable*}{@{}c@{}c@{}c@{}h@{}c@{}c@{}c} \label{tab:samples}
\tablecaption{Type Ibn SNe compiled by \cite{Hosseinzadeh_2017} and in subsequent publications up to 2024.}
\tablehead{
\colhead{Event} & \colhead{Designation} &\colhead{Redshift} & \nocolhead{Host Galaxy} & \colhead{Discovery} & \colhead{Classification} & \colhead{Photometry Source}}
\startdata
SN\,2000er & Not Used & $0.031$ & SAB & \cite{chassagne00} & \cite{pastorello08} & \cite{pastorello08}\\  
SN\,2002ao & Not Used & $0.005134$ & SABc & \cite{02aqdisc} & \cite{pastorello08} & \cite{pastorello08}\\
SN\,2005la\tablenotemark{a} & Not Used & $0.01856$ & faint spiral galaxy & \cite{pastorello08b} & \cite{pastorello08b} & \cite{pastorello08b}\\
SN\,2006jc\tablenotemark{b} & Silver\tablenotemark{h} & $0.005574$ & SBbc & \cite{nakano06} & \twocites{\cite{foley07}}{\cite{pastorello2007}} & \twocites{\cite{pastorello2007}}{\cite{pastorello08}}\\
SN\,2010al & Gold & $0.017155$ & SAB & \cite{pastorello15a} & \cite{pastorello15a} & \cite{pastorello15a}\\
SN\,2011hw\tablenotemark{c} & Silver\tablenotemark{h} & $0.017155$ & Anonymous & \cite{dintinjana11s} & \cite{dintinjana11s} &  \cite{pastorello15a}\\
SN\,2014av & Gold & $0.030154$ & SB & \cite{14avdisc} & \cite{SN14av_class} & \cite{pastorello16}\\
SN\,2014bk & Not Used & $0.0697$ & ? & \cite{14bkdisc} & \cite{pastorello16} & \cite{pastorello16}\\
SN\,2015G & Silver\tablenotemark{h} & $0.005$ & SABbc & \cite{yusa15} & \cite{foley15} & \cite{Hosseinzadeh_2017}\\
SN\,2015U\tablenotemark{d} & Gold & $0.01379$ & SB & \cite{ochner15} & \cite{polshaw14} & \twocites{\cite{Hosseinzadeh_2017}}{\cite{shivvers16}}\\
SN\,2019uo\tablenotemark{e} & Gold & $0.020454$ & SABc &  \cite{2019TNSTR.104....1I} & \cite{Gangopadhyay_2020} & \cite{Gangopadhyay_2020}\\
SN\,2019kbj & Gold & $0.048$ & ? & \cite{tonry19} & \twocites{\cite{burke19}}{\cite{classification}} & \cite{ben-ami2023}\\
SN\,2019wep\tablenotemark{e} & Gold & $0.025$ & ? & \cite{19wepdisc} & \cite{gangopadhyay22} & \cite{gangopadhyay22}\\
SN\,2020nxt & Gold & $0.0218$ & ? & \cite{disc20nxt} & \cite{class20nxt} & \cite{wang23}\\
SN\,2021fao & Gold & $0.008386$ & ? & \cite{disc21foa} & \cite{class21foa} & \twocites{\cite{Reguitti22}}{\cite{gangopadhyay2025sn}}\\
SN\,2023emq & Silver & $0.031$ & $60040$ & \cite{Disc23emq} & \cite{SN23emqclass} & \cite{pursiainen23} \\
ASSASN-14ms\tablenotemark{f} & Gold & $0.0537$ & Anonymous & \twocites{\cite{shappee14}}{\cite{holoien17}} & \cite{vallely18} & \twocites{\cite{wang21}}{\cite{vallely18}}\\ 
ASSASN-15ed & Silver & $0.04866$ & ? & \cite{dist15ed} & \cite{noebauer15} & \cite{pastorello15c} \\
iPTF13beo\tablenotemark{c} & Not Used & $0.091$ & ? & \cite{gorbikov14} & \cite{gorbikov14} & \cite{gorbikov14} \\
iPTF14aki & Gold & $0.064$ & ? & \cite{polshaw14} & \cite{Hosseinzadeh_2017} & \cite{Hosseinzadeh_2017}\\
iPTF15akq & Silver & $0.11$ & ? & \cite{Hosseinzadeh_2017} & \cite{Hosseinzadeh_2017} & \cite{Hosseinzadeh_2017}\\
iPTF15ul & Silver & $0.0657$ & ? & \cite{Hosseinzadeh_2017} & \cite{Hosseinzadeh_2017} & \cite{Hosseinzadeh_2017}\\
PTF11rfh & Not Used & $0.0596$ & ? & \cite{Hosseinzadeh_2017} & \cite{Hosseinzadeh_2017} & \cite{Hosseinzadeh_2017}\\
PS1-12sk & Silver\tablenotemark{g} & $0.05402$ & Elliptical & \cite{sanders13} & \cite{sanders13} & \cite{sanders13}\\
OGLE12-006 & Not Used & $0.057$ & ? & \cite{OGLE12_disc} & \cite{OGLE12_class} & \cite{pastorello15e}\\
\enddata
\tablenotetext{a}{This event is considered a transitional SN between Type IIn and Ibn classifications, due to the presence of narrow $H\alpha$ emission.}
\tablenotetext{b}{An LBV-like outburst was observed at the SN location two years prior to explosion \citep{pastorello2007}.}
\tablenotetext{c}{The light curve of this event has a second peak.}
\tablenotetext{d}{This event is highly reddened compared to other SNe Ibn, with its host galaxy classified as a potential luminous infrared galaxy by \cite{sanders03}.}
\tablenotetext{e}{Early time ``flash spectroscopy'' \citep[e.g.][]{Gal-Yam2014} features seen.}
\tablenotetext{f}{This event has the most luminous peak of all observed SNe Ibn.}
\tablenotetext{g}{This event does not fulfill all of the `Gold' requirements, but is still modeled for reference given its peculiar host galaxy.}
\end{deluxetable*}
\tabletypesize{\normalsize}

\section{Analysis} \label{sec:methods}

\subsection{Producing Bolometric Light Curves}

We correct all photometry for Milky-Way extinction using the \cite{galacticrecal} calibrations of the \cite{galacticsurvey} maps, retrieved via the NASA/IPAC Extragalactic Database (NED)\footnote{\url{https://ned.ipac.caltech.edu/}}. For the ATLAS $c$ and $o$ bands we use extinction data for the $g$ and $r$ bands respectively.

We use the Monte-Carlo Markov Chain (MCMC) method of the \texttt{lightcurve\_fitting} python library \citep{lcfit} to fit for the blackbody radius and temperature at each day of each event. We then use these parameters to calculate the bolometric light curve through the Stefan-Boltzmann law. Each MCMC fit was run with 350 burn-in steps, followed by 500 iterations with 20 walkers. We exclude days with less than three non overlapping bands available and days with only UV measurements available (as the optical data are critical to constraining the blackbody parameters at the relevant temperatures).

\subsection{Bolometric Light Curve Models} \label{subsec:models}

We test two light curve models - one in which the luminosity is powered only by radioactive decay of $^{56}$Ni (denoted the RD model), and one where the luminosity is powered by both radioactive decay and CSM interaction (denoted the RD+CSM model).

\subsubsection{The RD Model}

The radioactive-decay model, proposed by \cite{arnett82} and later generalized by \cite{valenti08}, assumes that the luminosity is powered entirely by the radioactive decay of $^{56}$Ni to $^{56}$Co to $^{56}$Fe. This model additionally assumes a spherically symmetric photosphere expanding linearly with time, a fixed ejecta density distribution with constant opacity, and that all $^{56}$Ni is located at the center of the explosion. We include a $\gamma$-ray leakage factor following \cite{chatzopoulos12}.

The luminosity in this model is given by:
\begin{eqnarray}
L(t) & = & \frac{M_{Ni}}{t_{m}} e^{\frac{t}{t_{m}}} \nonumber \\
     & \times & \left[\left(\epsilon_{Co} - \epsilon_{Ni}\right)\int_{0}^{x} B(z) \,dz + \epsilon_{Co}\int_{0}^{x} C(z)\,dz \right] \nonumber \\
     & \times & \left(1 - e^{{l_\gamma}^{-2}}\right),
\end{eqnarray}
where $\epsilon_{Ni} = 3.90\times 10^9$ erg\, $^{-1}$\,g$^{-1}$, $\epsilon_{Co} = 6.78\times 10^9$ erg\,s$^{-1}$\,g$^{-1}$ are the specific energy generation rates of $^{56}$Ni and $^{56}$Co respectively (following \citealt{sutherland84} and \citealt{cappellaro97}). The luminosity output for each decay is calculated through the integrals with the integrands,
\begin{equation}
B(z) = 2z e^{-2zy + z^2},  \qquad  C(z) = 2z e^{-2zy + 2zs + z^2},
\end{equation}
for $^{56}$Ni and $^{56}$Co respectively. Both integrals are evaluated up to $x = t / t_m$, where $y = t_m / 2\tau_{Ni}$, $s = t_m(\tau_{Co} - \tau_{Ni})/(2\tau_{Co}\tau_{Ni})$, and $\tau_{Ni} = 8.8$ days and $\tau_{Co} = 111.3$ days are the respective decay lifetimes \citep[][]{decayprop}.
% --
\begin{equation}
t_m = \left(\frac{\kappa_{opt}}{\beta c}\right)^{1/2} \left( \frac{20 M_{ej}^2}{3 v_{ej}^2}\right)^{1/4},
\end{equation}
is the light curve time-scale, with $\beta = 13.8$ a constant, and $c$ the speed of light. Lastly,
\begin{equation}
l_\gamma = \frac{3 \kappa_{\gamma} M_{ej}}{4\pi v_{ej}^2}
\end{equation}
is the $\gamma-$ray leakage factor. We set $\kappa_{\gamma}$ to $0.027$\,cm$^{2}$g$^{-1}$ following \cite{swartz95} and \cite{cappellaro97}. The free parameters of the model are the ejecta mass $M_{ej}$, the $^{56}$Ni mass $M_{Ni}$, the ejecta velocity $v_{ej}$ and the optical opacity $\kappa_{opt}$. In addition, the explosion time $t_{exp}$ is a tuning parameter.

\subsubsection{The RD+CSM Model}
Since Type Ibn supernovae are assumed to be strongly interacting with CSM (given their spectral signatures), it is natural to extend the RD model with a CSM interaction term. Here, we use the formulation introduced by \cite{chevalier82} and expanded upon by \cite{chatzopoulos12}. 

This model assumes that at the time of explosion the progenitor is surrounded by a spherically symmetric CSM with density described by:
\begin{equation}
\rho_{CSM} = qr^{-s}.
\end{equation}
We focus on two cases: $s=0$, which corresponds to a constant-density shell, and $s=2$, which corresponds to a CSM created by a constant-velocity mass-loss wind. 

Based on hydrodynamical simulations of \cite{matzner99}, the density profile of the SN ejecta is described by a broken power law, with the break occurring at a normalized radius $x_0$, and with $\delta$ and $n$ denoting the inner and outer ejecta power law indices respectively. The inner ejecta ($r < x_0$) is then described by $\rho_{SN} \propto r^{-\delta}$ while the outer ejecta ($r > x_0$) follows $\rho_{SN} = g^n t^{n-3} r^{-n}$ with
\begin{equation}
g^n = \frac{1}{4\pi (n-\delta)} \frac{\left[ (3-\delta)(n-3)M_{ej}(x_0 v_{ej})^2\right]^{(n-3)/2}}{\left[(3-\delta)(n-3)M_{ej}\right]^{(n-5)/2}},
\end{equation}
where $M_{ej}$ is the total ejecta mass and $v_{ej}$ is the ejecta velocity. 

The CSM-powered emission originates from heating in both a forward shock (FS) with the CSM and a reverse shock (RS) with termination timescales for each:
\begin{equation} \label{eq:tfs}
    \begin{split}
    t_{FS, *} & = \left| \frac{(3-s)q^{(3-n)/(n-s)} [Ag^n]^{(s-3/(n-s)}}{4\pi \beta_F^{3-s}} \right|^{\frac{n-s}{(n-3)(3-s)}}\\
     & \times M_{CSM}^{\frac{n-s}{(n-3)(3-s)}},
    \end{split}
\end{equation}
and
\begin{equation} \label{eq:trs}
    t_{RS, *} = \left[ \frac{v_{ej}}{\beta_R (Ag^n / q)^{\frac{1}{n-s}}} \left( 1 - \frac{(3-n)M_{ej}}{4\pi v_{ej}^{3-n} g^n} \right) \right],
\end{equation}
where $\beta_F, \beta_R$ and $A$ are constants that depend on $s$ and $n$ and are calculated in \cite{chevalier82}, and $M_{CSM}$ is the total CSM mass. 

Following \cite{chatzopoulos12}, we take into consideration radiative diffusion of the shock-generated luminosity. For the forward shock, we assume that the luminosity is the result of interaction only with the optically thick part of the CSM, and replace $M_{CSM}$ with $M_{CSM, th}$ in Equation \ref{eq:tfs}, defined as:
\begin{equation}
    M_{CSM, th} = 4\pi q \int^{r_{ph}}_{r_{in}} r^{2-s} dr,
\end{equation}
where $r_{in}$ is the inner radius of the CSM, and the photospheric radius $r_{ph}$ is the radius at which the optical depth equals $2/3$:
\begin{equation}
    \frac{2}{3} = \kappa_{opt} q \int^{r_{ph}}_{r_{CSM}} r^{-s} dr.
\end{equation}
with $r_{CSM}$ the outer radius of the CSM.
The total CSM mass is given by:
\begin{equation}
    M_{CSM} = 4 \pi q \int^{r_{CSM}}_{r_{in}} r^{2-s} dr.
\end{equation}
We denote the time at which the forward-shock breaks out of the optically thick part of the CSM $t_{FS,BO}$.

Lastly we add the $^{56}$Ni and $^{56}$Co radioactive decays to this model . We assume that radioactive decay luminosity diffuses through the whole mass of $M_{ej} + M_{CSM, th}$.  

This leads to the total luminosity expression given below, with the diffusion timescale through the CSM defined as $t_0 = \kappa_{opt} M_{CSM, th} / \beta c r_{ph}$ and with $\theta(t' - t)$ denoting the Heaviside function, used to express the termination of each shock: 
\begin{equation} \label{eq:rdcdm}
	\begin{split}
	L(t) & = \frac{1}{t_{0}}e^{-\frac{t}{t_{0}}}\int_{0}^{t}e^{\frac{t'}{t_{0}}} [ \frac{2\pi}{(n-s)^3)} g^{n\frac{5-s}{n-s}} q^\frac{n-5}{n-s} (n-3)^2(n-5) \\
	 & \times \beta_F^{(5-s)} A^{\frac{5-s}{n-s}}(t'-t_i)^{\frac{2n+6s-ns-15}{n-s}}\theta(t_{FS, BO} - t') \\
	 & + 2\pi \left ( \frac{Ag^n}{q} \right )^{\frac{5-n}{n-s}} \beta_R^{5-n}g^n \left ( \frac{3-s}{n-s} \right ) \\
	 & \times (t' + t_i)^{\frac{2n+6s-ns-15}{n-s}} \theta(t_{RS,*} - t') ] \\
	 & + \frac{1}{t'_{0}}e^{-\frac{t}{t'_{0}}} \\
	 & \times \int_{0}^{t} e^{\frac{t'}{t'_0}}M_{Ni}\left [ (\epsilon_{Ni} - \epsilon_{Co})e^{-\frac{t'}{t_{Ni}}} + \epsilon_{Co} e^{-\frac{t'}{t_{Co}}} \right ] dt'.
	\end{split}
\end{equation}

This model has nine free physical parameters (in addition to the density power-law indices $n,\ \delta$ and $s$, which we fix): the ejecta velocity $v_{ej}$, the ejecta mass $M_{ej}$, the $^{56}$Ni mass $M_{Ni}$, the CSM mass $M_{CSM}$, the CSM density at its inner radius $\rho_{CSM,in}$, the inner CSM radius $r_{in}$, the kinetic energy conversion efficiency $\epsilon$, the critical normalized radius of the ejecta broken power law $x_0$ and the optical opacity $\kappa_{opt}$. An additional parameter is the time of explosion, $t_{exp}$.

\subsubsection{Fitting Methods}

We fit the RD model using the MCMC algorithm, implemented by the python \texttt{emcee} library \citep{emcee}. For all events, we run 150 burn-in iterations, followed by 5000 iterations with 100 walkers. For the RD+CSM model we use Dynamic Nested Sampling, as implemented by \texttt{Dynesty} \citep{dynesty} in Python, given the larger number of parameters in this model and potentially multimodal posteriors. The fits were run with the \texttt{bolometric\_modelling} library\footnote{\url{https://github.com/Tomariebenami/Bolometric_Modelling}} \citep{bolmod}.

\subsubsection{Priors}
We use priors of either flat or log-flat distributions within physically motivated bounds, as presented in Table \ref{tab:priors}. In addition, $M_{Ni}$ was limited to be below $M_{ej}$. 

\begin{deluxetable*}{ccccc}
\tablecaption{Priors used for fitting the RD and RD+CSM models.} \label{tab:priors}
\tablehead{
 \colhead{Parameter} &  \colhead{Units} & \colhead{Upper Bound}& \colhead{Lower Bound} & \colhead{Distribution}} 
\startdata
 $M_{ej} $ & $ M_{\odot}$ & 20.0 & 0.1 & Log-Uniform\\
 $M_{Ni}$ & $M_{\odot}$ & 10.0 & $10^{-4}$ & Log-Uniform\\
 $M_{CSM} $ & $ M_{\odot}$ & 12.0 & $10^{-4}$ & Log-Uniform\\
 $v_{ej} $ & $ 10^3 \frac{km}{s}$ & 20.0 & 1.0 & Uniform\\
 $\rho_{CSM, in} $ & $ 10^{-12}\frac{g}{cm^{3}}$ & 1.0 & 0.01 & Uniform\\
 $r_{in} $ & $ 10^{14}$\,cm & 20.0 & 0.01 & Uniform\\
 $\epsilon$ & - & 1.0 & 0.1 & Uniform\\
 $x_{0}$ & - & 1.0 & 0.1 & Uniform\\
 $\kappa_{opt} $ & $ \frac{cm^2}{g}$ & 1.0 & 0.01 & Uniform\\
 $t_{exp} $ & days & First Detection & Last Non Detection\tablenotemark{a} & Uniform 
\enddata
\tablenotetext{a}{Assuming that a non-detection limit deeper than the discovery magnitude is available; otherwise, the $t_{exp}$ prior is restricted to 20 days before peak luminosity (based on the longest rise time seen in the \citealt{Hosseinzadeh_2017} Type Ibn SN sample).}
\end{deluxetable*}

Following \cite{Chevalier1981,chevalier82}, we fix $n=7$ throughout. For the CSM parameters we use all four combinations of $s=\{0,2\}$ and $\delta=\{0, 2\}$ based on \cite{chatzopoulos12} and the physical interpretations discussed in Sec \ref{subsec:models}.

\subsection{$\gamma$-ray Deposition Histories}

Regardless of the emission source(s) around peak luminosity, the late-time ($\gtrsim$ months from peak) emission in most SNe is assumed to be powered mainly by the radioactive decay of $^{56}$Ni to $^{56}$Co to $^{56}$Fe. These decays emit $\gamma$-rays and positrons which deposit some of their energy into the ejecta, heating it. As the ejecta expand and cool, this energy is released as electromagnetic emission (mainly in the optical regime), where, for these late epochs, we have:
\begin{equation}
    L(t) = Q_{dep}(t)
\end{equation}
with:
\begin{equation}
    Q_{dep}(t) = Q_{\gamma}(t)f_{dep}(t_{\gamma}, t) + Q_{pos}(t)
\end{equation}
where $Q_\gamma(t)$ and $Q_{pos}(t)$ are the $\gamma$-ray energy and positron energy depositions respectively, and $f_{dep}(t_{\gamma},t)$ is the fraction of $\gamma$-ray energy deposited, with $t_{\gamma}$ representing the $\gamma$-ray escape time \citep{sharon20}. Following \cite{katz13} we can write an energy conservation equation (the so-called ``Katz Integral''): 
\begin{equation}
    \int^t_0 Q_{dep}(t')t'dt' = \int_0^t L(t')'t dt' + \eval{t' E(t')}_{0}^{t}
\end{equation}
where $E(t)$ is the thermal energy of the ejecta. Assuming that this term is small for both early and late times, one can set:
\begin{equation}
    \eval{t' E(t')}_{0}^{t} \rightarrow ET,
\end{equation}
where $ET$ is estimated as the integrated time-weighted luminosity in the case of no $^{56}$Ni contribution \citep{sharon20}.

For this analysis we use only events where at least 7 measurements are in the radioactive decay dominated regime identified via the RD+CSM model fits (by visual inspection of the fits, see below). We find that there are four events where this criterion is met: SN\;2006jc, SN\;2015G, SN\;2014av and SN\;2019wep. The uncertainty of the explosion time is propagated through the MCMC algorithm as a nuisance parameter. 

\section{Results} \label{sec:res}

\begin{figure}
    \includegraphics[width=\columnwidth]{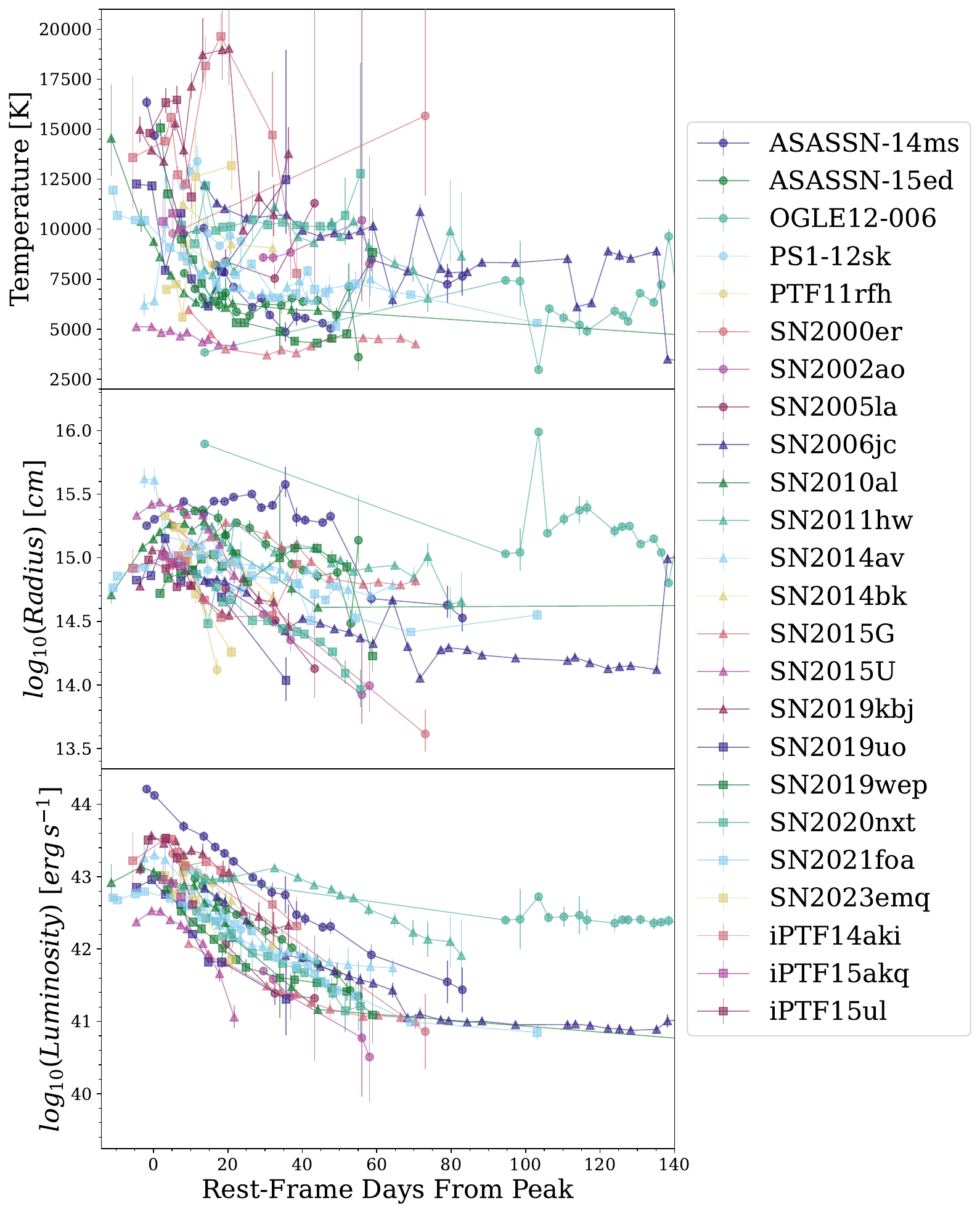}
    \caption{Best-fit blackbody temperature, radius and resulting bolometric luminosity of our sample of Ibn SNe. The data presented here are available as data behind the figure.}
    \label{fig:bol1}
\end{figure}

\begin{figure}
    \includegraphics[width=\columnwidth]{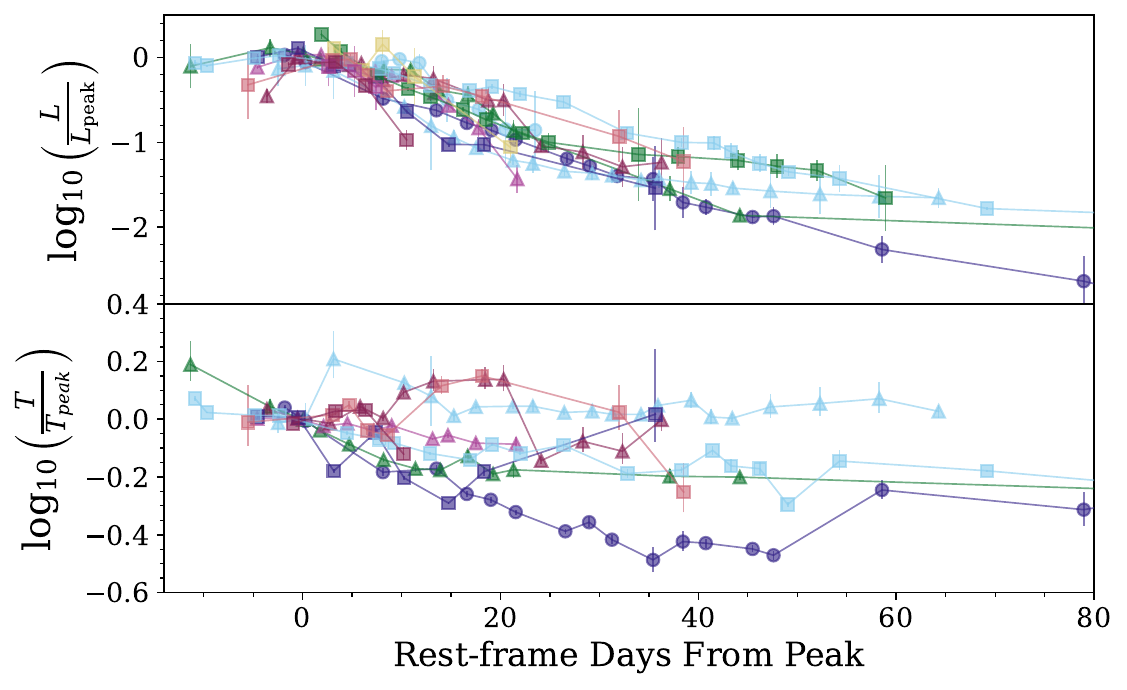}
    \caption{Temperature and bolometric luminosity for our sample of Ibn SNe normalized to their values at peak luminosity. }
    \label{fig:norm_bol}
\end{figure}

The best-fit blackbody temperatures, radii and inferred bolometric luminosities of the events studied here are shown in Figure \ref{fig:bol1}. We plot the bolometric luminosity and temperatures normalized to their values at peak luminosity in Figure \ref{fig:norm_bol}. The bolometric luminosities are normalized using the fitted peak values found below, while the temperature curves are normalized by interpolating the temperature curve at peak luminosity using a spline interpolator.

\subsection{Light Curve Properties}
We estimate the peak bolometric epoch and luminosity for each event using a second order polynomial fit around the peak, remaining consistent with the latest non-detection of each event. For events with data only on the decline, but with a non-detection within 15 days before the first bolometric epoch, we take the first bolometric point as a lower limit on the peak luminosity. Given the relatively recent non-detection limits for these events, the true peak luminosity is likely within a factor of a few at most of the derived lower limit.

\begin{figure}
    \includegraphics[width=0.45\textwidth]{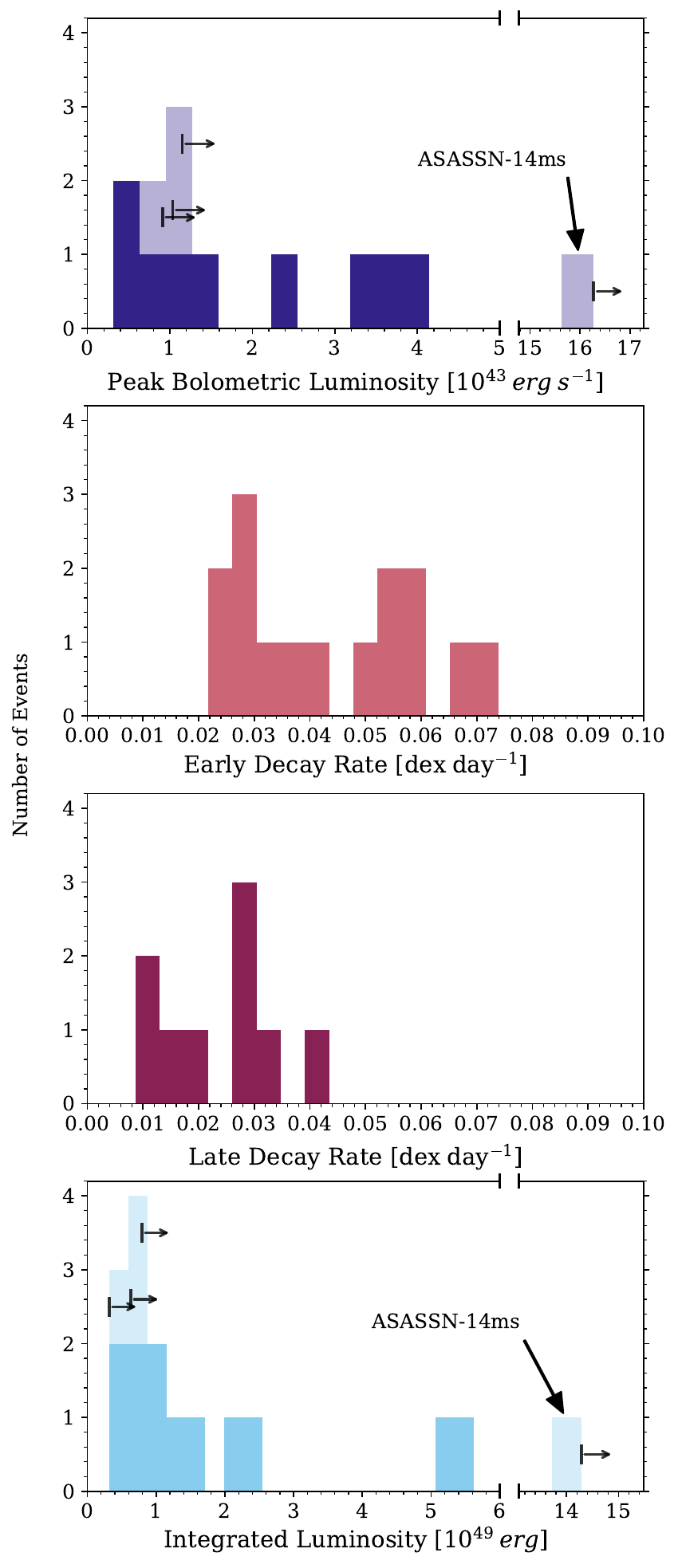}
    \caption{From top: bolometric light curve peak, early decline rate (days 0--20 from peak), late decline rate (days 20--100 from peak), and integrated luminosity (-10--100 days from peak). 
    Transparent segments in the bars and their corresponding arrows indicate lower bounds for events with unresolved peaks. }
    \label{fig:LCstat}
\end{figure}

The peak bolometric luminosities are presented in the top panel of Figure \ref{fig:LCstat} and in Table \ref{tab:LC_Stat}. All events (excluding ASASSN-14ms, which is known to be exceptionally luminous), have peak luminosities in the range $10^{42}$--$10^{43}$\,erg\,s$^{-1}$.

We find the early and late decline rates of the bolometric light curve by fitting a linear function to the bolometric luminosity from peak to 20 rest-frame days post peak, and from 20 to 100 rest-frame days post peak, respectively. The results are shown in the second and third panels from the top in Figure \ref{fig:LCstat} and in Table \ref{tab:LC_Stat}. The early decline rates for all events are in the range $0.02$--$0.07$\,dex\,day$^{-1}$. The mean early-time decline rate is $1.710\pm 0.061\times 10^{42}$\,erg\,s$^{-1}$\,day$^{-1}$, or $0.0435\pm0.0157\, \text{dex\,day}^{-1}$. At later times, the decline rates slow to $10^{39}$--$10^{41}$\,erg\,s$^{-1}$\,day$^{-1}$, or $0.024\pm0.010\, \text{dex\,day}^{-1}$.

\tabletypesize{\scriptsize}
\begin{deluxetable*}{c|hhcchhcccc}[!htb] \label{tab:LC_Stat}
\tablecaption{Bolometric light curve properties for the Silver and Gold samples.}
\tablehead{
\colhead{Event} & \nocolhead{First Det} & \nocolhead{Peak Date} & 
\colhead{Bol. Peak Date} & \colhead{Peak Bol. Luminosity} & \nocolhead{Bol. Decline Slope} & \nocolhead{Late-time Decay} & \colhead{Bol. Decline Slope} & \colhead{Late-time Decay} &  \colhead{Integrated Lum.} & \colhead{Integration Range}\\
 & \nocolhead{(MJD)} & \nocolhead{(MJD)} & \colhead{(MJD)} & \colhead{$(10^{43}$\, erg\,s$^{-1})$} & \nocolhead{$(10^{41}$\,erg\,s$^{-1}$\,d$^{-1})$} & \nocolhead{$(10^{41}$\,erg\,s$^{-1}$\,d$^{-1})$} & \colhead{$($dex\, day$^{-1})$} & \colhead{$($dex\, day$^{-1})$} & \colhead{($10^{49}$\,erg)} & \colhead{(days)}}
\startdata
SN\,2006jc & $-8.20$ & $54008.00$ & $-$ & $-$ & $4.61_{-0.28}^{+0.28}$  & $0.22_{-0.05}^{+0.05}$  & $0.035_{-0.000}^{+0.000}$ & $0.020_{-0.002}^{+0.002}$ & $-$ & $-$ \\
SN\,2010al & $-16.09$ & $55283.80$ & $55284.85_{-0.92}^{+1.09}$  & $1.05_{-0.66}^{+0.07}$  & $4.54_{-0.36}^{+0.36}$  & $-$ & $0.033_{-0.004}^{+0.004}$ & $-$ & $1.670_{-0.090}^{+0.091}$ & $-3.3$\,--\,$44.2$ \\
PS1-12sk & $-22.80$ & $56006.10$ & $56014.16_{-2.69}^{+4.96}$  & $1.33_{-1.20}^{+0.20}$  & $10.88_{-2.63}^{+2.63}$  & $-$ & $0.068_{-0.015}^{+0.015}$ & $-$ & $0.806_{-0.119}^{+0.124}$ & $8.0$\,--\,$23.5$ \\
ASASSN-14ms & $-25.00$ & $57023.35$ & $57021.40_{-2.91}^{+2.19}$  & $\geq$16.27 & $57.97_{-11.72}^{+11.72}$  & $1.88_{-0.48}^{+0.48}$  & $0.042_{-0.003}^{+0.003}$ & $0.028_{-0.002}^{+0.002}$ & $\geq$14.28 & $-1.8$\,--\,$83.0$ \\
SN\,2014av & $-16.79$ & $56770.60$ & $56773.49_{-1.92}^{+0.96}$  & $2.46_{-7.10}^{+0.80}$  & $11.16_{-1.03}^{+1.03}$  & $0.21_{-0.02}^{+0.02}$  & $0.059_{-0.003}^{+0.003}$ & $0.010_{-0.001}^{+0.001}$ & $2.243_{-0.784}^{+0.749}$ & $-2.5$\,--\,$64.3$ \\
iPTF14aki & $-18.53$ & $56764.00$ & $56765.35_{-1.71}^{+1.07}$  & $3.49_{-3.34}^{+0.37}$  & $13.35_{-4.38}^{+4.38}$  & $-$ & $0.028_{-0.008}^{+0.008}$ & $-$ & $5.439_{-0.796}^{+0.831}$ & $-5.5$\,--\,$38.5$ \\
ASASSN-15ed & $-13.32$ & $57086.90$ & $-$ & $-$ & $8.66_{-0.96}^{+0.96}$  & $0.77_{-0.08}^{+0.08}$  & $0.052_{-0.001}^{+0.001}$ & $0.034_{-0.001}^{+0.001}$ & $1.124_{-0.092}^{+0.095}$ & $8.4$\,--\,$55.1$ \\
SN\,2015G & $-65.55$ & $57100.00$ & $-$ & $-$ & $0.55_{-0.11}^{+0.11}$  & $0.05_{-0.01}^{+0.01}$  & $0.027_{-0.004}^{+0.004}$ & $0.012_{-0.001}^{+0.001}$ & $-$ & $-$ \\
SN\,2015U & $-36.51$ & $57071.50$ & $57072.23_{-0.26}^{+0.24}$  & $0.31_{-0.08}^{+0.01}$  & $1.74_{-0.08}^{+0.08}$  & $-$ & $0.051_{-0.005}^{+0.005}$ & $-$ & $0.419_{-0.009}^{+0.009}$ & $-4.6$\,--\,$21.7$ \\
iPTF15akq & $-8.74$ & $57134.00$ & $57137.52_{-1.38}^{+0.94}$  & $\geq$0.91 & $-$ & $-$ & $-$ & $-$ & $\geq$0.32 & $2.6$\,--\,$7.4$ \\
iPTF15ul & $-4.52$ & $57093.90$ & $57097.12_{-0.07}^{+0.08}$  & $3.86_{-2.31}^{+0.23}$  & $-$ & $-$ & $-$ & $-$ & $2.436_{-0.231}^{+0.220}$ & $-1.4$\,--\,$10.5$ \\
SN\,2019kbj & $-5.51$ & $58670.10$ & $58673.09_{-0.17}^{+0.19}$  & $3.67_{-1.08}^{+0.11}$  & $11.24_{-2.74}^{+2.74}$  & $5.01_{-2.30}^{+2.30}$  & $0.025_{-0.006}^{+0.006}$ & $0.042_{-0.015}^{+0.015}$ & $5.300_{-0.396}^{+0.397}$ & $-3.6$\,--\,$36.3$ \\
SN\,2019uo & $-12.00$ & $58508.15$ & $58508.25_{-0.12}^{+0.19}$  & $0.70_{-0.25}^{+0.02}$  & $3.56_{-0.72}^{+0.72}$  & $-$ & $0.070_{-0.011}^{+0.011}$ & $-$ & $0.902_{-0.041}^{+0.040}$ & $-4.5$\,--\,$35.6$ \\
SN\,2019wep & $-16.50$ & $58828.50$ & $58828.28_{-0.77}^{+1.25}$  & $\geq$1.03 & $4.97_{-1.06}^{+1.06}$  & $0.14_{-0.02}^{+0.02}$  & $0.058_{-0.004}^{+0.004}$ & $0.017_{-0.002}^{+0.002}$ & $\geq$0.63 & $1.9$\,--\,$58.9$ \\
SN\,2020nxt & $-8.16$ & $59038.76$ & $-$ & $-$ & $4.31_{-0.91}^{+0.91}$  & $0.37_{-0.05}^{+0.05}$  & $0.053_{-0.007}^{+0.007}$ & $0.030_{-0.002}^{+0.002}$ & $0.534_{-0.024}^{+0.025}$ & $7.7$\,--\,$55.6$ \\
SN\,2021foa & $-23.35$ & $59301.80$ & $59300.13_{-0.40}^{+0.41}$  & $0.59_{-0.19}^{+0.02}$  & $1.80_{-0.32}^{+0.32}$  & $0.42_{-0.09}^{+0.09}$  & $0.022_{-0.004}^{+0.004}$ & $0.029_{-0.002}^{+0.002}$ & $1.424_{-0.039}^{+0.040}$ & $-9.7$\,--\,$69.2$ \\
SN\,2023emq & $-7.40$ & $60040.00$ & $60042.39_{-0.78}^{+1.05}$  & $\geq$1.15 & $4.81_{-5.96}^{+5.96}$  & $-$ & $0.030_{-0.032}^{+0.032}$ & $-$ & $\geq$0.79 & $3.2$\,--\,$21.0$ \\
\enddata
\end{deluxetable*}
\tabletypesize{\normalsize}

We integrate the luminosity of each event across all available data between 10 rest-frame days before peak and 100 rest-frame days after peak using numerical integration based on the trapezoidal rule. The results are shown in the bottom panel of Figure \ref{fig:LCstat} and in Table \ref{tab:LC_Stat}.
Error bounds for the integrated luminosity are estimated using MC resampling
of the bolometric points within their uncertainties, using a half-Gaussian distribution for each direction of each uncertainty.

This is an estimate of the total energy emitted by the event. As expected, ASASSN-14ms shows a $\sim\times10$ higher emitted energy compared to other events, which all have an integrated luminosity on the order of $10^{48}$--$10^{49}$\,erg.

\subsection{Light Curve Modeling} \label{sec:lmod}

\subsubsection{RD Model} 

This model, which attributes all of the emission to radioactive decay, produces unphysical results for many events. Namely, the fit prefers models with $M_{Ni} > M_{ej}$ when unrestricted. When a restriction of $M_{Ni} < M_{ej}$ is placed, the fit prefers models with $M_{Ni} \approx M_{ej}$ and $v_{ej}$ of order 50,000\,km\,s$^{-1}$ (velocities not supported by the spectra of these events). The inferred parameters (i.e. the median of each posterior) from the MCMC analysis for all Ibn events are presented in Table \ref{tab:RD_p} in Appendix \ref{apend:post}. These results indicate that $^{56}$Ni radioactive decay alone cannot account for the observed luminosity of Ibn SNe, and that an additional energy source (very likely CSM interaction) is required.  

\subsubsection{RD+CSM Model}

The RD+CSM model produces physical $M_{Ni} < M_{ej}$ values and $v_{ej}$ values in the 5000-20,000\,km\,s$^{-1}$ range, more consistent with spectrally inferred ejecta velocities. The inferred parameters for the RD+CSM model fits are presented in Table \ref{tab:RDCSM_p} and the posterior distributions are presented in Figures \ref{fig:ccp_00}-\ref{fig:ccp_22} in Appendix \ref{apend:corner}. 

\begin{longrotatetable}
\tabletypesize{\scriptsize}
\begin{deluxetable*}{@{}c|@{}c@{}c|@{}c@{}c@{}c@{}c@{}c@{}c@{}c@{}c@{}c@{}c|@{}c}
\tablecaption{Best fit parameters for the RD+CSM model. Uncertainties correspond to the 14th and 84th percentiles of the posterior distribution.} \label{tab:RDCSM_p}
\tablehead{
\colhead{Event} & \colhead{$s$} & \colhead{$\delta$} & \colhead{$v_{ej}$} & \colhead{$M_{ej}$} & \colhead{$M_{Ni}$} & \colhead{$M_{CSM}$} & \colhead{$\rho_{CSM, in}$} & \colhead{$r_{in}$} & \colhead{$\epsilon$} & \colhead{$x_{0}$} & \colhead{$\kappa_{opt}$} & \colhead{$t_{0}$} & \colhead{$\dot{M}$}\\
& &  & \colhead{($10^3$km\,s$^{-1}$)} & \colhead{($M_{\odot}$)} & \colhead{($M_{\odot}$)} & \colhead{($M_{\odot}$)} & \colhead{($10^{-12}$g\,cm$^{-3}$)} & \colhead{($10^{14}$\,cm)} &  &  & \colhead{(cm$^2$\,g$^{-1}$)} & \colhead{(days)} & \colhead{($M_{\odot}$\,yr$^{-1}$)}} 
\startdata
ASASSN-14ms  & $0$ & $0$ & $17.81_{-2.82}^{+1.57}$ & $0.24_{-0.14}^{+0.48}$ & $0.048_{-0.011}^{+0.011}$ & $0.55_{-0.28}^{+0.67}$ & $0.67_{-0.54}^{+2.15}$ & $11.14_{-7.44}^{+5.89}$ & $0.78_{-0.29}^{+0.16}$ & $0.887_{-0.133}^{+0.079}$ & $0.40_{-0.21}^{+0.38}$ & $-14.70_{-8.52}^{+5.92}$ & $31.36_{-28.38}^{+28.38}$  \\
& & $2$ & $18.26_{-2.47}^{+1.28}$ & $0.40_{-0.23}^{+0.70}$ & $0.046_{-0.010}^{+0.011}$ & $0.51_{-0.24}^{+0.58}$ & $0.79_{-0.60}^{+2.06}$ & $9.81_{-6.81}^{+7.07}$ & $0.80_{-0.19}^{+0.14}$ & $0.890_{-0.156}^{+0.079}$ & $0.39_{-0.20}^{+0.32}$ & $-15.19_{-6.84}^{+5.43}$ & $29.47_{-26.67}^{+26.67}$  \\
 & $2$ & $0$ & $14.29_{-3.59}^{+3.53}$ & $0.089_{-0.038}^{+0.156}$ & $0.035_{-0.017}^{+0.015}$ & $0.79_{-0.37}^{+0.80}$ & $0.23_{-0.16}^{+0.69}$ & $10.55_{-6.09}^{+5.18}$ & $0.66_{-0.27}^{+0.24}$ & $0.77_{-0.21}^{+0.16}$ & $0.44_{-0.26}^{+0.35}$ & $-14.17_{-8.48}^{+7.26}$ & $12.07_{-10.92}^{+10.92}$  \\
& & $2$ & $16.35_{-4.06}^{+2.40}$ & $0.090_{-0.039}^{+0.255}$ & $0.035_{-0.013}^{+0.013}$ & $0.63_{-0.30}^{+0.70}$ & $0.26_{-0.20}^{+1.09}$ & $8.12_{-5.37}^{+7.90}$ & $0.69_{-0.33}^{+0.20}$ & $0.78_{-0.23}^{+0.15}$ & $0.53_{-0.30}^{+0.34}$ & $-13.63_{-6.90}^{+6.73}$ & $12.13_{-10.97}^{+10.97}$  \\ \hline
ASASSN-15ed  & $0$ & $0$ & $14.63_{-4.16}^{+3.50}$ & $0.072_{-0.032}^{+0.086}$ & $0.0307_{-0.0055}^{+0.0058}$ & $0.28_{-0.16}^{+0.24}$ & $1.09_{-0.78}^{+2.15}$ & $9.42_{-6.65}^{+6.80}$ & $0.59_{-0.29}^{+0.27}$ & $0.71_{-0.23}^{+0.19}$ & $0.62_{-0.29}^{+0.26}$ & $-7.34_{-5.29}^{+5.30}$ & $30.63_{-27.71}^{+27.71}$  \\
& & $2$ & $16.14_{-3.97}^{+2.72}$ & $0.070_{-0.031}^{+0.111}$ & $0.0303_{-0.0055}^{+0.0057}$ & $0.25_{-0.14}^{+0.18}$ & $1.30_{-0.97}^{+2.02}$ & $7.57_{-5.26}^{+7.09}$ & $0.67_{-0.29}^{+0.23}$ & $0.77_{-0.21}^{+0.16}$ & $0.65_{-0.28}^{+0.23}$ & $-7.77_{-4.84}^{+5.10}$ & $25.48_{-23.06}^{+23.06}$  \\
 & $2$ & $0$ & $13.66_{-5.20}^{+4.20}$ & $0.079_{-0.039}^{+0.088}$ & $0.0260_{-0.0090}^{+0.0069}$ & $0.32_{-0.18}^{+0.33}$ & $0.58_{-0.41}^{+1.20}$ & $11.39_{-5.34}^{+5.40}$ & $0.60_{-0.29}^{+0.27}$ & $0.63_{-0.25}^{+0.22}$ & $0.63_{-0.35}^{+0.27}$ & $-1.60_{-8.75}^{+5.62}$ & $25.53_{-23.10}^{+23.10}$  \\
& & $2$ & $15.49_{-5.13}^{+3.19}$ & $0.080_{-0.036}^{+0.082}$ & $0.0255_{-0.0084}^{+0.0063}$ & $0.26_{-0.12}^{+0.20}$ & $0.53_{-0.38}^{+1.93}$ & $9.29_{-4.49}^{+7.52}$ & $0.74_{-0.31}^{+0.18}$ & $0.68_{-0.23}^{+0.21}$ & $0.66_{-0.28}^{+0.21}$ & $-4.83_{-6.79}^{+7.71}$ & $23.65_{-21.40}^{+21.40}$  \\ \hline
iPTF14aki  & $0$ & $0$ & $13.36_{-3.46}^{+3.49}$ & $0.44_{-0.15}^{+0.28}$ & $0.208_{-0.043}^{+0.042}$ & $0.128_{-0.044}^{+0.072}$ & $0.076_{-0.062}^{+0.358}$ & $14.95_{-3.89}^{+3.45}$ & $0.64_{-0.47}^{+0.24}$ & $0.49_{-0.18}^{+0.32}$ & $0.30_{-0.14}^{+0.21}$ & $-6.77_{-1.18}^{+0.68}$ & $9.55_{-8.64}^{+8.64}$  \\
& & $2$ & $13.67_{-4.00}^{+4.05}$ & $0.285_{-0.057}^{+0.115}$ & $0.218_{-0.047}^{+0.045}$ & $0.075_{-0.019}^{+0.037}$ & $0.037_{-0.019}^{+0.053}$ & $15.90_{-7.53}^{+2.93}$ & $0.62_{-0.22}^{+0.21}$ & $0.63_{-0.16}^{+0.25}$ & $0.45_{-0.20}^{+0.26}$ & $-6.55_{-0.84}^{+0.54}$ & $2.72_{-2.46}^{+2.46}$  \\
 & $2$ & $0$ & $4.21_{-1.35}^{+13.34}$ & $0.79_{-0.23}^{+0.43}$ & $0.483_{-0.090}^{+0.062}$ & $0.134_{-0.123}^{+0.071}$ & $0.0160_{-0.0046}^{+2.5260}$ & $16.78_{-2.29}^{+1.74}$ & $0.81_{-0.41}^{+0.14}$ & $0.57_{-0.36}^{+0.33}$ & $0.34_{-0.12}^{+0.22}$ & $-6.41_{-1.19}^{+0.60}$ & $38.98_{-35.27}^{+35.27}$  \\
& & $2$ & $17.53_{-2.41}^{+1.57}$ & $1.02_{-0.19}^{+0.17}$ & $0.490_{-0.024}^{+0.030}$ & $0.00129_{-0.00070}^{+0.01691}$ & $4.05_{-1.08}^{+0.64}$ & $18.69_{-1.64}^{+0.94}$ & $0.66_{-0.13}^{+0.14}$ & $0.882_{-0.130}^{+0.078}$ & $0.214_{-0.048}^{+0.052}$ & $-7.64_{-1.38}^{+0.96}$ & $248.40_{-224.74}^{+224.74}$  \\ \hline
PS1-12sk  & $0$ & $0$ & $13.46_{-5.21}^{+4.30}$ & $0.111_{-0.076}^{+0.251}$ & $0.029_{-0.022}^{+0.088}$ & $0.0096_{-0.0093}^{+0.1149}$ & $0.26_{-0.24}^{+1.72}$ & $11.37_{-6.59}^{+6.13}$ & $0.60_{-0.29}^{+0.30}$ & $0.56_{-0.23}^{+0.27}$ & $0.49_{-0.23}^{+0.32}$ & $3.90_{-6.00}^{+2.29}$ & $22.10_{-19.99}^{+19.99}$  \\
& & $2$ & $14.68_{-4.99}^{+3.64}$ & $0.097_{-0.063}^{+0.215}$ & $0.024_{-0.017}^{+0.079}$ & $0.014_{-0.013}^{+0.124}$ & $0.27_{-0.24}^{+1.57}$ & $12.00_{-6.98}^{+5.08}$ & $0.57_{-0.29}^{+0.29}$ & $0.63_{-0.19}^{+0.26}$ & $0.55_{-0.30}^{+0.33}$ & $4.15_{-3.52}^{+2.10}$ & $21.60_{-19.54}^{+19.54}$  \\
 & $2$ & $0$ & $7.87_{-3.70}^{+6.39}$ & $0.11_{-0.10}^{+0.51}$ & $0.062_{-0.059}^{+0.039}$ & $0.16_{-0.14}^{+0.21}$ & $0.046_{-0.027}^{+0.207}$ & $10.47_{-5.00}^{+6.23}$ & $0.61_{-0.30}^{+0.25}$ & $0.36_{-0.19}^{+0.38}$ & $0.46_{-0.29}^{+0.34}$ & $3.77_{-1.91}^{+2.28}$ & $5.63_{-5.09}^{+5.09}$  \\
& & $2$ & $10.79_{-4.88}^{+5.03}$ & $0.026_{-0.021}^{+0.146}$ & $0.0098_{-0.0083}^{+0.0899}$ & $0.18_{-0.13}^{+0.24}$ & $0.087_{-0.066}^{+0.322}$ & $12.24_{-8.68}^{+5.71}$ & $0.53_{-0.31}^{+0.32}$ & $0.49_{-0.27}^{+0.24}$ & $0.49_{-0.32}^{+0.33}$ & $3.32_{-1.90}^{+2.31}$ & $6.84_{-6.19}^{+6.19}$  \\ \hline
SN2006jc  & $0$ & $0$ & $14.02_{-4.44}^{+4.15}$ & $0.040_{-0.022}^{+0.074}$ & $0.01167_{-0.00110}^{+0.00062}$ & $0.28_{-0.13}^{+0.19}$ & $1.45_{-1.07}^{+2.17}$ & $8.25_{-5.60}^{+5.59}$ & $0.51_{-0.25}^{+0.32}$ & $0.71_{-0.26}^{+0.20}$ & $0.70_{-0.31}^{+0.23}$ & $-4.43_{-3.90}^{+6.58}$ & $28.52_{-25.80}^{+25.80}$  \\
& & $2$ & $15.18_{-4.08}^{+3.29}$ & $0.028_{-0.013}^{+0.042}$ & $0.01167_{-0.00084}^{+0.00066}$ & $0.25_{-0.13}^{+0.19}$ & $1.36_{-1.02}^{+2.04}$ & $6.47_{-4.66}^{+7.41}$ & $0.60_{-0.24}^{+0.24}$ & $0.78_{-0.21}^{+0.16}$ & $0.71_{-0.28}^{+0.21}$ & $-4.54_{-3.99}^{+6.23}$ & $21.57_{-19.52}^{+19.52}$  \\
 & $2$ & $0$ & $15.17_{-2.75}^{+3.19}$ & $0.059_{-0.011}^{+0.035}$ & $0.01297_{-0.00068}^{+0.00058}$ & $0.093_{-0.016}^{+0.162}$ & $1.39_{-1.24}^{+0.62}$ & $4.20_{-1.00}^{+10.33}$ & $0.71_{-0.25}^{+0.12}$ & $0.857_{-0.122}^{+0.095}$ & $0.66_{-0.13}^{+0.19}$ & $-4.03_{-1.87}^{+5.27}$ & $13.42_{-12.14}^{+12.14}$  \\
& & $2$ & $14.89_{-2.29}^{+2.20}$ & $0.139_{-0.036}^{+0.044}$ & $0.01311_{-0.00055}^{+0.00057}$ & $0.33_{-0.11}^{+0.14}$ & $0.30_{-0.10}^{+0.15}$ & $15.45_{-2.70}^{+2.30}$ & $0.78_{-0.14}^{+0.14}$ & $0.682_{-0.100}^{+0.139}$ & $0.58_{-0.14}^{+0.19}$ & $-3.60_{-3.23}^{+2.82}$ & $15.89_{-14.38}^{+14.38}$  \\ \hline
SN2010al  & $0$ & $0$ & $10.74_{-3.99}^{+6.45}$ & $0.49_{-0.20}^{+0.28}$ & $0.0054_{-0.0027}^{+0.0025}$ & $0.201_{-0.080}^{+0.095}$ & $0.35_{-0.18}^{+0.63}$ & $4.66_{-3.44}^{+4.33}$ & $0.44_{-0.15}^{+0.37}$ & $0.41_{-0.13}^{+0.39}$ & $0.55_{-0.21}^{+0.34}$ & $-14.77_{-1.22}^{+1.29}$ & $4.42_{-4.00}^{+4.00}$  \\
& & $2$ & $10.57_{-2.72}^{+5.72}$ & $0.44_{-0.12}^{+0.17}$ & $0.0054_{-0.0026}^{+0.0024}$ & $0.169_{-0.054}^{+0.095}$ & $0.43_{-0.25}^{+0.56}$ & $6.99_{-4.32}^{+5.07}$ & $0.80_{-0.51}^{+0.15}$ & $0.56_{-0.27}^{+0.29}$ & $0.69_{-0.19}^{+0.19}$ & $-14.39_{-1.84}^{+1.32}$ & $7.60_{-6.88}^{+6.88}$  \\
 & $2$ & $0$ & $17.14_{-3.39}^{+2.12}$ & $0.025_{-0.011}^{+0.018}$ & $0.0105_{-0.0028}^{+0.0023}$ & $0.265_{-0.050}^{+0.119}$ & $2.25_{-1.00}^{+1.36}$ & $1.26_{-0.28}^{+0.42}$ & $0.68_{-0.50}^{+0.21}$ & $0.203_{-0.087}^{+0.142}$ & $0.66_{-0.13}^{+0.11}$ & $-14.43_{-1.08}^{+1.14}$ & $0.92_{-0.84}^{+0.84}$  \\
& & $2$ & $17.02_{-2.25}^{+1.72}$ & $0.0167_{-0.0047}^{+0.0097}$ & $0.0113_{-0.0027}^{+0.0023}$ & $0.47_{-0.13}^{+0.12}$ & $2.19_{-0.94}^{+1.32}$ & $1.51_{-0.27}^{+0.32}$ & $0.196_{-0.073}^{+0.159}$ & $0.339_{-0.069}^{+0.075}$ & $0.46_{-0.13}^{+0.18}$ & $-14.15_{-3.18}^{+1.02}$ & $1.21_{-1.09}^{+1.09}$  \\ \hline
SN2011hw  & $0$ & $0$ & $15.56_{-3.65}^{+3.03}$ & $0.0092_{-0.0064}^{+0.0184}$ & $0.0021_{-0.0016}^{+0.0059}$ & $1.91_{-0.84}^{+1.09}$ & $0.38_{-0.29}^{+0.65}$ & $13.46_{-6.87}^{+4.57}$ & $0.73_{-0.24}^{+0.18}$ & $0.79_{-0.18}^{+0.13}$ & $0.32_{-0.14}^{+0.36}$ & $-8.42_{-3.05}^{+3.03}$ & $24.03_{-21.74}^{+21.74}$  \\
& & $2$ & $15.58_{-3.63}^{+2.84}$ & $0.015_{-0.011}^{+0.023}$ & $0.0036_{-0.0027}^{+0.0070}$ & $1.59_{-0.63}^{+1.69}$ & $0.30_{-0.21}^{+1.18}$ & $13.81_{-7.00}^{+4.46}$ & $0.77_{-0.23}^{+0.16}$ & $0.82_{-0.15}^{+0.12}$ & $0.37_{-0.20}^{+0.38}$ & $-7.77_{-3.24}^{+2.92}$ & $29.11_{-26.34}^{+26.34}$  \\
 & $2$ & $0$ & $3.51_{-0.48}^{+0.64}$ & $0.054_{-0.033}^{+0.101}$ & $0.0115_{-0.0070}^{+0.0129}$ & $1.94_{-0.37}^{+0.55}$ & $0.071_{-0.020}^{+0.038}$ & $17.03_{-2.68}^{+1.94}$ & $0.78_{-0.14}^{+0.14}$ & $0.81_{-0.15}^{+0.14}$ & $0.59_{-0.14}^{+0.14}$ & $-8.32_{-2.80}^{+2.38}$ & $5.08_{-4.60}^{+4.60}$  \\
& & $2$ & $5.58_{-1.32}^{+4.14}$ & $0.029_{-0.024}^{+0.085}$ & $0.0101_{-0.0079}^{+0.0177}$ & $1.64_{-0.37}^{+0.87}$ & $0.077_{-0.018}^{+0.066}$ & $14.29_{-2.33}^{+1.87}$ & $0.54_{-0.20}^{+0.29}$ & $0.75_{-0.18}^{+0.19}$ & $0.68_{-0.25}^{+0.16}$ & $-5.57_{-2.66}^{+2.04}$ & $4.68_{-4.24}^{+4.24}$  \\ \hline
SN2014av  & $0$ & $0$ & $13.38_{-5.17}^{+4.51}$ & $0.142_{-0.049}^{+0.142}$ & $0.0752_{-0.0108}^{+0.0069}$ & $0.139_{-0.066}^{+0.115}$ & $0.30_{-0.23}^{+1.05}$ & $12.05_{-7.74}^{+5.39}$ & $0.57_{-0.30}^{+0.31}$ & $0.55_{-0.22}^{+0.29}$ & $0.62_{-0.29}^{+0.26}$ & $-7.55_{-4.53}^{+2.30}$ & $18.77_{-16.99}^{+16.99}$  \\
& & $2$ & $13.57_{-4.23}^{+4.01}$ & $0.157_{-0.058}^{+0.127}$ & $0.0743_{-0.0129}^{+0.0089}$ & $0.121_{-0.063}^{+0.142}$ & $0.31_{-0.24}^{+0.79}$ & $8.91_{-6.70}^{+7.03}$ & $0.57_{-0.27}^{+0.28}$ & $0.62_{-0.20}^{+0.25}$ & $0.62_{-0.32}^{+0.27}$ & $-7.90_{-5.03}^{+2.72}$ & $11.00_{-9.95}^{+9.95}$  \\
 & $2$ & $0$ & $9.65_{-5.19}^{+7.34}$ & $0.167_{-0.074}^{+0.209}$ & $0.0793_{-0.0165}^{+0.0068}$ & $0.27_{-0.17}^{+0.17}$ & $0.105_{-0.086}^{+1.929}$ & $10.85_{-6.13}^{+6.33}$ & $0.54_{-0.27}^{+0.37}$ & $0.42_{-0.21}^{+0.36}$ & $0.61_{-0.32}^{+0.25}$ & $-7.43_{-5.02}^{+2.77}$ & $19.32_{-17.48}^{+17.48}$  \\
& & $2$ & $8.21_{-3.08}^{+5.57}$ & $0.122_{-0.033}^{+0.153}$ & $0.0799_{-0.0045}^{+0.0058}$ & $0.27_{-0.11}^{+0.37}$ & $0.105_{-0.084}^{+0.268}$ & $10.34_{-6.43}^{+5.82}$ & $0.57_{-0.26}^{+0.27}$ & $0.42_{-0.22}^{+0.23}$ & $0.45_{-0.27}^{+0.41}$ & $-7.54_{-5.07}^{+2.49}$ & $4.54_{-4.11}^{+4.11}$  \\ \hline
SN2015G  & $0$ & $0$ & $9.39_{-2.66}^{+5.55}$ & $0.0212_{-0.0044}^{+0.0106}$ & $0.01450_{-0.00048}^{+0.00058}$ & $0.0030_{-0.0025}^{+0.0057}$ & $0.031_{-0.015}^{+0.079}$ & $7.34_{-5.50}^{+4.06}$ & $0.61_{-0.21}^{+0.23}$ & $0.33_{-0.15}^{+0.15}$ & $0.42_{-0.18}^{+0.18}$ & $6.43_{-1.22}^{+0.75}$ & $2.21_{-2.00}^{+2.00}$  \\
& & $2$ & $7.32_{-1.92}^{+5.59}$ & $0.0194_{-0.0031}^{+0.0111}$ & $0.01453_{-0.00044}^{+0.00047}$ & $0.00034_{-0.00020}^{+0.00306}$ & $0.030_{-0.015}^{+0.033}$ & $8.58_{-2.87}^{+3.16}$ & $0.62_{-0.27}^{+0.24}$ & $0.45_{-0.18}^{+0.19}$ & $0.34_{-0.15}^{+0.27}$ & $6.80_{-0.70}^{+0.66}$ & $1.21_{-1.10}^{+1.10}$  \\
 & $2$ & $0$ & $14.35_{-8.43}^{+2.77}$ & $0.030_{-0.012}^{+0.015}$ & $0.01395_{-0.00097}^{+0.00197}$ & $0.38_{-0.11}^{+0.41}$ & $2.09_{-1.73}^{+1.45}$ & $16.00_{-8.81}^{+2.35}$ & $0.82_{-0.58}^{+0.12}$ & $0.56_{-0.17}^{+0.22}$ & $0.80_{-0.50}^{+0.15}$ & $-17.28_{-16.27}^{+13.39}$ & $79.45_{-71.88}^{+71.88}$  \\
& & $2$ & $12.09_{-4.73}^{+4.98}$ & $0.031_{-0.012}^{+0.036}$ & $0.0148_{-0.0021}^{+0.0021}$ & $0.44_{-0.22}^{+0.49}$ & $0.74_{-0.60}^{+1.97}$ & $9.99_{-4.51}^{+5.38}$ & $0.57_{-0.25}^{+0.25}$ & $0.53_{-0.24}^{+0.27}$ & $0.61_{-0.31}^{+0.23}$ & $-24.01_{-24.21}^{+21.70}$ & $27.70_{-25.06}^{+25.06}$  \\ \hline
SN2015U  & $0$ & $0$ & $9.16_{-2.67}^{+6.43}$ & $0.096_{-0.084}^{+0.082}$ & $0.00063_{-0.00043}^{+0.01050}$ & $0.079_{-0.012}^{+0.038}$ & $0.35_{-0.30}^{+0.60}$ & $5.85_{-5.76}^{+7.38}$ & $0.60_{-0.26}^{+0.23}$ & $0.452_{-0.093}^{+0.067}$ & $0.83_{-0.48}^{+0.13}$ & $-8.69_{-0.37}^{+2.50}$ & $3.78_{-3.42}^{+3.42}$  \\
& & $2$ & $13.16_{-5.01}^{+5.72}$ & $0.0193_{-0.0061}^{+0.1108}$ & $0.0109_{-0.0106}^{+0.0012}$ & $0.092_{-0.015}^{+0.035}$ & $0.25_{-0.12}^{+0.13}$ & $0.30_{-0.24}^{+7.42}$ & $0.51_{-0.10}^{+0.12}$ & $0.51_{-0.20}^{+0.12}$ & $0.26_{-0.11}^{+0.59}$ & $-6.37_{-2.57}^{+0.19}$ & $0.97_{-0.88}^{+0.88}$  \\
 & $2$ & $0$ & $14.93_{-1.98}^{+1.82}$ & $0.0049_{-0.0029}^{+0.0060}$ & $0.00133_{-0.00092}^{+0.00200}$ & $0.073_{-0.010}^{+0.012}$ & $2.60_{-0.87}^{+1.08}$ & $0.786_{-0.075}^{+0.110}$ & $0.51_{-0.17}^{+0.14}$ & $0.184_{-0.024}^{+0.032}$ & $0.69_{-0.15}^{+0.16}$ & $-5.798_{-0.068}^{+0.065}$ & $0.36_{-0.33}^{+0.33}$  \\
& & $2$ & $18.66_{-1.42}^{+0.95}$ & $0.0055_{-0.0030}^{+0.0049}$ & $0.0021_{-0.0013}^{+0.0018}$ & $0.071_{-0.012}^{+0.017}$ & $1.72_{-0.49}^{+0.79}$ & $0.977_{-0.093}^{+0.117}$ & $0.57_{-0.14}^{+0.15}$ & $0.163_{-0.023}^{+0.026}$ & $0.68_{-0.18}^{+0.17}$ & $-5.782_{-0.066}^{+0.066}$ & $0.38_{-0.35}^{+0.35}$  \\ \hline
SN2019kbj  & $0$ & $0$ & $64.50_{-6.13}^{+5.73}$ & $1.06_{-0.22}^{+0.31}$ & $0.072_{-0.026}^{+0.024}$ & $0.167_{-0.032}^{+0.043}$ & $0.36_{-0.16}^{+0.27}$ & $14.84_{-3.72}^{+4.95}$ & $0.143_{-0.029}^{+0.048}$ & $0.135_{-0.019}^{+0.021}$ & $0.847_{-0.090}^{+0.086}$ & $-4.59_{-0.13}^{+0.13}$ & $21.64_{-19.58}^{+19.58}$  \\
& & $2$ & $11.87_{-4.39}^{+5.55}$ & $0.73_{-0.33}^{+0.42}$ & $0.073_{-0.029}^{+0.025}$ & $0.128_{-0.059}^{+0.067}$ & $0.56_{-0.39}^{+2.07}$ & $6.77_{-4.18}^{+8.43}$ & $0.51_{-0.32}^{+0.27}$ & $0.74_{-0.24}^{+0.16}$ & $0.73_{-0.36}^{+0.19}$ & $-4.64_{-0.16}^{+0.17}$ & $16.78_{-15.18}^{+15.18}$  \\
 & $2$ & $0$ & $7.39_{-1.07}^{+1.45}$ & $0.47_{-0.20}^{+0.13}$ & $0.194_{-0.024}^{+0.032}$ & $0.200_{-0.029}^{+0.029}$ & $0.88_{-0.69}^{+0.24}$ & $1.33_{-0.16}^{+1.55}$ & $0.174_{-0.042}^{+0.274}$ & $0.430_{-0.125}^{+0.066}$ & $0.56_{-0.29}^{+0.11}$ & $-3.962_{-0.073}^{+0.060}$ & $0.66_{-0.60}^{+0.60}$  \\
& & $2$ & $13.34_{-5.78}^{+5.08}$ & $0.41_{-0.13}^{+0.51}$ & $0.220_{-0.027}^{+0.022}$ & $0.148_{-0.034}^{+0.031}$ & $0.104_{-0.049}^{+0.123}$ & $4.19_{-2.06}^{+1.20}$ & $0.53_{-0.12}^{+0.19}$ & $0.27_{-0.16}^{+0.12}$ & $0.44_{-0.11}^{+0.18}$ & $-3.929_{-0.083}^{+0.136}$ & $0.62_{-0.56}^{+0.56}$  \\ \hline
SN2019uo  & $0$ & $0$ & $10.49_{-2.77}^{+5.22}$ & $0.159_{-0.059}^{+0.081}$ & $0.0204_{-0.0014}^{+0.0013}$ & $0.039_{-0.018}^{+0.020}$ & $0.80_{-0.57}^{+1.49}$ & $4.96_{-3.66}^{+5.51}$ & $0.52_{-0.20}^{+0.21}$ & $0.54_{-0.22}^{+0.16}$ & $0.70_{-0.21}^{+0.22}$ & $-5.84_{-0.24}^{+0.25}$ & $8.52_{-7.70}^{+7.70}$  \\
& & $2$ & $11.04_{-3.21}^{+3.66}$ & $0.171_{-0.073}^{+0.119}$ & $0.0203_{-0.0015}^{+0.0014}$ & $0.039_{-0.017}^{+0.031}$ & $0.67_{-0.43}^{+1.34}$ & $7.43_{-4.51}^{+4.63}$ & $0.39_{-0.13}^{+0.30}$ & $0.65_{-0.17}^{+0.21}$ & $0.85_{-0.28}^{+0.11}$ & $-5.86_{-0.21}^{+0.19}$ & $12.98_{-11.74}^{+11.74}$  \\
 & $2$ & $0$ & $4.46_{-0.80}^{+12.28}$ & $0.0337_{-0.0078}^{+0.0054}$ & $0.0281_{-0.0040}^{+0.0034}$ & $0.168_{-0.082}^{+0.027}$ & $0.39_{-0.34}^{+0.27}$ & $3.58_{-0.85}^{+2.91}$ & $0.772_{-0.072}^{+0.097}$ & $0.41_{-0.27}^{+0.15}$ & $0.232_{-0.042}^{+0.501}$ & $-8.24_{-0.30}^{+0.47}$ & $1.40_{-1.27}^{+1.27}$  \\
& & $2$ & $18.42_{-1.52}^{+1.05}$ & $0.0344_{-0.0040}^{+0.0066}$ & $0.0289_{-0.0017}^{+0.0017}$ & $0.144_{-0.032}^{+0.031}$ & $1.47_{-0.45}^{+0.63}$ & $1.53_{-0.21}^{+0.24}$ & $0.280_{-0.060}^{+0.070}$ & $0.168_{-0.019}^{+0.025}$ & $0.238_{-0.057}^{+0.083}$ & $-6.00_{-0.18}^{+0.16}$ & $0.76_{-0.69}^{+0.69}$  \\ \hline
SN2019wep  & $0$ & $0$ & $13.29_{-4.26}^{+4.39}$ & $0.068_{-0.031}^{+0.086}$ & $0.0297_{-0.0032}^{+0.0031}$ & $0.116_{-0.064}^{+0.092}$ & $1.62_{-1.19}^{+1.85}$ & $6.29_{-4.52}^{+7.98}$ & $0.53_{-0.30}^{+0.28}$ & $0.68_{-0.28}^{+0.23}$ & $0.72_{-0.26}^{+0.20}$ & $-9.08_{-5.38}^{+3.95}$ & $23.03_{-20.84}^{+20.84}$  \\
& & $2$ & $13.66_{-3.76}^{+4.10}$ & $0.059_{-0.023}^{+0.065}$ & $0.0295_{-0.0031}^{+0.0032}$ & $0.097_{-0.046}^{+0.098}$ & $1.68_{-1.18}^{+1.96}$ & $5.67_{-3.57}^{+7.17}$ & $0.53_{-0.31}^{+0.31}$ & $0.78_{-0.22}^{+0.16}$ & $0.73_{-0.27}^{+0.20}$ & $-8.04_{-4.50}^{+3.01}$ & $20.50_{-18.54}^{+18.54}$  \\
 & $2$ & $0$ & $12.03_{-2.48}^{+2.96}$ & $0.082_{-0.026}^{+0.024}$ & $0.0289_{-0.0023}^{+0.0023}$ & $0.129_{-0.046}^{+0.052}$ & $0.62_{-0.28}^{+0.83}$ & $15.45_{-6.61}^{+3.53}$ & $0.63_{-0.34}^{+0.23}$ & $0.84_{-0.16}^{+0.11}$ & $0.69_{-0.17}^{+0.15}$ & $-1.43_{-2.33}^{+1.40}$ & $37.16_{-33.62}^{+33.62}$  \\
& & $2$ & $16.46_{-1.88}^{+1.61}$ & $0.097_{-0.021}^{+0.044}$ & $0.0261_{-0.0016}^{+0.0019}$ & $0.079_{-0.031}^{+0.049}$ & $2.78_{-1.24}^{+1.40}$ & $8.27_{-2.15}^{+3.89}$ & $0.77_{-0.16}^{+0.15}$ & $0.578_{-0.125}^{+0.100}$ & $0.70_{-0.18}^{+0.11}$ & $-0.14_{-1.69}^{+0.69}$ & $47.18_{-42.68}^{+42.68}$  \\ \hline
SN2020nxt  & $0$ & $0$ & $15.15_{-1.84}^{+1.78}$ & $0.0299_{-0.0024}^{+0.0306}$ & $0.0255_{-0.0011}^{+0.0014}$ & $0.0473_{-0.0094}^{+0.0268}$ & $2.33_{-0.73}^{+1.66}$ & $1.63_{-0.76}^{+0.92}$ & $0.135_{-0.025}^{+0.291}$ & $0.828_{-0.220}^{+0.096}$ & $0.66_{-0.19}^{+0.10}$ & $4.57_{-5.69}^{+0.66}$ & $3.51_{-3.17}^{+3.17}$  \\
& & $2$ & $16.61_{-4.16}^{+2.26}$ & $0.0460_{-0.0092}^{+0.0286}$ & $0.0252_{-0.0016}^{+0.0016}$ & $0.065_{-0.020}^{+0.041}$ & $2.01_{-1.07}^{+1.64}$ & $2.42_{-1.45}^{+2.98}$ & $0.189_{-0.070}^{+0.202}$ & $0.71_{-0.12}^{+0.20}$ & $0.74_{-0.25}^{+0.14}$ & $2.39_{-3.05}^{+1.88}$ & $5.10_{-4.61}^{+4.61}$  \\
 & $2$ & $0$ & $12.87_{-0.46}^{+0.78}$ & $0.0454_{-0.0044}^{+0.0043}$ & $0.0238_{-0.0011}^{+0.0011}$ & $0.202_{-0.014}^{+0.016}$ & $4.35_{-0.32}^{+0.34}$ & $16.76_{-0.85}^{+1.18}$ & $0.667_{-0.049}^{+0.051}$ & $0.885_{-0.054}^{+0.043}$ & $0.944_{-0.046}^{+0.036}$ & $6.73_{-0.14}^{+0.11}$ & $259.48_{-234.77}^{+234.77}$  \\
& & $2$ & $17.27_{-1.25}^{+1.20}$ & $0.071_{-0.013}^{+0.018}$ & $0.0260_{-0.0018}^{+0.0015}$ & $0.187_{-0.030}^{+0.035}$ & $2.56_{-0.42}^{+0.63}$ & $10.75_{-1.36}^{+1.35}$ & $0.665_{-0.088}^{+0.098}$ & $0.927_{-0.064}^{+0.049}$ & $0.838_{-0.110}^{+0.095}$ & $-6.30_{-0.40}^{+0.64}$ & $61.83_{-55.94}^{+55.94}$  \\ \hline
SN2021foa  & $0$ & $0$ & $9.48_{-2.95}^{+5.17}$ & $0.408_{-0.072}^{+0.120}$ & $0.01093_{-0.00089}^{+0.00082}$ & $0.232_{-0.048}^{+0.068}$ & $0.129_{-0.051}^{+0.115}$ & $5.69_{-3.52}^{+4.69}$ & $0.54_{-0.24}^{+0.27}$ & $0.41_{-0.17}^{+0.18}$ & $0.79_{-0.20}^{+0.14}$ & $-19.53_{-1.40}^{+1.18}$ & $2.23_{-2.02}^{+2.02}$  \\
& & $2$ & $13.71_{-5.83}^{+5.13}$ & $0.346_{-0.062}^{+0.156}$ & $0.01081_{-0.00081}^{+0.00074}$ & $0.190_{-0.033}^{+0.102}$ & $0.128_{-0.038}^{+0.202}$ & $5.73_{-4.35}^{+6.98}$ & $0.72_{-0.31}^{+0.22}$ & $0.285_{-0.061}^{+0.279}$ & $0.883_{-0.149}^{+0.078}$ & $-19.42_{-1.25}^{+1.16}$ & $2.65_{-2.40}^{+2.40}$  \\
 & $2$ & $0$ & $7.64_{-2.45}^{+3.16}$ & $0.189_{-0.071}^{+0.215}$ & $0.0019_{-0.0011}^{+0.0014}$ & $0.98_{-0.23}^{+0.37}$ & $0.073_{-0.024}^{+0.129}$ & $17.19_{-4.67}^{+2.01}$ & $0.44_{-0.16}^{+0.28}$ & $0.25_{-0.11}^{+0.18}$ & $0.69_{-0.19}^{+0.18}$ & $-20.82_{-1.33}^{+1.52}$ & $6.41_{-5.80}^{+5.80}$  \\
& & $2$ & $4.15_{-1.68}^{+3.41}$ & $0.179_{-0.059}^{+0.580}$ & $0.00157_{-0.00099}^{+0.00148}$ & $1.08_{-0.34}^{+0.56}$ & $0.138_{-0.076}^{+0.095}$ & $14.95_{-6.48}^{+3.37}$ & $0.65_{-0.42}^{+0.15}$ & $0.48_{-0.21}^{+0.44}$ & $0.60_{-0.24}^{+0.16}$ & $-20.73_{-1.46}^{+1.86}$ & $6.59_{-5.97}^{+5.97}$

\enddata
\end{deluxetable*}
\tabletypesize{\normalsize}
\end{longrotatetable}

\begin{figure*}
    \centering
    \includegraphics[width=0.9\textwidth]{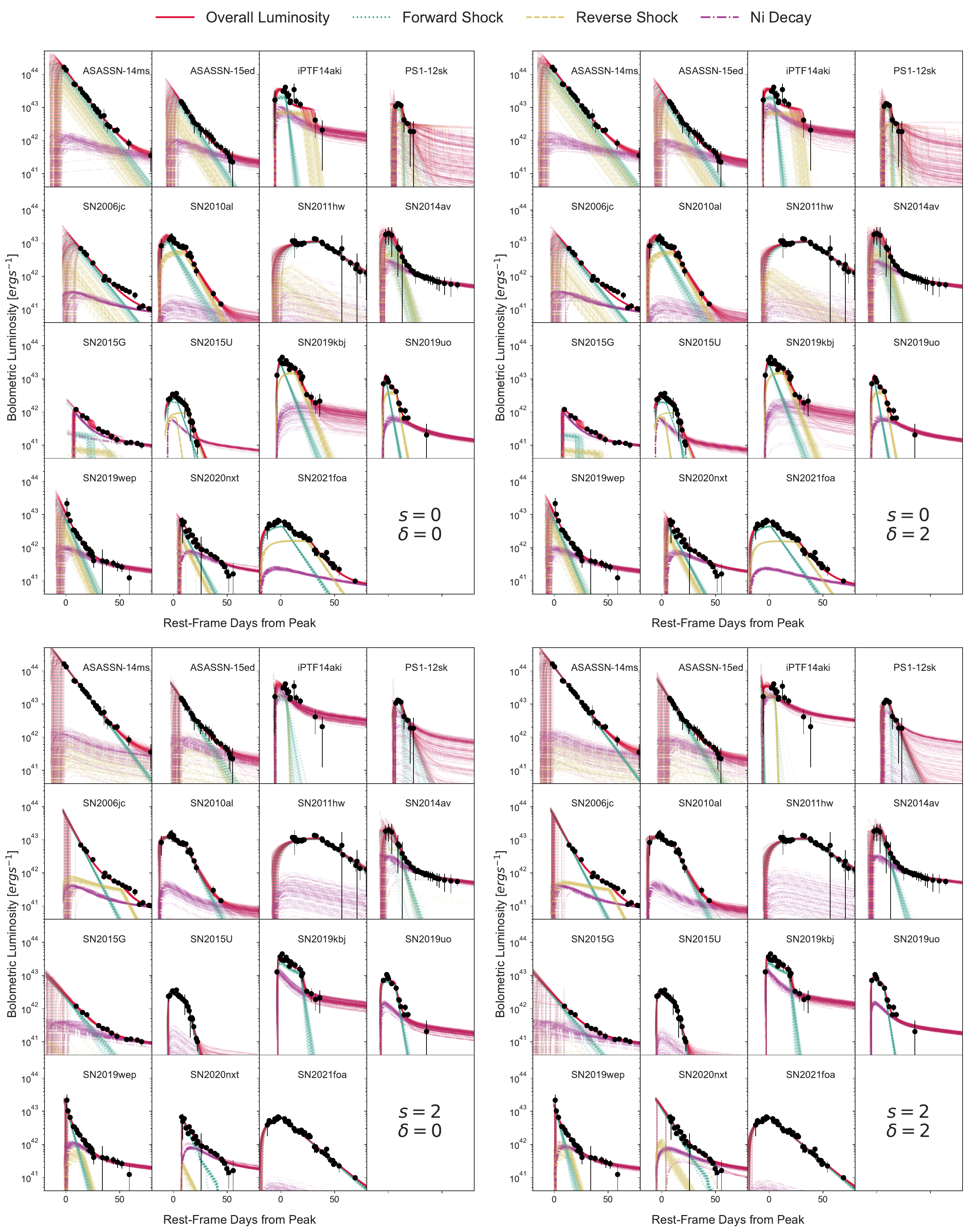}
    \caption{RD+CSM model fits (100 models drawn randomly form the posterior are shown) for each event, and for each combination of density profiles ($s$ and $\delta$ values) assumed.}
    \label{fig:bol-sp}
\end{figure*}

Figure \ref{fig:bol-sp} shows a sample of 100 models drawn from the posterior for each event and for each value of $\delta$ and $s$. The fits for SN\,2006jc and SN\,2015G are less converged due to a lack of early time photometry, demonstrating the importance of such data for constraining this model. We thus exclude these events from the analysis hereafter. 

\begin{figure*}
    \centering
    \includegraphics[width=0.8\textwidth]{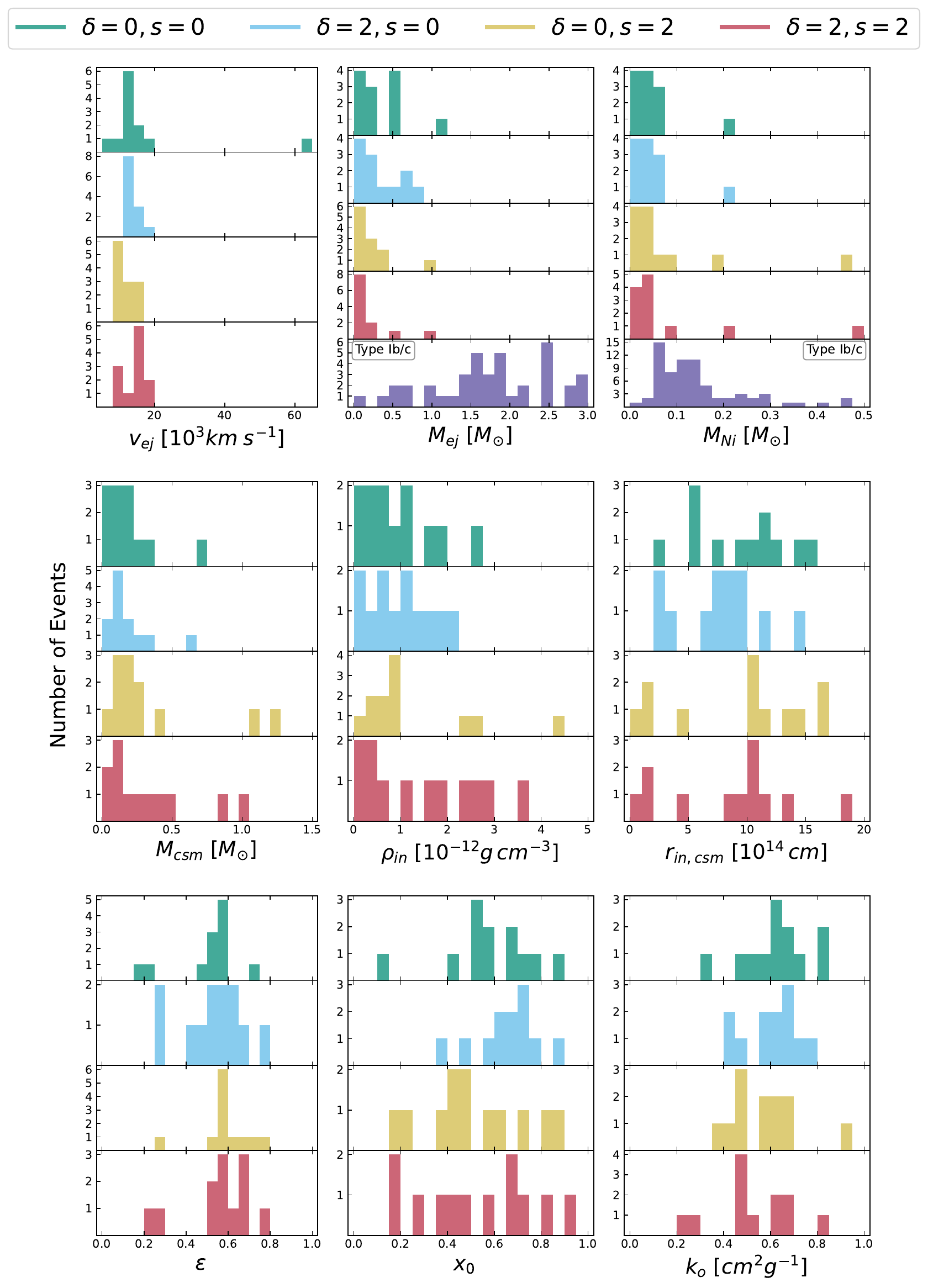}
    \caption{Distributions of the best fit parameters of the RD+CSM model for all events per density profiles assumed. For $M_{ej}$ and $M_{Ni}$, distributions for type Ib/c SNe from \citealt{jin23} and \citealt{barbarino21} are shown for comparison.}
    \label{fig:bol-hist}
\end{figure*}

\begin{figure}
    \centering
    \includegraphics[width=0.45\textwidth]{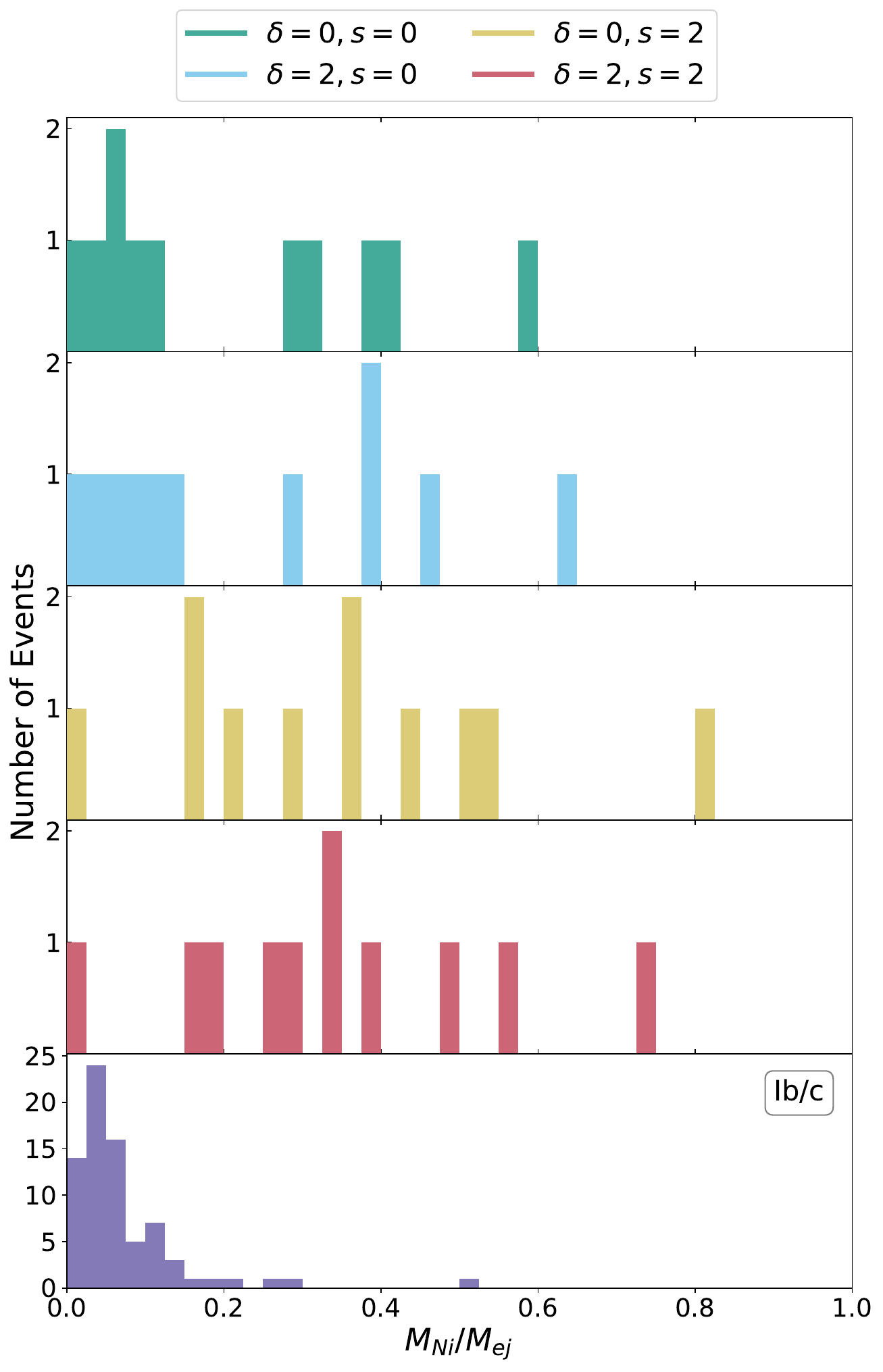}
    \caption{Ratio of inferred RD+CSM $M_{Ni}$ to $M_{ej}$ values for each density profile (top four panels), compared to the same ratio inferred for Type Ib/c SNe (bottom panel; values taken from \citealt{jin23} and \citealt{barbarino21}).}
    \label{fig:rat}
\end{figure}

We plot the distributions of inferred parameters of all events and density profiles in Figure \ref{fig:bol-hist} and the ratio of $M_{Ni}$ to $M_{ej}$ in Figure \ref{fig:rat}.  

\begin{figure*}
    \includegraphics[width=1.0\textwidth]{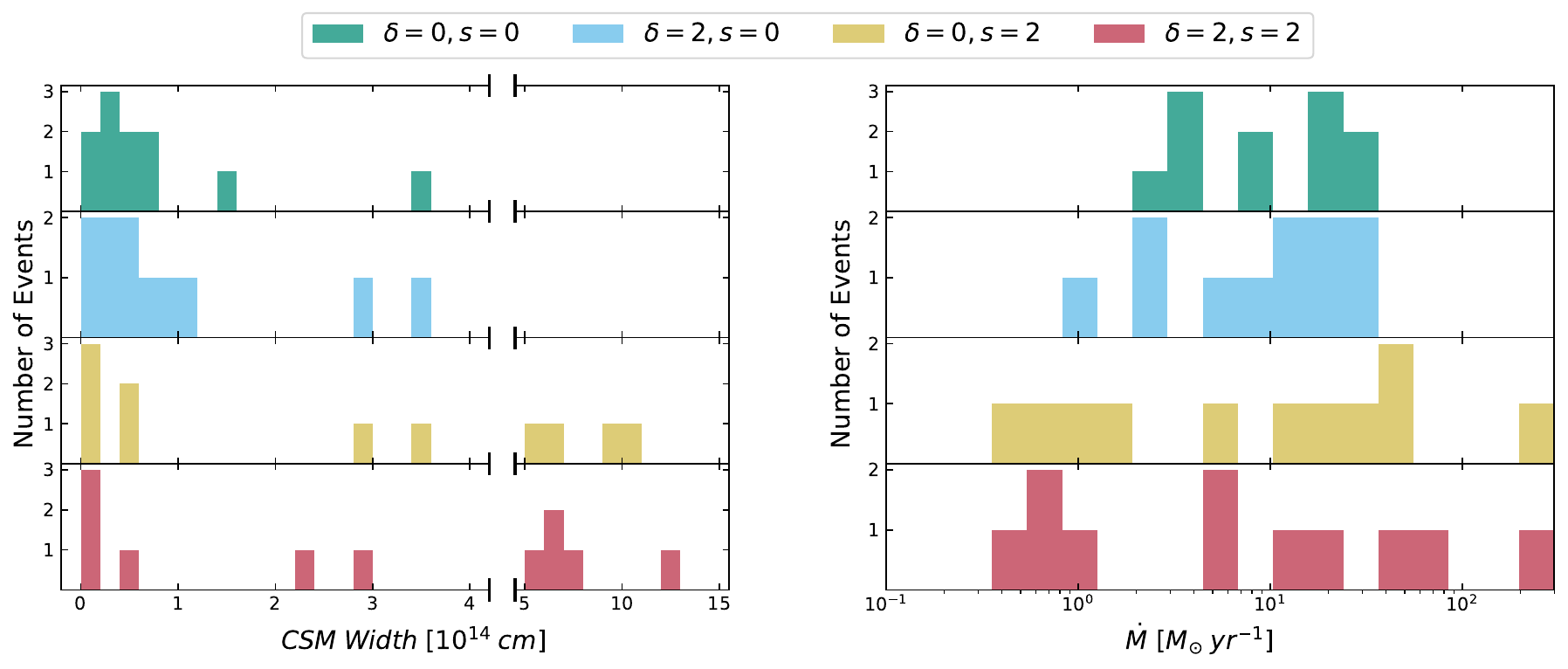} 
    \caption{Distribution of inferred CSM widths (left) and mass loss rates (right). }
    \label{fig:csm_hist}
\end{figure*}

We use the RD+CSM best fit parameters to calculate additional physical properties of the CSM of for each event, namely the CSM width $r_{CSM} - r_{in}$, and the mass loss rate $\dot{M}$, both of which are plotted in Figure \ref{fig:csm_hist}. 

The mass loss rate, $\dot{M}$, is calculated using
\begin{equation}
\begin{split}
    \dot{M}\left(r\right) & = 4{\pi}r^2_{CSM}\left(r\right)v_{w}\left(r\right) \\
            & = 4{\pi}r^{2-s}qv_{w}\left(r\right),
\end{split}
\end{equation}
where $v_w$ is the CSM wind velocity, and $q = \rho_{CSM,in}r^s_{in}$. We assume for both $s=0,2$ that $v_w$ is constant.
For the wind driven CSM ($s=2$), the mass loss rate is also constant, giving the simplified expression,
\begin{equation}
       \dot{M} = 4{\pi}\rho_{CSM,in}r_{in}^2v_{w}.
\end{equation}
For the constant density shell CSM ($s=0$), on the other hand, a constant wind velocity implies a time variable mass loss rate:
\begin{equation}
   \dot{M}(t) = 4\pi \rho_{CSM, in} v_{w}^3 \: (t-t_0)^2.
\end{equation}
Since the time-dependent structure of the mass ejection process is identical for all events, we use the average mass-loss rate, $\bar{\dot{M}} = M_{CSM}/t_i$ for the $s=0$ scenario. Here $t_i = (t_{0f} - t_{0i})$ is the duration of time over which the mass loss occurred (i.e. the `mass loss time'):
\begin{equation}
    t_i = 
    \begin{cases}
      M_{CSM} / \dot{M}, & s = 2, \\
      \left(\frac{r_{out}}{v_w}\right) - \left(\frac{r_{in}}{ v_w}\right), & s = 0,
    \end{cases}
\end{equation}

We find that the CSM widths span an order of magnitude, with wind-type ($s=2$) CSM profiles showing a longer tail in the width distribution compared to constant density ($s=0$) CSM profiles (Fig. \ref{fig:csm_hist}). 
We find mass-loss rates in the range of $10^{-1}-10^{2} \; M_\odot \: yr^{-1}$. 

\subsection{$\gamma$-ray Deposition Histories}

\begin{figure}
    \centering
    \includegraphics[width=0.45\textwidth]{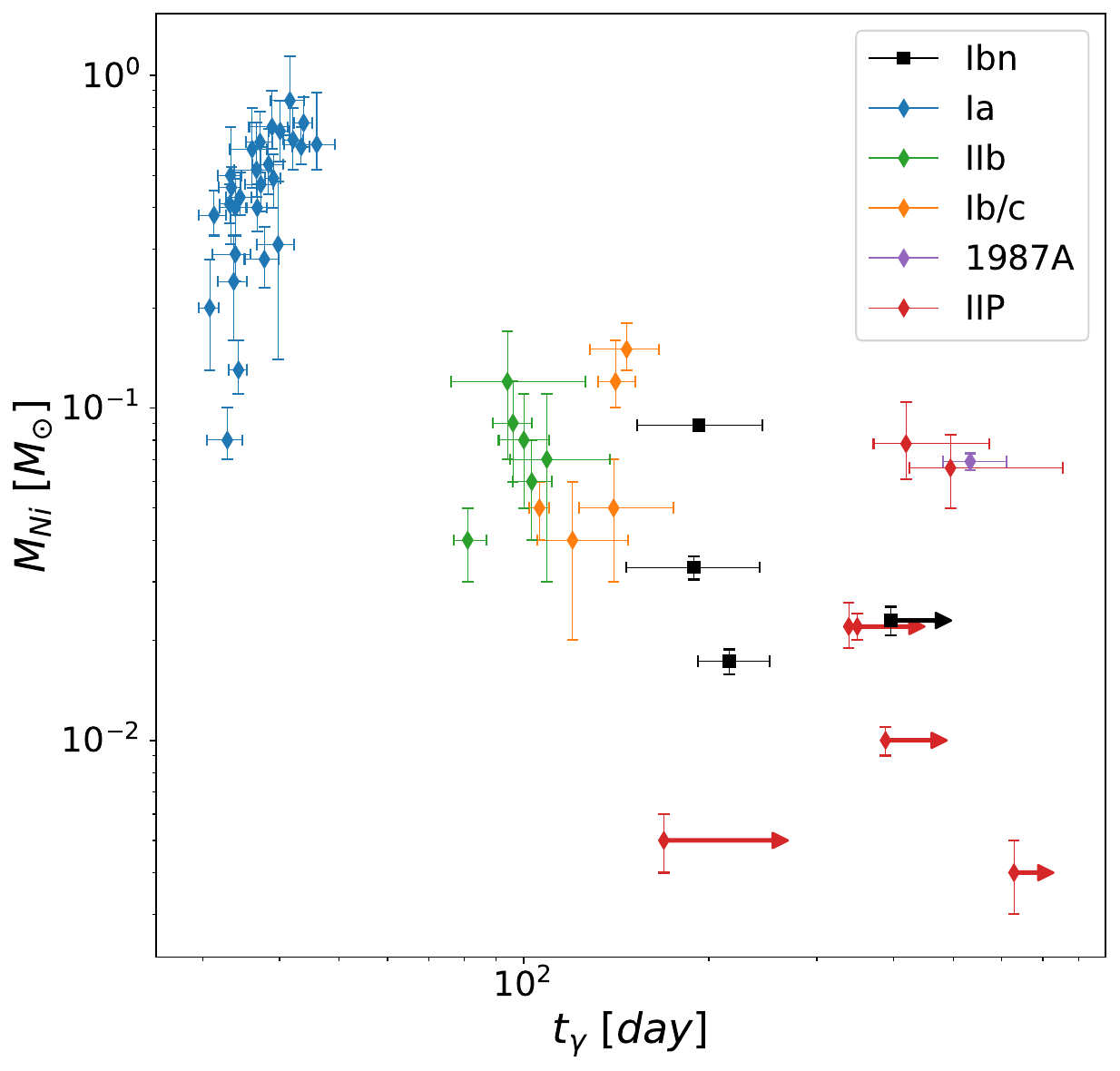}
    \caption{Best fit $\gamma$-ray deposition history model parameters for SNe Ibn compared to those of other SN types from \cite{sharon20}.}
    \label{fig:gamma_dep}
\end{figure}

The inferred $\gamma$-ray deposition history model parameters are presented in Table \ref{tab:gamma_dep} and in Figure \ref{fig:gamma_dep}, where we compare them to the values found for other SN types by \cite{sharon20}. 

For events with published constraints on the explosion epoch, we adopt the corresponding uncertainties from the literature.
For the remaining events, we assume a Gaussian prior centered between the last non-detection and and the estimated explosion date, and a standard deviation equal to half the interval.

\begin{deluxetable*}{ccccc}[!htb] \label{tab:gamma_dep}
\tablecaption{Inferred parameters of the $\gamma$-ray deposition history model.}
\tablehead{
\colhead{Event} & \colhead{$t_{\gamma}$} & \colhead{$log_{10}(ET)$} & \colhead{$n$} & \colhead{$M_{Ni}$}\\
\colhead{} & \colhead{$(d)$} & \colhead{(erg$\vdot$ s)} & \colhead{} & \colhead{($M_{\odot}$)}
}
\startdata
SN\,2006jc & $>400$ & $57.319_{-0.006}^{+0.006}$ & $4.91_{-0.14}^{+0.07}$ & $0.023 \pm 0.048$ \\
SN\,2014av & $193.1_{-53.2}^{+40.0}$ & $55.429_{-0.077}^{+0.062}$ & $3.85_{-1.12}^{+0.81}$ & $0.089 \pm 0.043$ \\
SN\,2015G & $215.7_{-37.3}^{+24.3}$ & $54.281_{-0.626}^{+0.540}$ & $4.29_{-1.44}^{+0.51}$ & $0.017 \pm 0.039$ \\
SN\,2019wep & $189.9_{-52.8}^{+41.9}$ & $54.566_{-0.500}^{+0.318}$ & $3.92_{-1.01}^{+0.75}$ & $0.033 \pm 0.052$

\enddata
\end{deluxetable*}

\section{Discussion} \label{sec:disc}

\subsection{Bolometric Light Curve} \label{sec:bol_t} 

\begin{figure}
    \centering
    \includegraphics[width=0.45\textwidth]{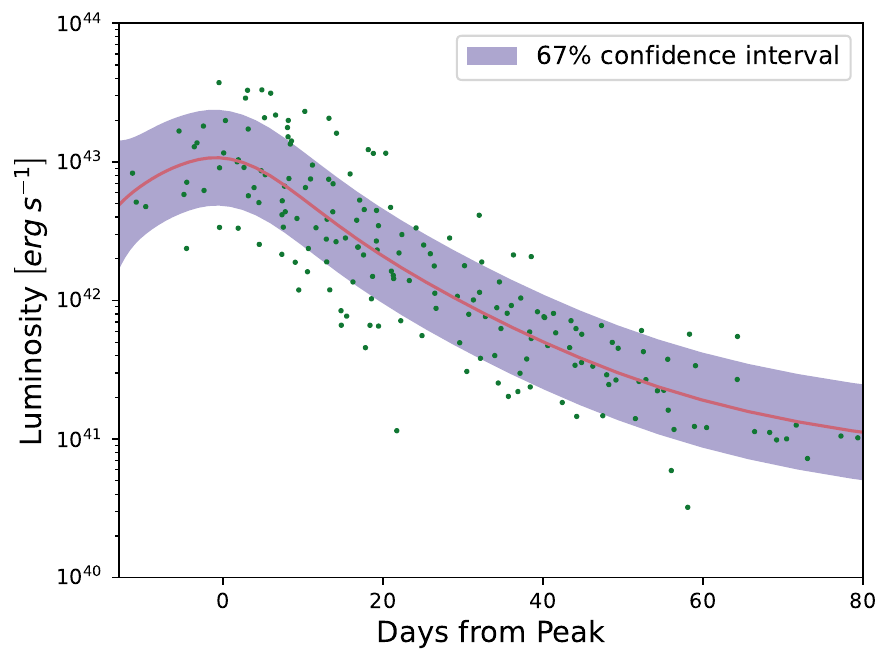}
    \caption{Template for the bolometric light curve of Type Ibn SNe. The shaded region represents the 14th to 84th percentile (1$\sigma$) of the data used in the calculation (dots). The template is provided in machine readable format as data behind the figure.}
    \label{fig:temp1}
\end{figure}

The bolometric light curves (Fig. \ref{fig:bol1}) show a striking homogeneity in shape. This result is consistent with what was seen by \cite{Hosseinzadeh_2017} in the $r$/$R$-band, and which allowed them to construct a template light curve for that band. We do the same for the Type Ibn bolometric light curves. We use Gaussian process regression through the Python \texttt{sklearn} library, including days where there is data for more than three SNe. We use only Gold Sample events, removing ASASSN-14ms, which is an outlier due to its high luminosity. The resulting bolometric light curve template is shown in Figure \ref{fig:temp1}. The template is also provided in machine readable format as data behind the figure.

We find that the peak luminosity and early luminosity decline rate of type Ibn SNe light curves are all within an order of magnitude of each other. These phases of the light curve are dominated by the CSM interaction, implying that CSM interaction in Ibn supernovae results in relatively homogeneous light curve properties. 
In contrast, the late decline rate, at a phase which is dominated by radioactive decay, is spread over a broader range of approximately two orders of magnitude.

\subsection{Temperature Evolution}

\begin{figure}
    \centering
    \includegraphics[width=0.45\textwidth]{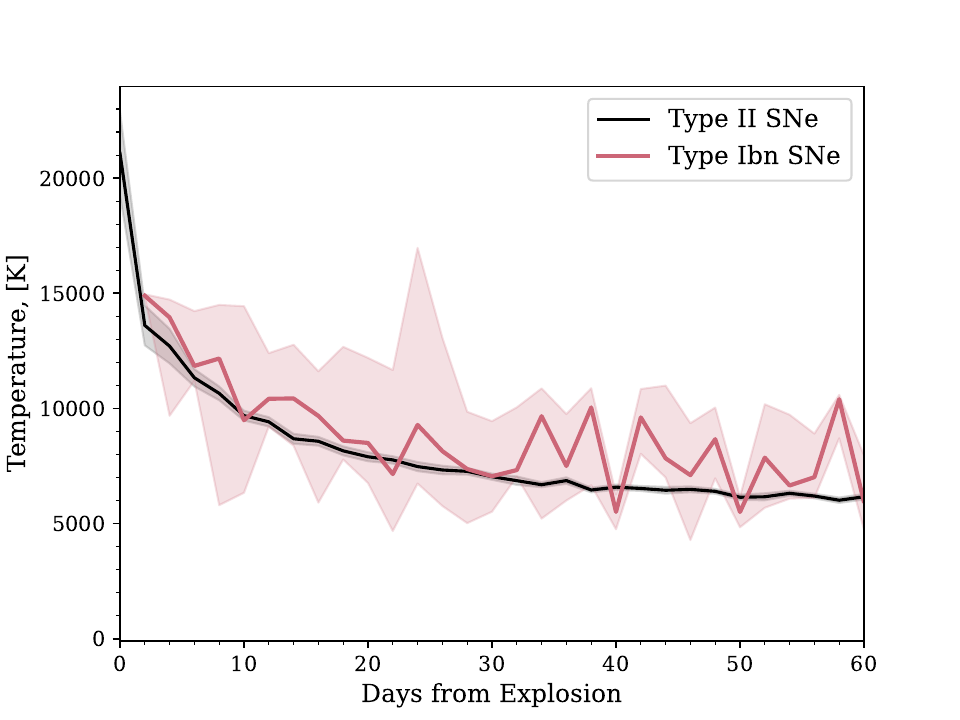}
    \caption{Event-averaged temperature evolution (in two-day bins) for Type Ibn SNe compared to that of Type II SNe from \cite{faran18} and \cite{valenti16}. The shaded region represents the 14th-84th percentile of the distribution for each type.}
    \label{fig:II-Ibn}
\end{figure}

From a few days after explosion the temperature evolution of Ibn SNe shows strong similarities to that of Type II SNe \citep[though there is less early-time data for Ibn SNe; Fig. \ref{fig:II-Ibn}]{valenti16,faran18}. The early temperature evolution of Type II SNe is typically attributed to the ejecta expanding and cooling after shock breakout. The duration of such ``shock cooling'' is typically tied to the radius of the progenitor \citep[e.g.][]{Nakar2010,Rabinak2011}. While Ibn SNe progenitors are expected to be stripped, and hence much smaller than Type II SN progenitors, the shock breakout in Ibn SNe likely occurs in an extended optically thick CSM. This could explain why the cooling timescales for SNe Ibn and SNe II are similar, despite the expected differences in progenitor sizes.

\subsection{Model Parameters}

Our results indicates that radioactive decay alone is insufficient in describing the light curves of Ibn SNe, with fits converging on unphysical parameters for most events. In contrast, we find that introducing CSM interaction yields plausible physical parameters  and successfully reproduces the observed light curves, without the need for additional power sources to explain the luminosity and light curve shape.

\begin{figure}
    \centering
    \includegraphics[width=0.45\textwidth]{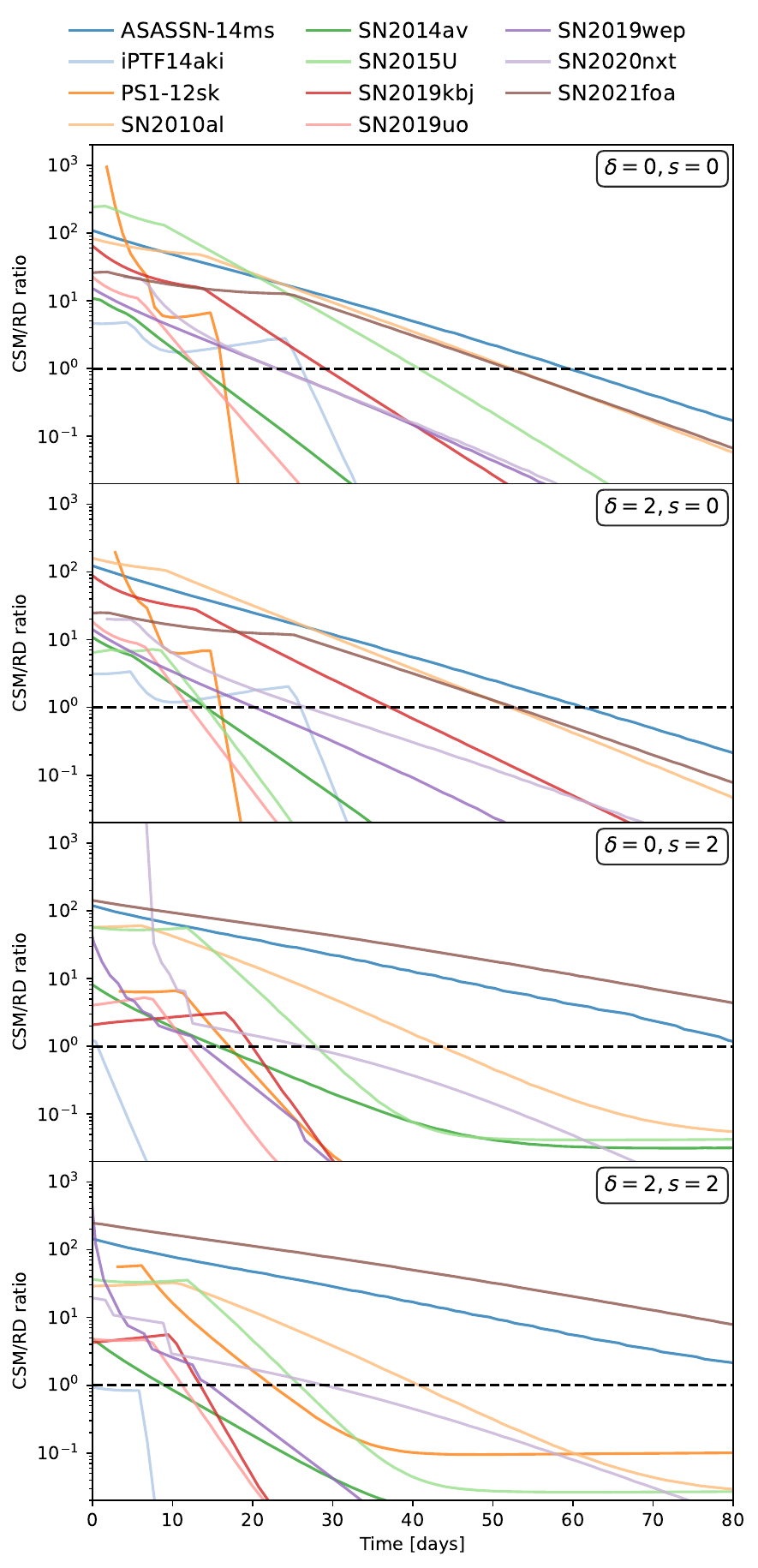}
    \caption{Ratio between radioactive decay and CSM interaction contributions to the bolometric light curve for the inferred parameters in Table \ref{tab:RDCSM_p} of the RD+CSM model. The dashed line denotes equal contributions.}
    \label{fig:RD_CSM_Ratio}
\end{figure}

The early-time ($\lesssim$30 day) luminosity in all events (with the exception of iPTF14aki) is dominated by CSM interaction (Figures \ref{fig:bol-sp} and \ref{fig:RD_CSM_Ratio}). This underscores the importance of early-time observations in constraining the CSM structure, as CSM interaction is likely the main driver of the early-time light curve features, such as peak luminosity and early-time decay rates.

We find additionally that the post-peak decay closely reflects the forward and reverse shock structure. Namely, the contribution of both shocks decays quickly after the breakout time, $t_{FS,BO},\; t_{RS,*}$, implying that the high post peak decay rates seen in Ibn SNe might be a result of a short breakout time from the optically thick CSM shell. This is in contrast to the slower decays seen in Type IIn SNe, which might indicate longer breakout times there. 

As shown in Figure \ref{fig:bol-sp}, the contribution of $^{56}$Ni decay power to the light curves is primarily constrained by the late-time photometry. For events without sufficiently late observations, the latest data point effectively sets an upper bound on the $^{56}$Ni contribution. 
Consequently, the inferred $^{56}$Ni masses for these events should be interpreted as upper limits.

Of the model parameters inferred from the RD+CSM fits, we find that $v_{ej}, M_{ej}, M_{Ni}$ and $M_{CSM}$ are not very sensitive to variations in $s$ and $\delta$. Furthermore, we find that the values of $M_{Ni}$ and $M_{ej}$ are both more confined, and lower, than the values found for Ib/c SNe \citep{barbarino21,jin23}. However, this might be due to an observational bias. Type Ib/c SNe with low $M_{Ni}$ are harder to detect as this is the main power source for these SNe \citep{ouchi2021stripped}, yet Type Ibn SNe, primarily powered by CSM interaction, will not be sensitive to this bias.
Looking at the ratio $M_{Ni}/M_{ej}$, we find a broader distribution and generally higher values for SNe Ibn compared to SNe Ib/c. 

\begin{figure*}
    \centering
    \includegraphics[width=1.0\textwidth]{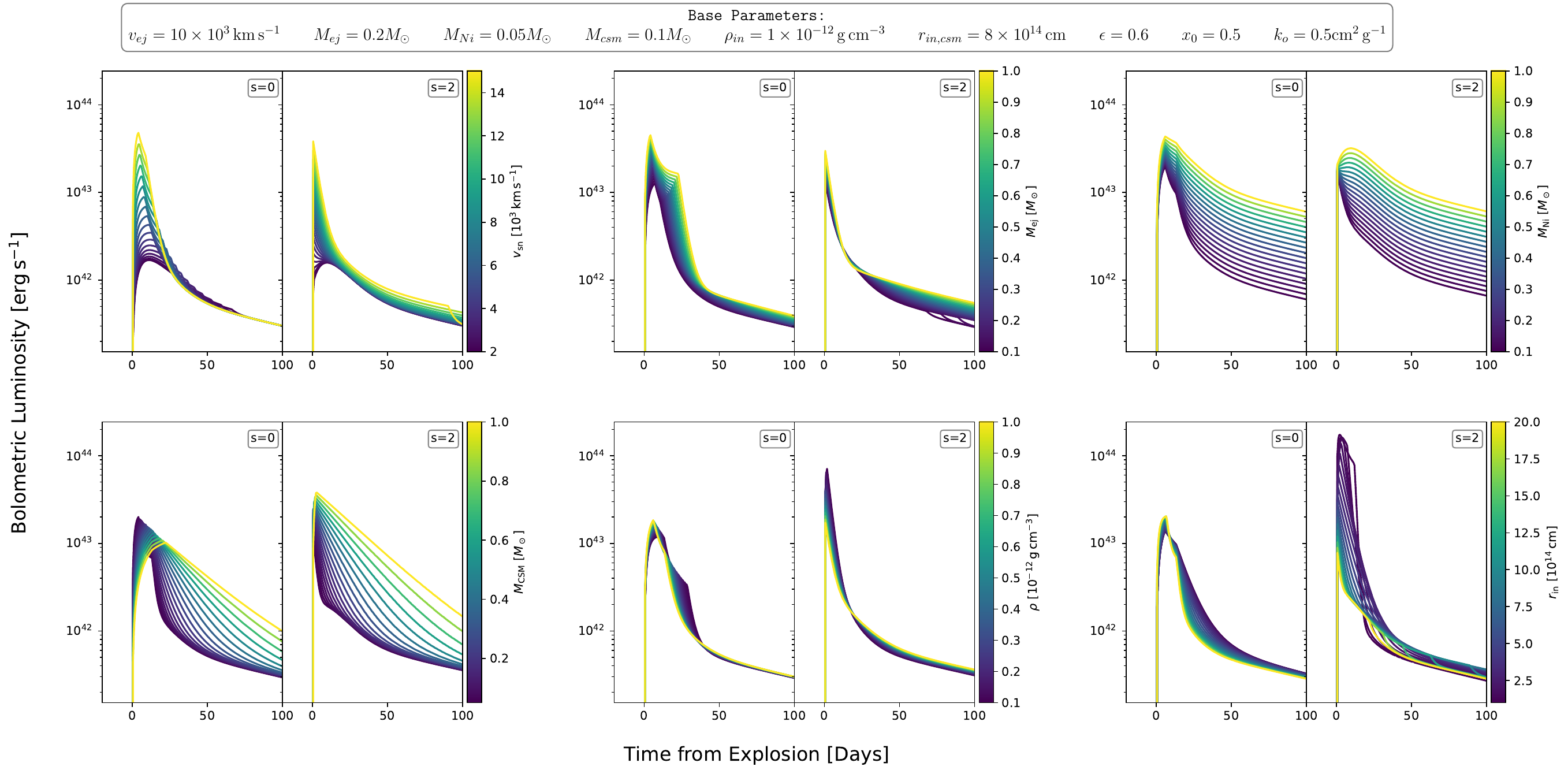}
    \caption{The effects of varying parameters of the RD+CSM model with $n=7$ and $\delta=0$ on the bolometric light curve.}
    \label{fig:LC_var}
\end{figure*}

To check whether the apparent homogeneity of Type Ibn bolometric light curve luminosities and shapes is due to degeneracies of the models, or whether indeed only a subset of parameters produces events that have narrow He lines (and hence would be classified as Ibn SNe), we vary the parameters of the RD+CSM model to see how they affect the light curve structure.
Due to the large number of parameters, the parameter space is very large and not easily mapped. We focus on a set of base values derived from the values shown in Figure~\ref{fig:bol-hist}, and present our results in Figure \ref{fig:LC_var}.
We find that while $M_{ej}$, $\rho_{in, csm}$ and $r_{in}$ have minor effects on the light curve, $v_{ej}$ has a strong effect on the peak bolometric luminosity, $M_{CSM}$ strongly affects the rate of the initial decline, and $M_{Ni}$ strongly affects the luminosity of the late decline. We therefore conclude that the narrow distribution of SN Ibn light curve luminosities and shapes is due to a limited set of values of $v_{ej}$, $M_{CSM}$ and $M_{Ni}$ in these types of explosions.

\subsection{Parameter Correlations}

We check for correlations of the RD+CSM parameters and the CSM physical parameters derived in Section~\ref{sec:lmod} using the Spearman rank.
We consider first the inferred RD+CSM parameters shown in Table \ref{tab:RDCSM_p}

\begin{figure*}
    \centering
    \includegraphics[width=1.0\textwidth]{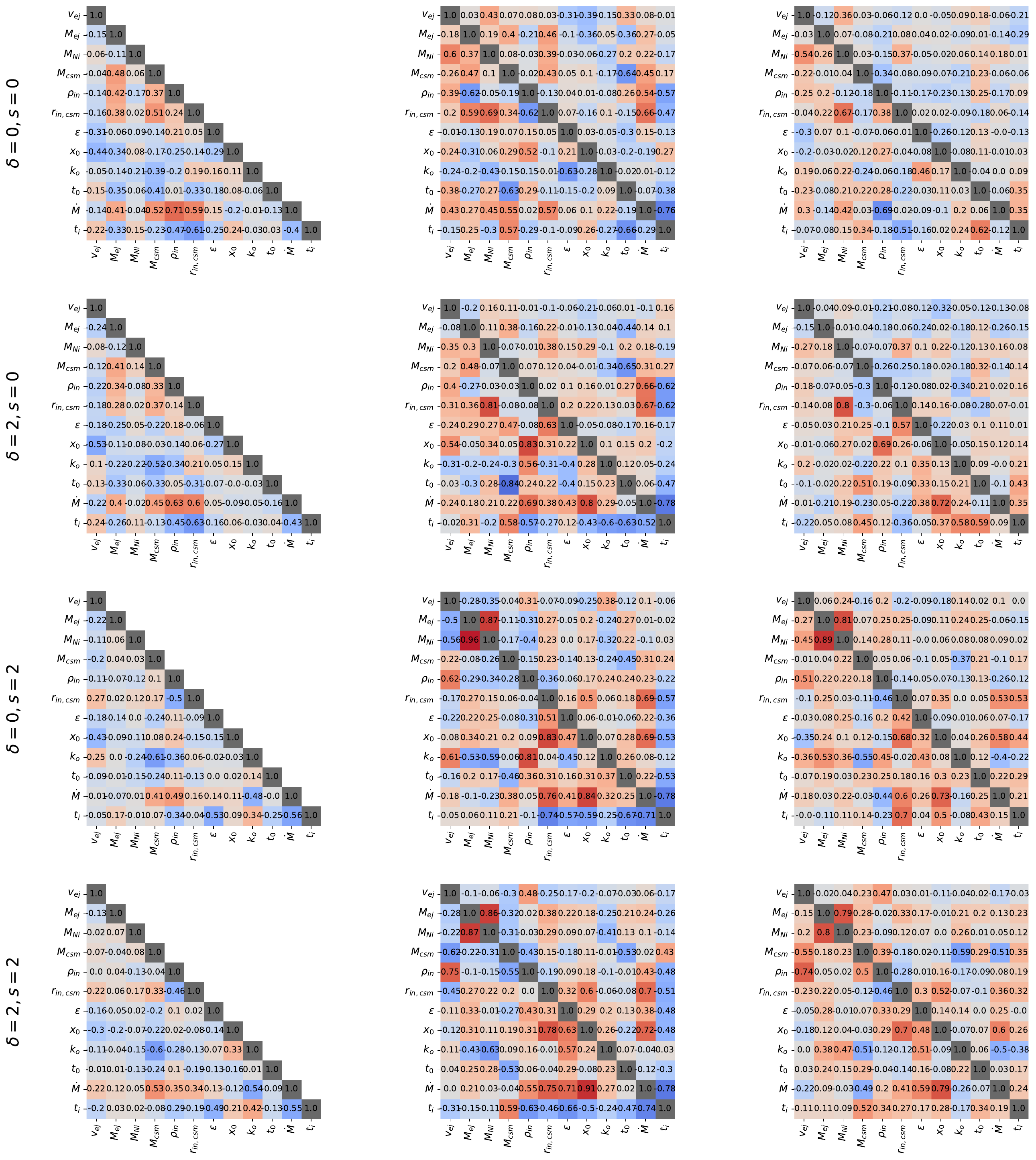}
    \caption{Left column: Event-averaged Spearmans's rank intra-event correlation matrix. Middle column: Spearman's rank inter-event correlation matrix. Right Column: Absolute difference matrix between the two correlation matrices.
    For the middle and right columns, the values below the diagonal refer to correlations of the inferred parameters from Table \ref{tab:RDCSM_p}, while the values above the diagonal refer to correlations of the MC-sampled parameters from the posteriors.}
    \label{fig:corr}
\end{figure*}

To differentiate between physical correlations and degeneracies arising from the model, we first measure the correlations of parameters from the posterior distributions of each event separately and average the results across events. This `intra-event' correlation matrix is presented in the left column of Figure \ref{fig:corr}. We then measure the `inter-event' correlations between inferred parameters across events, and present the results in the lower left triangle of the middle column of Figure \ref{fig:corr}. Only strong `inter-event' correlations with weak `intra-event' correlations are considered physical. 
We build a `difference matrix', defined as:
\begin{equation}
    D = \left|\text{Inter-Event}\right| - \left|\text{Intra-Event}\right|,
\end{equation}
where $\left| \cdot \right|$ denotes the magnitude of the respective correlation measures. Positive differences indicate that inter-event correlations exceed intra-event correlations, while negative values indicate the reverse. The difference matrix is presented in the lower left triangle of the right column of Figure \ref{fig:corr}.

We find qualitative differences in which parameters are strongly correlated in the wind-CSM $(s=2)$ versus the constant shell $(s=0)$ models.
For $s=2$ we find strong correlation (i.e. large inter-event correlation and a positive value of $D$) between $M_{Ni}$ and $M_{ej}$, with an inter-event correlation of $0.96$, while for $s=0$ these two parameters are only weakly connected, with a inter-event correlation of $\sim 0.3$.
Additional prominent strong inter-event correlations for $s=2$ include $\dot{M}$--$r_{in, csm}$ ($\sim0.9$), $\dot{M}$--$x_0$ (0.84) , $t_i$--$r_{in,csm}$ (-0.74), and $k_opt$--$M_{Ni}$ ($-0.63$).
In contrast, for $s=0$ we find that physical parameters are generally less correlated, with the most correlated being $r_{in, csm}$--$M_{Ni}$ (0.81) and $x_0$--$\rho_{in}$ (0.83). 

Since the posteriors of the nested sampling fits are complicated, we also use MC sampling of the posterior to calculate the inter-event parameter correlations, using $15,000$ samples. We then plot the mean inter-event and difference correlation values in the upper right triangles of their corresponding columns in Figure \ref{fig:corr}.
We find that in this case some of the inter-event correlations are smaller, but some correlations survive this test as well.

Lastly, we calculate the p-values of the inter-event correlations. These are presented in Figure \ref{fig:corr_p} in appendix \ref{app:correlations}.

An important caveat to this analysis is that here we implicitly assume that all events share the same density profile. However, below we find no definite preference for a specific density profile across different events.

\subsection{CSM Density Profile Preference}

We wish to determine whether a certain density profile (i.e. a certain $s$ and $\delta$ combination) is preferred by the data. To do this we use the Bayes Factor (BF) as a metric for model preference based on the evidence calculated by the nested sampling procedure.
Our results are presented in Table \ref{tab:modsel}. 

\begin{deluxetable*}{c|cccch}[!htb] \label{tab:modsel}
\tablecaption{Preferred density profiles and their BF metrics.}
\tablehead{
\colhead{Event} & \colhead{Preferred} & \colhead{Next Best} & \colhead{$\delta$ BF\tablenotemark{a}} & \colhead{$s$ BF\tablenotemark{b}} &
\nocolhead{Sample} \\
\colhead{} & \colhead{Model} & \colhead{Model} & \colhead{} & \colhead{} &
\nocolhead{} }
\startdata
ASASSN-14ms & $\delta\!=\!0, s\!=\!2$ & $\delta\!=\!2, s\!=\!2$ & 1.434 & 5.797 &  Gold\\
iPTF14aki & $\delta\!=\!0, s\!=\!0$ & $\delta\!=\!2, s\!=\!0$ & 1.054 & 224791.617 & Gold \\
PS1-12sk & $\delta\!=\!2, s\!=\!0$ & $\delta\!=\!0, s\!=\!0$ & 1.175 & 4.449 & Silver \\
SN\,2010al & $\delta\!=\!0, s\!=\!0$ & $\delta\!=\!2, s\!=\!0$ & 1.528 & 2305.459 & Gold \\
SN\,2014av & $\delta\!=\!2, s\!=\!0$ & $\delta\!=\!0, s\!=\!0$ & 1.255 & 8.112 & Gold\\
SN\,2015U & $\delta\!=\!2, s\!=\!2$ & $\delta\!=\!0, s\!=\!2$ & 7.154 & $1.251\times 10^{13}$ & Gold\\
SN\,2019kbj & $\delta\!=\!0, s\!=\!2$ & $\delta\!=\!0, s\!=\!2$ & 1.096 & 81.387 & Gold\\
SN\,2019uo & $\delta\!=\!2, s\!=\!0$ & $\delta\!=\!0, s\!=\!0$ & 13.388 & $1.615\times 10^{18}$ & Gold\\
SN\,2019wep & $\delta\!=\!0, s\!=\!2$ & $\delta\!=\!2, s\!=\!2$ & 1.285 & 16373.629 & Gold\\
SN\,2020nxt & $\delta\!=\!0, s\!=\!2$ & $\delta\!=\!2, s\!=\!2$ & $1.900\times 10^{7}$ & $9.158\times 10^{25}$ & Gold\\
SN\,2021foa & $\delta\!=\!2, s\!=\!0$ & $\delta\!=\!0, s\!=\!0$ & 656.9 & $9.766\times 10^{17}$ & Gold\\
\enddata
\tablenotetext{a}{Also represents the BF between the preferred model and the next-best model, since these differ only in $\delta$.}
\tablenotemark{b}{BF between the preferred CSM density profile $(s=0,2)$ to the less preferred one.}
\end{deluxetable*}

\begin{figure}
    \centering
    \includegraphics[width=0.45\textwidth]{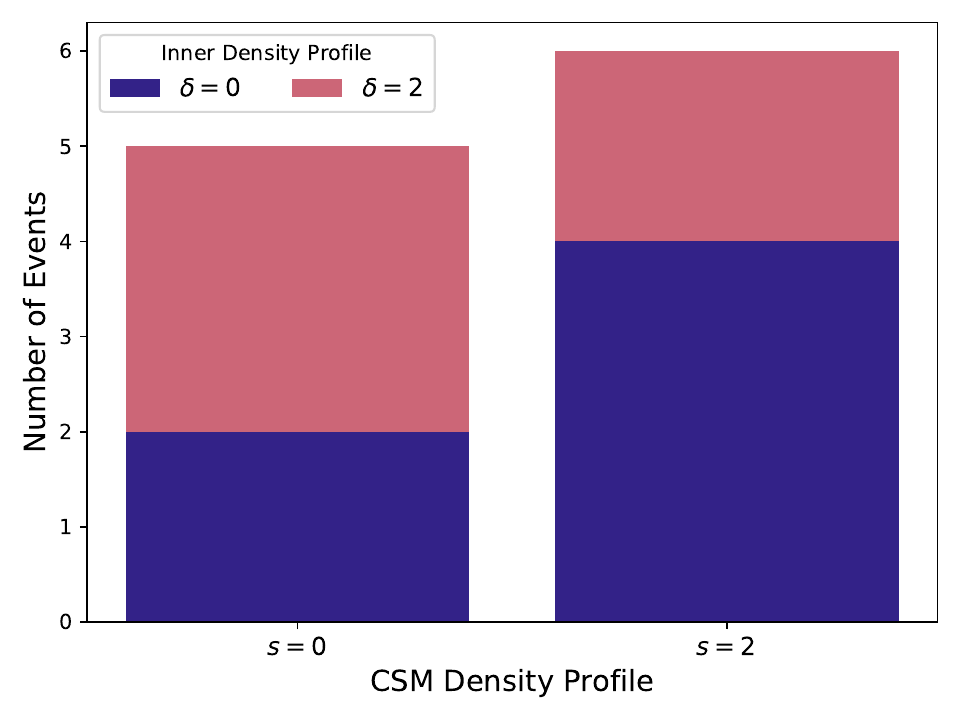}
    \caption{Preferred values of $s$ and $\delta$ based on a Bayes Factor analysis.}
    \label{fig:best_fit}
\end{figure}

We follow the interpretation in \cite{jeffreys98}, where a BF above 3 is considered substantial, while a BF above 100 is considered decisive. We find that various events show a substantial, and in many cases a decisive preference for a certain value of $s$, with some preferring a constant-velocity wind and some a constant-density shell CSM, in almost equal amounts (this is shown in the `$s$ BF' column in Table \ref{tab:modsel}). However, the data do not differentiate much between the two values of $\delta$ (this is shown in the `$\delta$ BF' column in Table \ref{tab:modsel}).
The distribution of the preferred fits between the two values of $s$ is shown in Figure \ref{fig:best_fit}.

The results in Table \ref{tab:modsel} reveal heterogeneity in the CSM structure of Ibn SNe, particularly different values of the CSM density profile $s$. This might indicate that multiple possible processes contribute to CSM formation for Ibn SNe. 
This is surprising given the observed bolometric light curve homogeneity (Fig. \ref{fig:LCstat}) and hints that different CSM structures might produce similar light curves in Ibn SNe. 

\begin{figure*}
    \centering
    \includegraphics[width=1.0\textwidth]{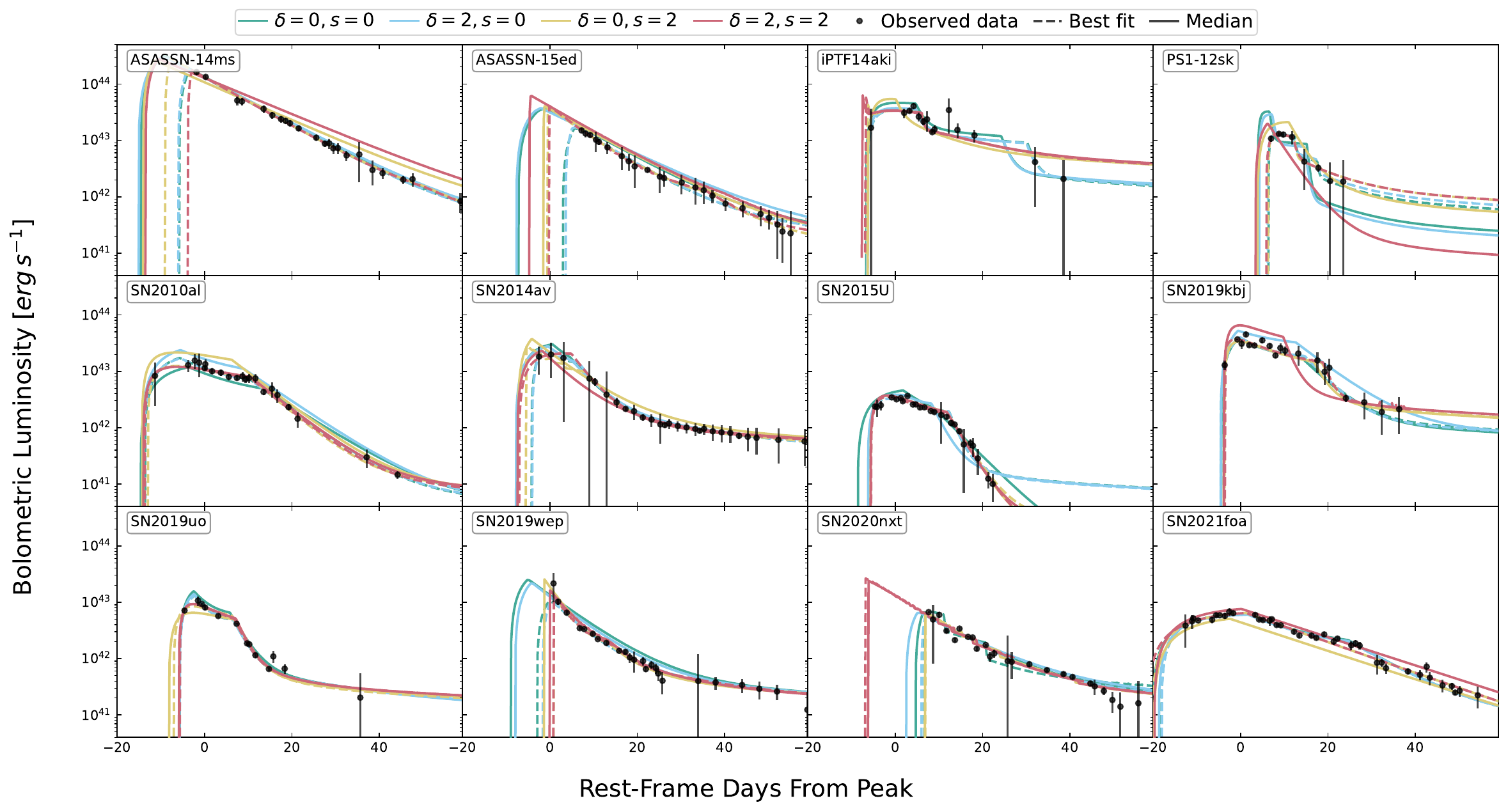}
    \caption{Comparison of models using the inferred parameters (derived from the median of each posterior) and of models of the best-fit parameters (i.e. those with the highest likelihood) for different density configurations.}
    \label{fig:pram_fits}
\end{figure*}

The Bayes factor provides a means of assessing the complete evidence, rather than relying solely on the inferred or best-fit parameter estimates, when determining the preferred density profile. 
This distinction becomes particularly clear when comparing the inferred parameter curves (i.e. the median of the posterior) with those corresponding to the best-fit parameters (i.e., the parameters of the model with the highest likelihood), as shown in Figure \ref{fig:pram_fits}.
For example, for ASASSN-14ms, the Bayes factor analysis favors the $s=2$ density profile. However, Figure \ref{fig:pram_fits} shows that, when considering the models from the inferred (i.e. median) parameters, the $s=0$ profile might seem preferred. When comparing the best-fit (i.e. highest likelihood) models, the distinction between the profiles becomes less pronounced.
This highlights the advantage of using the Bayes factor for quantifying the full, often complicated, statistical evidence.

An important caveat here is that the model we use assumes a spherically symmetric CSM. If the actual CSM geometry is asymmetric, then viewing angle effects could also play a role in why we do not find a single preferred density profile. 
However, if asymmetry has a dominant effect on the light curve structure, one might expect a higher diversity in light curve shapes than what is observed.

\subsection{Comparison to Published Results}

We first compare our results to those previously published for ASASSN-14ms and SN\,2019uo. For ASASSN-14ms, our values of $M_{Ni}$ and $M_{CSM}$ agree with those of \cite{vallely18} but disagree with those of \cite{wang21}. 
For SN\,2019uo, our values of $M_{Ni}$ are of the same order of magnitude as those of \cite{Gangopadhyay_2020} for the $s=2$ case, but are an order of magnitude larger for the $s=0$ case. Our values for $M_{CSM}$ are of the same order of magnitude as those of \cite{Gangopadhyay_2020} for both values of $s$.
Finally, while all three papers prefer a constant shell CSM for both events, our Bayes Factor analysis prefers a constant wind model for ASASSN-14ms and a constant shell model for SN\,2019uo. 
While these works used the same analytic models from \cite{chatzopoulos12} as those used here, differences in fitting methods and adopted priors across studies make them difficult to compare quantitatively. In addition, previous studies generally fit the observed magnitudes, whereas we fit derived bolometric light curves.

Our inferred ejecta and CSM masses are consistent within an order of magnitude with those reported by \cite{farias2026characterization}. Our CSM masses extend to higher values, up to $\sim 0.5M_{\odot}$, compared to $\sim 0.1M_\odot$ in their study. 
Overall, both studies point towards relatively low ejecta and CSM masses for Type Ibn SNe.
A more substantial difference arises in the ejecta velocities, $v_{ej}$, for which we derive higher values of $~3-18\times 10^3$km\,s$^{-1}$ in comparison to their $5\times10^3$ km\,s$^{-1}$.
One possible explanation for this difference is the choice of prior. \cite{farias2026characterization} use a Gaussian prior centered around $6\times 10^3$km\,s$^{-1}$, while here we use a broader flat prior.

Furthermore, while \cite{farias2026characterization} also employ the model of \cite{chatzopoulos12}, they fit multi-band photometry, whereas our analysis fits the bolometric light curves.
This, together with additional differences in priors and the differences in treating $s$, which they model as a continuous parameter compared to our fixed values, make it difficult to perform quantitative comparisons between their and our results.

\subsection{$\gamma$-ray deposition}

The $\gamma$-ray deposition histories, which only relate to the radioactive decay dominated section of the light curve, occupy a part of phase space that is between stripped envelope SNe IIb/Ib/Ic and H-rich SNe IIP (Fig. \ref{fig:gamma_dep}), and are quite scattered there. A larger sample of SNe Ibn with both well-determined explosion epochs and late time bolometric light curves will help elucidate these demographics. The $^{56}$Ni masses derived in this method are consistent within the errors to those derived by the RD+CSM model fitting.

\section{Summary and Conclusions}
\label{sec:conc}

We presented a sample study of Type Ibn bolometric light curves, analyzed their properties and fit various models to them. 
We find that the bolometric light curves show surprising homogeneity, and we calculate a Type Ibn bolometric light curve template. Additionally, we find that the temperature evolution shows similarities with that of Type II SNe.

We confirm previous results that Type Ibn bolometric light curves can not be explained by the radioactive decay of $^{56}$Ni alone, but that a combined RD+CSM interaction power source can explain the data. 
Type Ibn events exhibit a narrower distribution of $M_{ej}$ and $M_{Ni}$ compared to Type Ib/c SNe, having $M_{ej}\lesssim1M_{\odot}$ and $M_{Ni}\lesssim0.1M_{\odot}$, but a broader spread in the ratio $M_{Ni}/M_{ej}$ reaching $\sim$0.8 in some events for some CSM density profiles. We find typical CSM masses of $\lesssim0.5M_{\odot}$.
Examining correlations among the physical parameters, we find that a wind-type ($s=2$) CSM leads to stronger correlations as compared to the shell-type ($s=0$) CSM, assuming all events have the same type of CSM. 
However, while events individually show a clear preference for either wind or shell CSM density profiles, there is no uniform preference across the sample.

For a few events with sufficient late-time photometry, we analyzed the $\gamma$-deposition histories. Our analysis reveals that the physical parameters governing the the late-time part of the light curve for these events place them in a part of phase space between stripped envelope and H-rich SNe.

In our parameter regime, we find that different physical parameters affect different regions of the light curve. Notably $v_{ej}$ strongly affects the peak luminosity, $M_{CSM}$ has a large effect on the decay structure, while $M_{Ni}$ dictates the late-time luminosity. In contrast, the light curve is less sensitive to $\rho_{in}$ and $r_{in, csm}$. 

Early-time measurements, especially before peak, are critical for constraining CSM parameters, while late-time measurements (together with good explosion time estimates) are important for constraining the radioactive decay contribution. As larger samples of Ibn bolometric light curves become available, the framework and analysis presented here will be useful for better quantifying both the homogeneity and diversity of their explosion and CSM parameters, and through them hopefully constrain the puzzling progenitor systems of these SNe.

\begin{acknowledgments}
T.B.-A. and I.A. acknowledge support from the European Research Council (ERC) under the European Union’s Horizon 2020 research and innovation program (grant agreement number 852097). I.A. acknowledges further support from the Pazy Foundation (grant number 216312). 

This work made use of the NASA/IPAC Extragalactic Database (NED), which is funded by the National Aeronautics and Space Administration and operated by the Jet Propulsion Laboratory, California Institute of Technology, under contract with NASA.
\end{acknowledgments}

\software{
astropy \citep{astropy},
emcee \citep{emcee},
dynsety \citep{dynesty},
lightcurve\_fitting \citep{lcfit},
bolometric\_modelling \citep{bolmod}.
}

\pagebreak

\appendix

\section{RD Model inferred Values} \label{apend:post}
The inferred parameter values for the RD model are listed in Table \ref{tab:RD_p}. 

\begin{deluxetable}{cccccc}[!h]
\tablecaption{Best fit parameters for the RD model. For each event, the first row corresponds to no constraints on $M_{Ni}$, while the second includes the constraint of $M_{Ni}<M_{ej}$.} \label{tab:RD_p}
\tablehead{
\colhead{Event} & \colhead{$M_{Ni}$} & \colhead{$M_{ej}$} & \colhead{$v_{ej}$} & \colhead{$\kappa_{opt}$} & \colhead{$t_{0}$}\\
    & \colhead{$(M_{\odot})$} & \colhead{$(M_{\odot})$} & \colhead{$(10^3$\,km\,s$^{-1})$} & \colhead{(cm$^2$\, g$^{-1}$)} & \colhead{(days)}}
\startdata
ASASSN-14ms & $3.18_{-0.1}^{+0.11}$ & $0.4_{-0.21}^{+0.21}$ & $15.0_{-4.6}^{+3.5}$ & $0.027_{-0.005}^{+0.012}$ & $-6.22_{-0.29}^{+0.27}$ \\
 & $3.17_{-0.1}^{+0.11}$ & $10.5_{-4.9}^{+5.0}$ & $77.0_{-21.0}^{+16.0}$ & $0.0053_{-0.001}^{+0.002}$ & $-6.22_{-0.28}^{+0.27}$ \\
% ---
ASASSN-15ed & $0.47_{-0.08}^{+0.21}$ & $0.45_{-0.25}^{+0.32}$ & $14.9_{-5.8}^{+3.7}$ & $0.03_{-0.02}^{+0.15}$ & $-3.5_{-2.3}^{+1.8}$ \\
 & $0.48_{-0.08}^{+0.2}$ & $9.2_{-5.9}^{+6.8}$ & $68.0_{-28.0}^{+19.0}$ & $0.007_{-0.004}^{+0.025}$ & $-3.5_{-2.3}^{+1.8}$ \\
 % ---
iPTF14aki & $1.41_{-0.22}^{+0.36}$ & $0.24_{-0.15}^{+0.2}$ & $14.4_{-5.7}^{+4.0}$ & $0.19_{-0.09}^{+0.2}$ & $-9.4_{-1.0}^{+1.0}$ \\
 & $1.43_{-0.23}^{+0.43}$ & $5.5_{-3.7}^{+5.1}$ & $70.0_{-29.0}^{+21.0}$ & $0.041_{-0.02}^{+0.055}$ & $-9.3_{-1.1}^{+1.1}$ \\
% ---
PS1-12sk & $0.49_{-0.15}^{+0.21}$ & $0.084_{-0.04}^{+0.082}$ & $15.6_{-5.1}^{+3.2}$ & $0.44_{-0.28}^{+0.38}$ & $2.72_{-0.66}^{+0.57}$ \\
 & $0.54_{-0.17}^{+0.28}$ & $1.9_{-0.8}^{+1.9}$ & $80.0_{-23.0}^{+15.0}$ & $0.102_{-0.064}^{+0.1}$ & $2.8_{-0.63}^{+0.58}$ \\
% ---
SN2006jc & $0.54_{-0.14}^{+0.1}$ & $0.301_{-0.078}^{+0.082}$ & $17.3_{-3.9}^{+2.0}$ & $0.79_{-0.31}^{+0.15}$ & $1.12_{-0.56}^{+0.55}$ \\
 & $1.3_{-1.1}^{+0.5}$ & $2.4_{-0.7}^{+1.1}$ & $82.0_{-51.0}^{+14.0}$ & $0.57_{-0.52}^{+0.21}$ & $0.8_{-0.6}^{+2.1}$ \\
% ---
SN2010al & $1.11_{-0.9}^{+0.06}$ & $0.2_{-0.0}^{+4.3}$ & $19.0_{-11.0}^{+1.0}$ & $0.95_{-0.39}^{+0.04}$ & $-11.38_{-0.26}^{+0.03}$ \\
 & $2.05_{-0.26}^{+0.21}$ & $2.49_{-0.27}^{+0.35}$ & $93.4_{-9.1}^{+4.8}$ & $0.457_{-0.061}^{+0.041}$ & $-11.367_{-0.044}^{+0.02}$ \\
% ---
SN2011hw & $1.114_{-0.066}^{+0.08}$ & $3.4_{-1.7}^{+1.7}$ & $15.3_{-4.5}^{+3.3}$ & $0.29_{-0.07}^{+0.12}$ & $-4.74_{-0.93}^{+0.87}$ \\
 & $1.124_{-0.067}^{+0.085}$ & $8.3_{-5.3}^{+7.4}$ & $23.9_{-9.6}^{+9.1}$ & $0.18_{-0.05}^{+0.12}$ & $-4.73_{-0.91}^{+0.86}$ \\
% ---
SN2014av & $0.8_{-0.35}^{+0.54}$ & $0.46_{-0.25}^{+0.61}$ & $15.8_{-5.3}^{+3.1}$ & $0.24_{-0.14}^{+0.25}$ & $-18.1_{-0.5}^{+1.2}$ \\
 & $0.97_{-0.39}^{+0.8}$ & $7.4_{-3.8}^{+7.0}$ & $72.0_{-28.0}^{+19.0}$ & $0.068_{-0.035}^{+0.066}$ & $-18.2_{-0.4}^{+1.0}$ \\
% ---
SN2015G & $0.024_{-0.001}^{+0.089}$ & $1.1_{-0.9}^{+3.6}$ & $9.6_{-6.1}^{+6.9}$ & $0.0_{-0.0}^{+0.26}$ & $5.0_{-24.0}^{+1.0}$ \\
 & $0.023_{-0.001}^{+0.015}$ & $10.1_{-6.7}^{+6.8}$ & $22.0_{-8.8}^{+6.8}$ & $0.001_{-0.0}^{+0.017}$ & $5.1_{-8.2}^{+0.4}$ \\
% ---
SN2015U & $0.07_{-0.0}^{+0.23}$ & $0.23_{-0.03}^{+0.27}$ & $1.0_{-0.0}^{+18.0}$ & $0.0_{-0.0}^{+0.97}$ & $-5.5_{-4.3}^{+0.0}$ \\
 & $0.486_{-0.069}^{+0.084}$ & $1.77_{-0.76}^{+0.95}$ & $77.0_{-22.0}^{+16.0}$ & $0.53_{-0.14}^{+0.21}$ & $-8.76_{-0.31}^{+0.3}$ \\
% ---
SN2019kbj & $0.776_{-0.015}^{+0.016}$ & $0.58_{-0.39}^{+0.39}$ & $14.2_{-6.0}^{+4.1}$ & $0.017_{-0.004}^{+0.012}$ & $-5.32_{-0.17}^{+0.16}$ \\
 & $0.776_{-0.015}^{+0.016}$ & $3.0_{-3.0}^{+10.0}$ & $32.0_{-24.0}^{+36.0}$ & $0.007_{-0.004}^{+0.022}$ & $-5.32_{-0.18}^{+0.17}$ \\
% ---
SN2019uo & $0.2_{-0.13}^{+0.01}$ & $0.02_{-0.02}^{+0.27}$ & $2.2_{-1.0}^{+3.6}$ & $0.056_{-0.054}^{+0.089}$ & $-5.9_{-1.2}^{+0.1}$ \\
 & $0.2_{-0.1}^{+1.3}$ & $4.9_{-4.2}^{+8.8}$ & $71.0_{-61.0}^{+24.0}$ & $0.0_{-0.0}^{+0.62}$ & $-6.51_{-0.53}^{+0.68}$ \\
% ---
SN2019wep & $0.9_{-0.8}^{+1.1}$ & $0.2_{-0.1}^{+3.6}$ & $17.7_{-5.4}^{+1.8}$ & $0.26_{-0.26}^{+0.38}$ & $-13.0_{-1.0}^{+12.0}$ \\
 & $1.29_{-0.6}^{+0.53}$ & $2.8_{-0.8}^{+2.6}$ & $86.0_{-23.0}^{+10.0}$ & $0.08_{-0.044}^{+0.055}$ & $-13.34_{-0.69}^{+0.89}$ \\
% ---
SN2020nxt & $0.533_{-0.062}^{+0.05}$ & $0.34_{-0.17}^{+0.18}$ & $14.8_{-4.3}^{+3.5}$ & $0.05_{-0.03}^{+0.05}$ & $-9.93_{-0.18}^{+0.39}$ \\
 & $0.5_{-0.39}^{+0.08}$ & $1.5_{-1.0}^{+2.4}$ & $28.0_{-18.0}^{+19.0}$ & $0.024_{-0.017}^{+0.031}$ & $-10.0_{-0.0}^{+12.0}$ \\
% ---
SN2021foa & $0.7412_{-0.0091}^{+0.0066}$ & $0.5078_{-0.0093}^{+0.0098}$ & $19.87_{-0.26}^{+0.1}$ & $0.993_{-0.014}^{+0.005}$ & $-17.12_{-0.12}^{+0.12}$ \\
 & $1.76_{-0.14}^{+0.14}$ & $3.85_{-0.7}^{+0.75}$ & $89.0_{-11.0}^{+8.0}$ & $0.87_{-0.1}^{+0.09}$ & $-15.4_{-0.2}^{+0.17}$ \\
\enddata
\end{deluxetable}
\onecolumngrid

\pagebreak

\section{Parameter Correlation p-value Matrices} \label{app:correlations}
\begin{figure}[!h]
    \centering
    \includegraphics[width=0.9\textwidth]{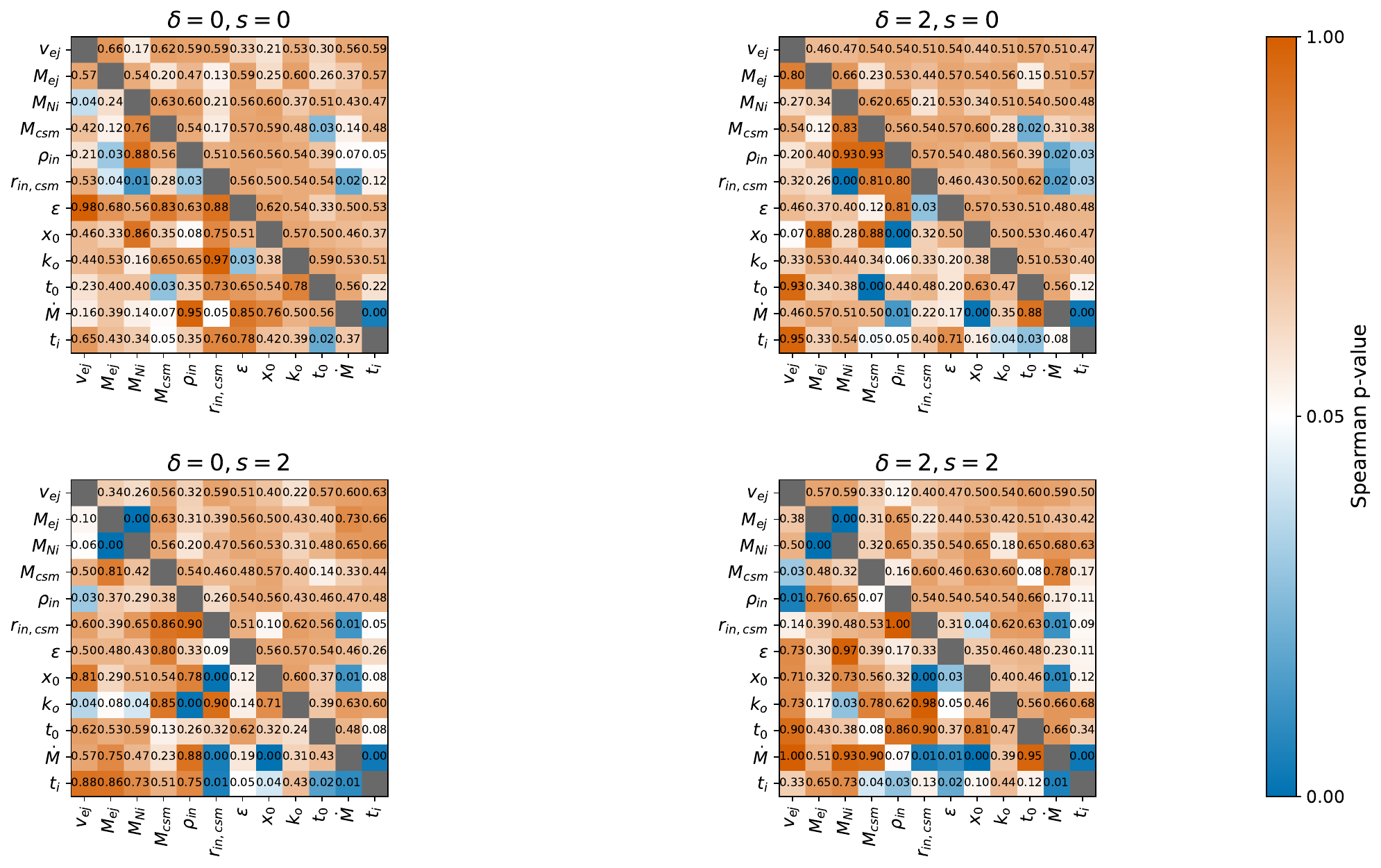}
    \caption{The inter-event correlation p-value matrices. The values below the diagonal refer to correlations of the inferred parameters from Table \ref{tab:RDCSM_p}, while the values above the diagonal refer to correlations of the MC-sampled parameters from the posteriors.}
    \label{fig:corr_p}
\end{figure}

The p-values for the parameter correlation matrices of Figure~\ref{fig:corr} for the RD+CSM fits are presented in Figure \ref{fig:corr_p}.

\pagebreak

\section{RD+CSM Model Posterior Distributions} \label{apend:corner}
\begin{figure}[!h]
    \includegraphics[width=0.9\textwidth]{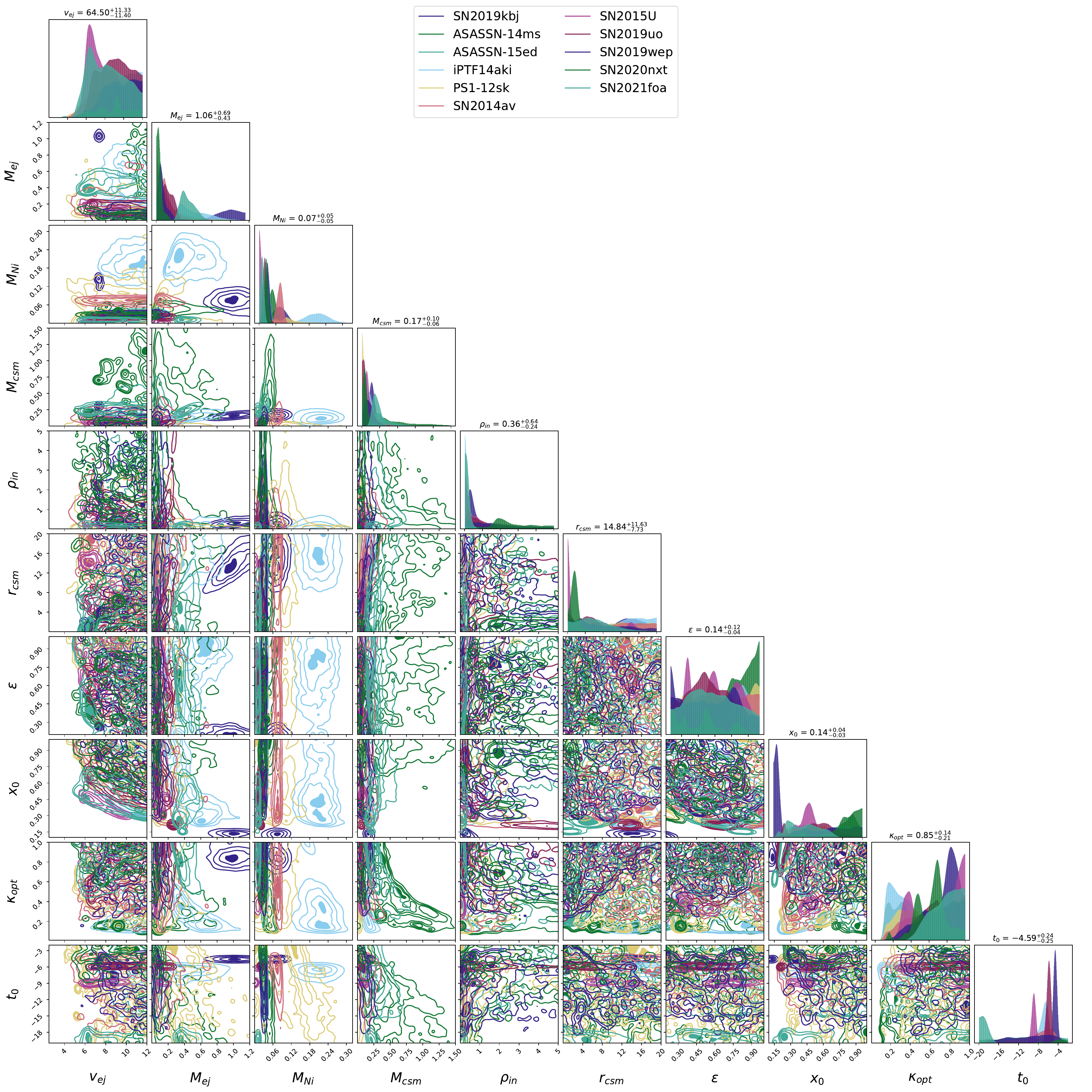}
    \caption{RD+CSM corner plot for the $n=7, s=0, \delta=0$ case.}
    \label{fig:ccp_00}
\end{figure}

\begin{figure}[!h]
    \includegraphics[width=0.9\textwidth]{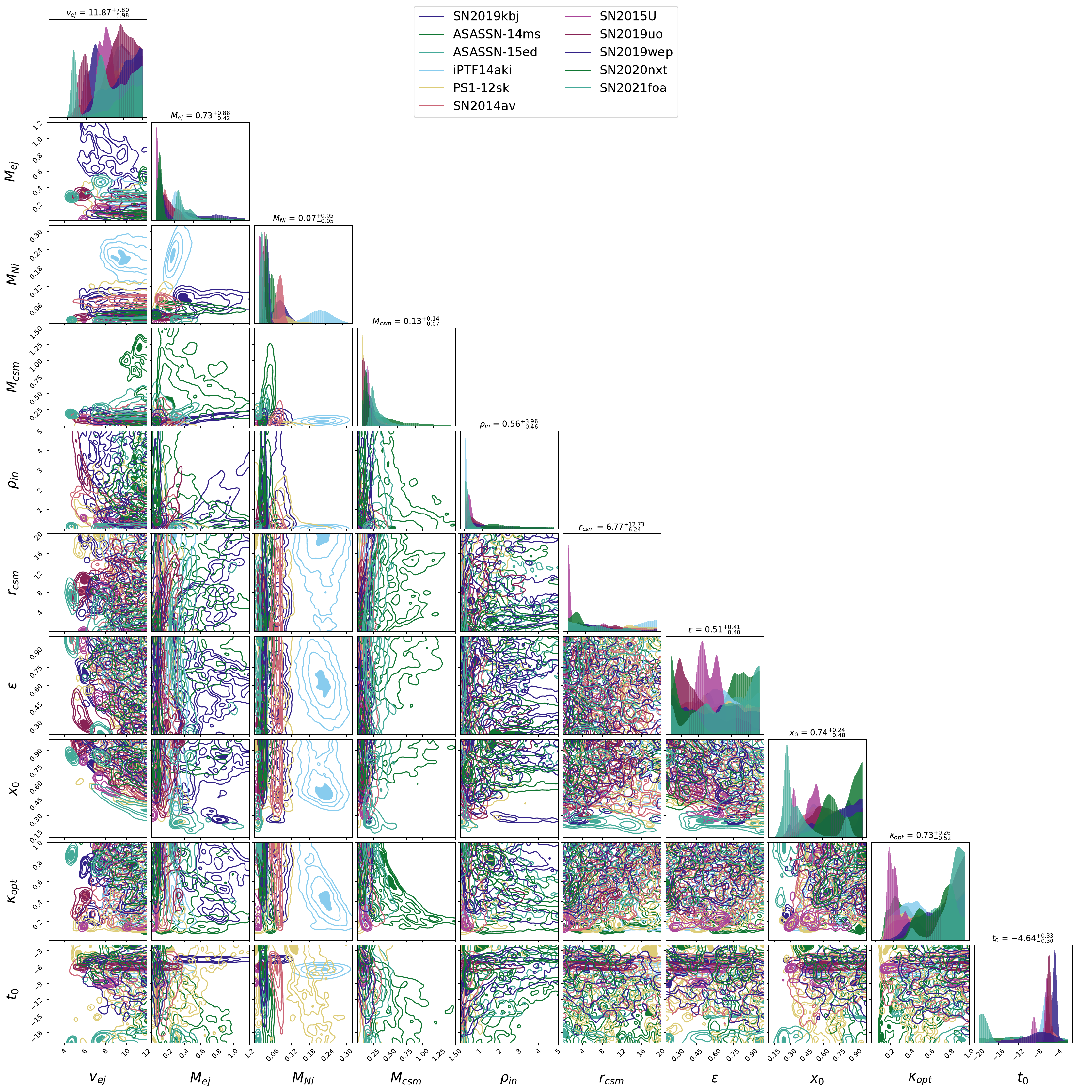}
    \caption{RD+CSM corner plot for the $n=7, s=0, \delta=2$ case.}
    \label{fig:ccp_20}
\end{figure}

\begin{figure}[!h]
    \includegraphics[width=0.9\textwidth]{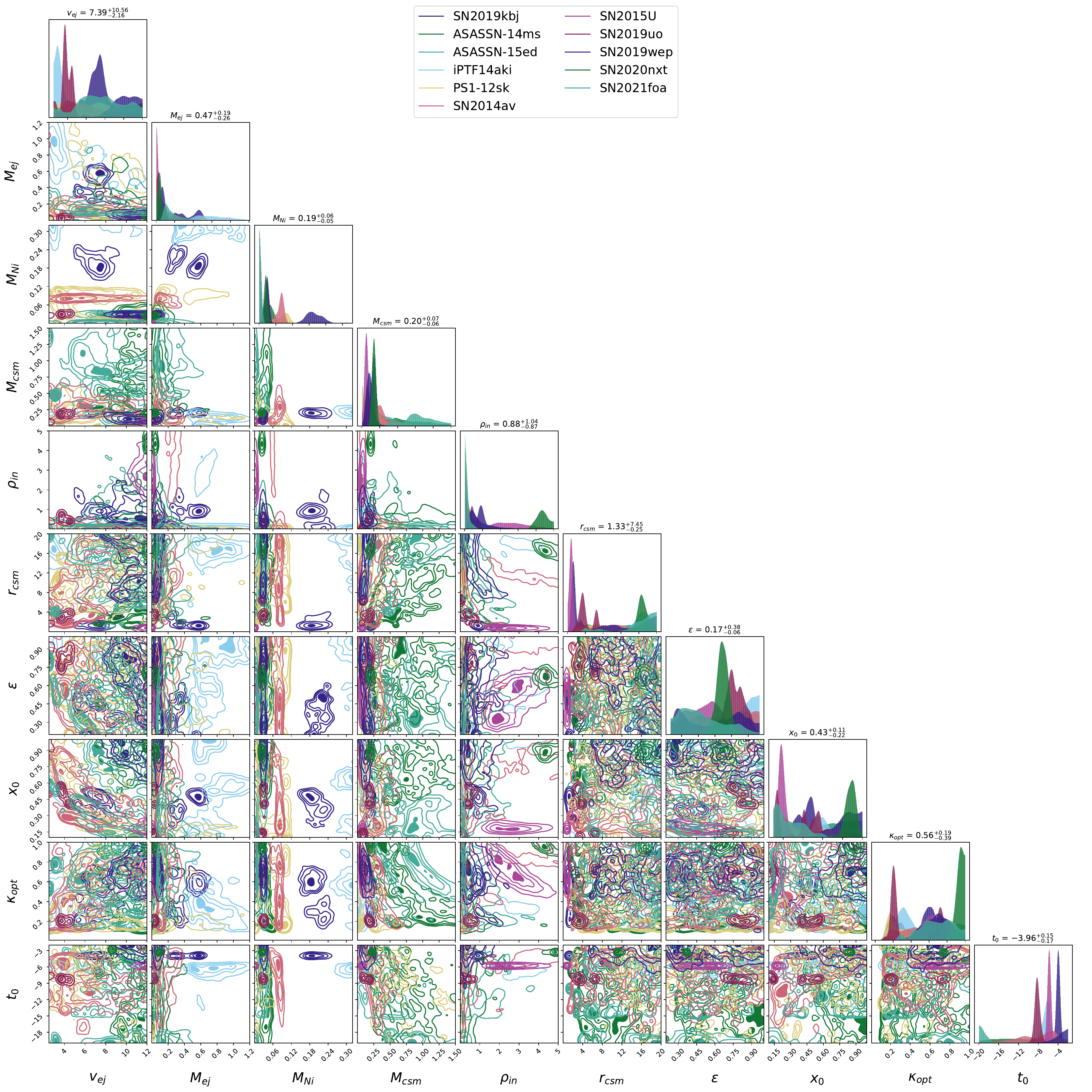}
    \caption{RD+CSM corner plot for the $n=7, s=2, \delta=0$ case.}
    \label{fig:ccp_02}
\end{figure}

\begin{figure}[!h]
    \includegraphics[width=0.9\textwidth]{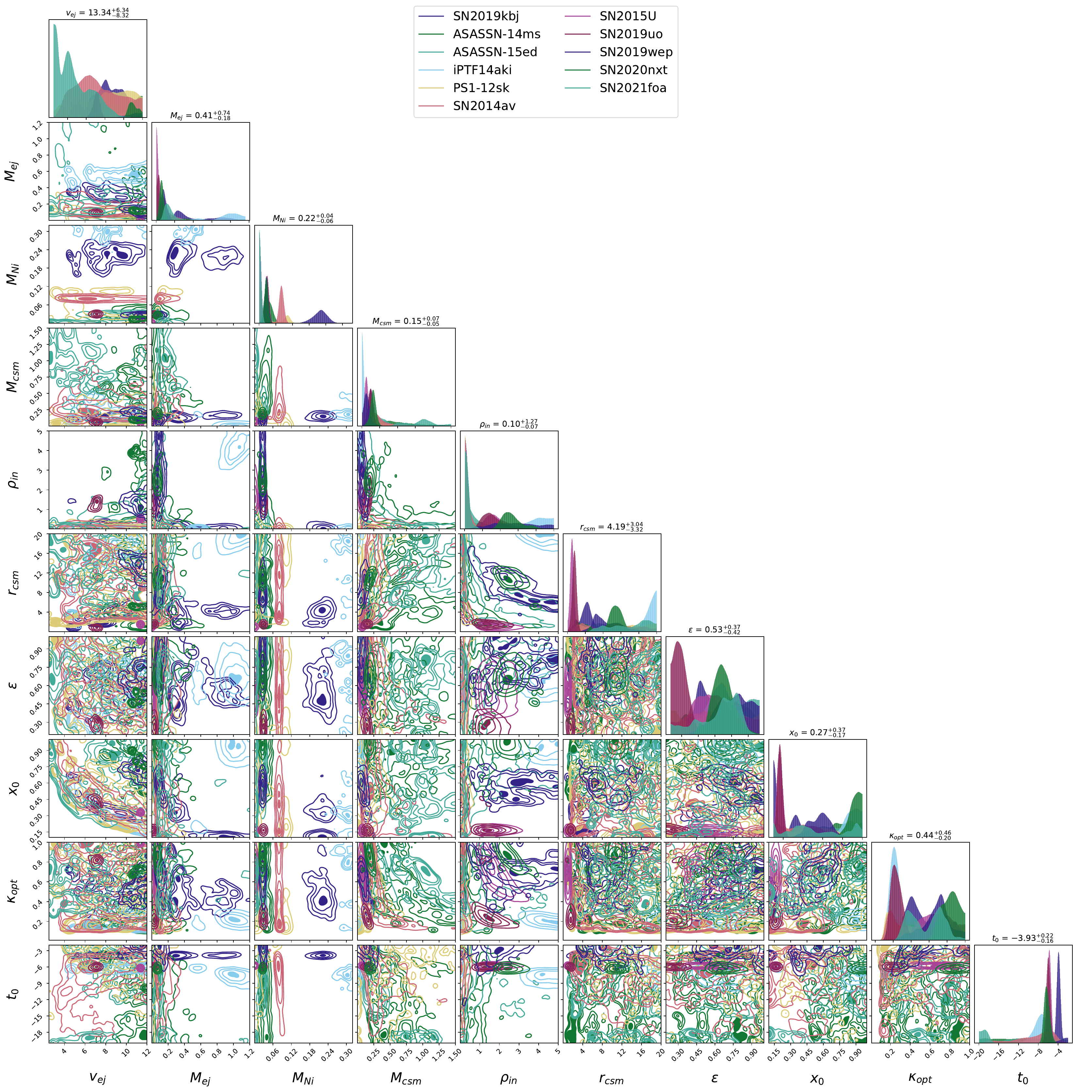}
    \caption{RD+CSM corner plot for the $n=7, s=2, \delta=2$ case.}
    \label{fig:ccp_22}
\end{figure}

The corner plots for the RD+CSM model fits for all events are shown in Figures \ref{fig:ccp_00}--\ref{fig:ccp_22}. 

\bibliography{References}{}

@article{Gangopadhyay_2020,
	doi = {10.3847/1538-4357/ab6328},
	url = {https://doi.org/10.3847/1538-4357/ab6328},
	year = 2020,
	month = {2},
	publisher = {American Astronomical Society},
	volume = {889},
	number = {2},
	pages = {170},
	author = {Anjasha Gangopadhyay and Kuntal Misra and Daichi Hiramatsu and Shan-Qin Wang and Griffin Hosseinzadeh},
	title = {Flash Ionization Signatures in the Type Ibn Supernova {SN} 2019uo},
	journal = {The Astrophysical Journal}
}

@ARTICLE{Kiewe2012,
       author = {{Kiewe}, Michael and {Gal-Yam}, Avishay and {Arcavi}, Iair and {Leonard}, Douglas C. and {Emilio Enriquez}, J. and {Cenko}, S. Bradley and {Fox}, Derek B. and {Moon}, Dae-Sik and {Sand}, David J. and {Soderberg}, Alicia M. and {CCCP}, The},
        title = "{Caltech Core-Collapse Project (CCCP) Observations of Type IIn Supernovae: Typical Properties and Implications for Their Progenitor Stars}",
      journal = {\apj},
         year = 2012,
        month = jan,
       volume = {744},
       number = {1},
          eid = {10},
        pages = {10},
          doi = {10.1088/0004-637X/744/1/10},
archivePrefix = {arXiv},
       eprint = {1010.2689},
 primaryClass = {astro-ph.CO},
       adsurl = {https://ui.adsabs.harvard.edu/abs/2012ApJ...744...10K}
}

@ARTICLE{Gal-Yam2024,
       author = {{Gal-Yam}, A. and {Yaron}, O. and {Schulze}, S.},
        title = "{Introducing a new supernova classification type: SN Ien}",
      journal = {Transient Name Server AstroNote},
         year = 2024,
        month = sep,
       volume = {239},
        pages = {1},
       adsurl = {https://ui.adsabs.harvard.edu/abs/2024TNSAN.239....1G}
}

@ARTICLE{Pellegrino2022,
       author = {{Pellegrino}, C. and {Howell}, D.~A. and {Terreran}, G. and {Arcavi}, I. and {Bostroem}, K.~A. and {Brown}, P.~J. and {Burke}, J. and {Dong}, Y. and {Gilkis}, A. and {Hiramatsu}, D. and {Hosseinzadeh}, G. and {McCully}, C. and {Modjaz}, M. and {Newsome}, M. and {Gonzalez}, E. Padilla and {Pritchard}, T.~A. and {Sand}, D.~J. and {Valenti}, S. and {Williamson}, M.},
        title = "{The Diverse Properties of Type Icn Supernovae Point to Multiple Progenitor Channels}",
      journal = {\apj},
         year = 2022,
        month = oct,
       volume = {938},
       number = {1},
          eid = {73},
        pages = {73},
          doi = {10.3847/1538-4357/ac8ff6},
archivePrefix = {arXiv},
       eprint = {2205.07894},
 primaryClass = {astro-ph.HE},
       adsurl = {https://ui.adsabs.harvard.edu/abs/2022ApJ...938...73P}
}

@ARTICLE{Nakar2010,
       author = {{Nakar}, Ehud and {Sari}, Re'em},
        title = "{Early Supernovae Light Curves Following the Shock Breakout}",
      journal = {\apj},
         year = 2010,
        month = dec,
       volume = {725},
       number = {1},
        pages = {904-921},
          doi = {10.1088/0004-637X/725/1/904},
archivePrefix = {arXiv},
       eprint = {1004.2496},
 primaryClass = {astro-ph.HE},
       adsurl = {https://ui.adsabs.harvard.edu/abs/2010ApJ...725..904N}
}

@ARTICLE{Rabinak2011,
       author = {{Rabinak}, Itay and {Waxman}, Eli},
        title = "{The Early UV/Optical Emission from Core-collapse Supernovae}",
      journal = {\apj},
         year = 2011,
        month = feb,
       volume = {728},
       number = {1},
          eid = {63},
        pages = {63},
          doi = {10.1088/0004-637X/728/1/63},
archivePrefix = {arXiv},
       eprint = {1002.3414},
 primaryClass = {astro-ph.HE},
       adsurl = {https://ui.adsabs.harvard.edu/abs/2011ApJ...728...63R}
}

@ARTICLE{Gal-Yam2014,
       author = {{Gal-Yam}, Avishay and {Arcavi}, I. and {Ofek}, E.~O. and {Ben-Ami}, S. and {Cenko}, S.~B. and {Kasliwal}, M.~M. and {Cao}, Y. and {Yaron}, O. and {Tal}, D. and {Silverman}, J.~M. and {Horesh}, A. and {De Cia}, A. and {Taddia}, F. and {Sollerman}, J. and {Perley}, D. and {Vreeswijk}, P.~M. and {Kulkarni}, S.~R. and {Nugent}, P.~E. and {Filippenko}, A.~V. and {Wheeler}, J.~C.},
        title = "{A Wolf-Rayet-like progenitor of SN 2013cu from spectral observations of a stellar wind}",
      journal = {\nat},
         year = 2014,
        month = may,
       volume = {509},
       number = {7501},
        pages = {471-474},
          doi = {10.1038/nature13304},
archivePrefix = {arXiv},
       eprint = {1406.7640},
 primaryClass = {astro-ph.HE},
       adsurl = {https://ui.adsabs.harvard.edu/abs/2014Natur.509..471G}
}

@ARTICLE{Gal-Yam2022,
       author = {{Gal-Yam}, A. and {Bruch}, R. and {Schulze}, S. and {Yang}, Y. and {Perley}, D.~A. and {Irani}, I. and {Sollerman}, J. and {Kool}, E.~C. and {Soumagnac}, M.~T. and {Yaron}, O. and {Strotjohann}, N.~L. and {Zimmerman}, E. and {Barbarino}, C. and {Kulkarni}, S.~R. and {Kasliwal}, M.~M. and {De}, K. and {Yao}, Y. and {Fremling}, C. and {Yan}, L. and {Ofek}, E.~O. and {Fransson}, C. and {Filippenko}, A.~V. and {Zheng}, W. and {Brink}, T.~G. and {Copperwheat}, C.~M. and {Foley}, R.~J. and {Brown}, J. and {Siebert}, M. and {Leloudas}, G. and {Cabrera-Lavers}, A.~L. and {Garcia-Alvarez}, D. and {Marante-Barreto}, A. and {Frederick}, S. and {Hung}, T. and {Wheeler}, J.~C. and {Vink{\'o}}, J. and {Thomas}, B.~P. and {Graham}, M.~J. and {Duev}, D.~A. and {Drake}, A.~J. and {Dekany}, R. and {Bellm}, E.~C. and {Rusholme}, B. and {Shupe}, D.~L. and {Andreoni}, I. and {Sharma}, Y. and {Riddle}, R. and {van Roestel}, J. and {Knezevic}, N.},
        title = "{A WC/WO star exploding within an expanding carbon-oxygen-neon nebula}",
      journal = {\nat},
         year = 2022,
        month = jan,
       volume = {601},
       number = {7892},
        pages = {201-204},
          doi = {10.1038/s41586-021-04155-1},
archivePrefix = {arXiv},
       eprint = {2111.12435},
 primaryClass = {astro-ph.SR},
       adsurl = {https://ui.adsabs.harvard.edu/abs/2022Natur.601..201G}
}

@article{Hosseinzadeh_2017,
	doi = {10.3847/1538-4357/836/2/158},
	url = {https://doi.org/10.3847/1538-4357/836/2/158},
	year = 2017,
	month = {2},
	publisher = {American Astronomical Society},
	volume = {836},
	number = {2},
	pages = {158},
	author = {Griffin Hosseinzadeh and Iair Arcavi and Stefano Valenti and Curtis McCully and D. Andrew Howell and Joel Johansson},
	title = {Type Ibn Supernovae Show Photometric Homogeneity and Spectral Diversity at Maximum Light},
	journal = {The Astrophysical Journal},
}

@article{pastorello2007,
  title={A giant outburst two years before the core-collapse of a massive star},
  author={Pastorello, A and Smartt, SJ and Mattila, S and Eldridge, JJ and Young, D and Itagaki, K and Yamaoka, H and Navasardyan, H and Valenti, S and Patat, F and others},
  journal={Nature},
  volume={447},
  number={7146},
  pages={829--832},
  year={2007},
  publisher={Nature Publishing Group}
}

@ARTICLE{classification,
     author = {{Hiramatsu}, D. and {Arcavi}, I. and {Burke}, J. and {Hosseinzadeh}, G. and {Howell}, D.~A. and {McCully}, C. and {Pellegrino}, C. and {Valenti}, S.},
    title = "{Global SN Project Transient Classification Report for 2019-07-03}",
    journal = {Transient Name Server Classification Report},
    year = 2019,
    month = jul,
    volume = {2019-1137},
    pages = {1},
    adsurl = {https://ui.adsabs.harvard.edu/abs/2019TNSCR1137....1H}
}

@ARTICLE{discovery,
    author = {{Tonry}, J. and {Denneau}, L. and {Heinze}, A. and {Weiland}, H. and {Flewelling}, H. and {Stalder}, B. and {Rest}, A. and {Stubbs}, C. and {Smith}, K.~W. and {Smartt}, S.~J. and {Young}, D.~R. and {Srivastav}, S. and {McBrien}, O. and {O'Neill}, D. and {Clark}, P. and {Fulton}, M. and {Gillanders}, J. and {Chen}, T.~W. and {Wright}, D.~E.},
    title = "{ATLAS Transient Discovery Report for 2019-07-02}",
    journal = {Transient Name Server Discovery Report},
    year = 2019,
    month = jul,
    volume = {2019-1121},
    pages = {1},
    adsurl = {https://ui.adsabs.harvard.edu/abs/2019TNSTR1121....1T}
}

@software{lcfit,
  author       = {Hosseinzadeh, Griffin and
                  Bostroem, K. Azalee and
                  Ben-Ami, Tom and
                  Gomez, Sebastian},
  title        = {Light Curve Fitting v0.10.0},
  month        = may,
  year         = 2024,
  publisher    = {Zenodo},
  version      = {v0.10.0},
  doi          = {10.5281/zenodo.11405219},
  url          = {https://doi.org/10.5281/zenodo.11405219},
}

@article{arnett82,
  title={Type I supernovae. I-Analytic solutions for the early part of the light curve},
  author={Arnett, W David},
  journal={The Astrophysical Journal},
  volume={253},
  pages={785--797},
  year={1982}
}

@article{schlegel90,
  title={A new subclass of Type II supernovae?},
  author={Schlegel, Eric M},
  journal={Monthly Notices of the Royal Astronomical Society},
  volume={244},
  pages={269--271},
  year={1990}
}

@article{filippenko97,
  title={Optical spectra of supernovae},
  author={Filippenko, Alexei V},
  journal={Annual Review of Astronomy and Astrophysics},
  volume={35},
  number={1},
  pages={309--355},
  year={1997},
  publisher={Annual Reviews 4139 El Camino Way, PO Box 10139, Palo Alto, CA 94303-0139, USA}
}

@article{valenti08,
    author = {Valenti, S. and Benetti, S. and Cappellaro, E. and Patat, F. and Mazzali, P. and Turatto, M. and Hurley, K. and Maeda, K. and Gal-Yam, A. and Foley, R. J. and Filippenko},
    title = "{The broad-lined Type Ic supernova 2003jd*}",
    journal = {Monthly Notices of the Royal Astronomical Society},
    volume = {383},
    number = {4},
    pages = {1485-1500},
    year = {2007},
    month = {12},
    issn = {0035-8711},
    doi = {10.1111/j.1365-2966.2007.12647.x},
    url = {https://doi.org/10.1111/j.1365-2966.2007.12647.x},
    eprint = {https://academic.oup.com/mnras/article-pdf/383/4/1485/4877283/mnras0383-1485.pdf}
}

@article{pastorello08,
  title={Massive stars exploding in a He-rich circumstellar medium--I. Type Ibn (SN 2006jc-like) events},
  author={Pastorello, Andrea and Mattila, Seppo and Zampieri, L and Della Valle, M and Smartt, SJ and Valenti, Stefano and Agnoletto, I and Benetti, S and Benn, CR and Branch, D and others},
  journal={Monthly Notices of the Royal Astronomical Society},
  volume={389},
  number={1},
  pages={113--130},
  year={2008},
  publisher={The Royal Astronomical Society}
}

@article{pastorello08b,
  title={Massive stars exploding in a He-rich circumstellar medium--II. The transitional case of SN 2005la},
  author={Pastorello, Andrea and Quimby, RM and Smartt, SJ and Mattila, Seppo and Navasardyan, H and Crockett, RM and Elias-Rosa, N and Mondol, P and Wheeler, JC and Young, DR},
  journal={Monthly Notices of the Royal Astronomical Society},
  volume={389},
  number={1},
  pages={131--140},
  year={2008},
  publisher={The Royal Astronomical Society}
}

@article{chatzopoulos12,
  title={Generalized semi-analytical models of supernova light curves},
  author={Chatzopoulos, Emmanouil and Wheeler, J Craig and Vinko, Jozsef},
  journal={The Astrophysical Journal},
  volume={746},
  number={2},
  pages={121},
  year={2012},
  publisher={IOP Publishing}
}

@article{chevalier82,
  title={Self-similar solutions for the interaction of stellar ejecta with an external medium},
  author={Chevalier, Roger A},
  journal={The Astrophysical Journal},
  volume={258},
  pages={790--797},
  year={1982}
}

@article{liu18,
  title={A Multiple Ejecta-circumstellar Medium Interaction Model and Its Implications for Superluminous Supernovae iPTF15esb and iPTF13dcc},
  author={Liu, Liang-Duan and Wang, Ling-Jun and Wang, Shan-Qin and Dai, Zi-Gao},
  journal={The Astrophysical Journal},
  volume={856},
  number={1},
  pages={59},
  year={2018},
  publisher={IOP Publishing}
}

@article{cappellaro97,
  title={SNIa light curves and radioactive decay},
  author={Cappellaro, E and Mazzali, PA and Benetti, S and Danziger, IJ and Turatto, M and Della Valle, M and Patat, F},
  journal={arXiv preprint astro-ph/9707016},
  year={1997}
}

@article{swartz95,
  title={Gamma-ray transfer and energy deposition in supernovae},
  author={Swartz, Douglas A and Sutherland, Peter G and Harkness, Robert P},
  journal={arXiv preprint astro-ph/9501005},
  year={1995}
}

@article{pastorello15a,
    author = {Pastorello, A. and Benetti, S. and Brown, P. J. and Tsvetkov, D. Y. and Inserra, C. and Taubenberger, S.},
    title = "{Massive stars exploding in a He-rich circumstellar medium – IV. Transitional Type Ibn supernovae}",
    journal = {Monthly Notices of the Royal Astronomical Society},
    volume = {449},
    number = {2},
    pages = {1921-1940},
    year = {2015},
    month = {03},
    issn = {0035-8711},
    doi = {10.1093/mnras/stu2745},
    url = {https://doi.org/10.1093/mnras/stu2745},
    eprint = {https://academic.oup.com/mnras/article-pdf/449/2/1921/18502373/stu2745.pdf},
}

@article{pastorello16,
  title={Massive stars exploding in a He-rich circumstellar medium--IX. SN 2014av, and characterization of Type Ibn SNe},
  author={Pastorello, Andrea and Wang, X-F and Ciabattari, F and Bersier, D and Mazzali, PA and Gao, X and Xu, Z and Zhang, J-J and Tokuoka, S and Benetti, Stefano and others},
  journal={Monthly Notices of the Royal Astronomical Society},
  volume={456},
  number={1},
  pages={853--869},
  year={2016},
  publisher={Oxford University Press}
}

@article{wang21,
  title={ASASSN-14ms: the Most Energetic Known Explosion of a Type Ibn Supernova and its Physical Origin},
  author={Wang, Xiaofeng and Lin, Weili and Zhang, Jujia and Zhang, Tianmeng and Cai, Yongzhi and Zhang, Kaicheng and Filippenko, Alexei V and Graham, Melissa and Maeda, Keiichi and Mo, Jun and others},
  journal={arXiv preprint arXiv:2106.06690},
  year={2021}
}

@article{sanders13,
  title={PS1-12sk is a peculiar supernova from a He-rich progenitor system in a brightest cluster galaxy environment},
  author={Sanders, Nathan Edward and Soderberg, Alicia M and Foley, RJ and Chornock, R and Milisavljevic, Danny and Margutti, R and Drout, Maria Rebecca and Moe, M and Berger, Edo and Brown, WR and others},
  journal={The Astrophysical Journal},
  volume={769},
  number={1},
  pages={39},
  year={2013},
  publisher={IOP Publishing}
}

@article{pastorello15e,
  title={Massive stars exploding in a He-rich circumstellar medium--V. Observations of the slow-evolving SN Ibn OGLE-2012-SN-006},
  author={Pastorello, Andrea and Wyrzykowski, {\L} and Valenti, S and Prieto, JL and Koz{\l}owski, S and Udalski, A and Elias-Rosa, N and Morales-Garoffolo, A and Anderson, JP and Benetti, Stefano and others},
  journal={Monthly Notices of the Royal Astronomical Society},
  volume={449},
  number={2},
  pages={1941--1953},
  year={2015},
  publisher={Oxford University Press}
}

@article{valenti16,
  title={The diversity of Type II supernova versus the similarity in their progenitors},
  author={Valenti, S and Howell, DA and Stritzinger, MD and Graham, ML and Hosseinzadeh, G and Arcavi, I and Bildsten, L and Jerkstrand, A and McCully, C and Pastorello, Andrea and others},
  journal={Monthly Notices of the Royal Astronomical Society},
  volume={459},
  number={4},
  pages={3939--3962},
  year={2016},
  publisher={Oxford University Press}
}

@article{faran18,
  title={The evolution of temperature and bolometric luminosity in Type II supernovae},
  author={Faran, Tamar and Nakar, Ehud and Poznanski, Dovi},
  journal={Monthly Notices of the Royal Astronomical Society},
  volume={473},
  number={1},
  pages={513--537},
  year={2018},
  publisher={Oxford University Press}
}

@article{sutherland84,
  title={Models for Type I supernovae-Partially incinerated white dwarfs},
  author={Sutherland, Peter G and Wheeler, J Craig},
  journal={The Astrophysical Journal},
  volume={280},
  pages={282--297},
  year={1984}
}

@article{decayprop,
  title={The properties of NI to CO to Fe decay},
  author={Nadyozhin, DK},
  journal={The Astrophysical Journal Supplement Series},
  volume={92},
  pages={527--531},
  year={1994}
}

@article{matzner99,
  title={The expulsion of stellar envelopes in core-collapse supernovae},
  author={Matzner, Christopher D and McKee, Christopher F},
  journal={The Astrophysical Journal},
  volume={510},
  number={1},
  pages={379},
  year={1999},
  publisher={IOP Publishing}
}

@article{emcee,
  title={emcee: the MCMC hammer},
  author={Foreman-Mackey, Daniel and Hogg, David W and Lang, Dustin and Goodman, Jonathan},
  journal={Publications of the Astronomical Society of the Pacific},
  volume={125},
  number={925},
  pages={306},
  year={2013},
  publisher={IOP Publishing}
}

@article{dynesty,
  title={DYNESTY: a dynamic nested sampling package for estimating Bayesian posteriors and evidences},
  author={Speagle, Joshua S},
  journal={Monthly Notices of the Royal Astronomical Society},
  volume={493},
  number={3},
  pages={3132--3158},
  year={2020},
  publisher={Oxford University Press}
}

@article{bolmod, 
    title={Tomariebenami/Bolometric_Modelling: Initial Release},
    DOI={10.5281/zenodo.5834661},
    publisher={Zenodo},
    author={Tom Ben-Ami},
    year={2022}
}

@article{hosseinzadeh19,
  title={Type Ibn supernovae may not all come from massive stars},
  author={Hosseinzadeh, Griffin and McCully, Curtis and Zabludoff, Ann I and Arcavi, Iair and French, K Decker and Howell, D Andrew and Berger, Edo and Hiramatsu, Daichi},
  journal={The Astrophysical Journal Letters},
  volume={871},
  number={1},
  pages={L9},
  year={2019},
  publisher={IOP Publishing}
}

@article{foley07,
  title={SN 2006jc: a Wolf-Rayet star exploding in a dense He-rich circumstellar medium},
  author={Foley, Ryan J and Smith, Nathan and Ganeshalingam, Mohan and Li, Weidong and Chornock, Ryan and Filippenko, Alexei V},
  journal={The Astrophysical Journal Letters},
  volume={657},
  number={2},
  pages={L105},
  year={2007},
  publisher={IOP Publishing}
}

@ARTICLE{vallely18,
       author = {{Vallely}, P.~J. and {Prieto}, J.~L. and {Stanek}, K.~Z. and {Kochanek}, C.~S. and {Sukhbold}, T. and {Bersier}, D. and {Brown}, J.~S. and {Chen}, P. and {Dong}, S. and {Falco}, E. and {Berlind}, P. and {Calkins}, M. and {Koff}, R.~A. and {Kiyota}, S. and {Brimacombe}, J. and {Shappee}, B.~J. and {Holoien}, T.~W. -S. and {Thompson}, T.~A. and {Stritzinger}, M.~D.},
        title = "{The highly luminous Type Ibn supernova ASASSN-14ms}",
      journal = {\mnras},
         year = 2018,
        month = apr,
       volume = {475},
       number = {2},
        pages = {2344-2354},
          doi = {10.1093/mnras/stx3303},
archivePrefix = {arXiv},
       eprint = {1711.00862},
 primaryClass = {astro-ph.HE},
       adsurl = {https://ui.adsabs.harvard.edu/abs/2018MNRAS.475.2344V}
}

@article{chassagne00,
  title={Supernova 2000er in Pgc 9132},
  author={Chassagne, R},
  journal={International Astronomical Union Circular},
  volume={7528},
  pages={1},
  year={2000}
}

@article{nakano06,
  title={Possible supernova in UGC 4904},
  author={Nakano, S and Itagaki, K and Puckett, T and Gorelli, R},
  journal={Central Bureau Electronic Telegrams},
  volume={666},
  pages={1},
  year={2006}
}

@article{yusa15,
  title={Supernova 2015G in NGC 6951= Psn J20372558+ 6607115},
  author={Yusa, T and Buczynski, D and Noguchi, T and Nakano, S and Kiyota, S and Masi, G and Ayani, K and Foley, RJ and Zheng, W and Filippenko, AV and others},
  journal={Central Bureau Electronic Telegrams},
  volume={4087},
  pages={1},
  year={2015}
}

@article{foley15,
  title={Spectroscopic Classifications of PSN J20372558+ 6607115 with Lick 3-m Reflector},
  author={Foley, RJ and Zheng, W and Filippenko, AV and Van Dyk, SD},
  journal={The Astronomer's Telegram},
  volume={7298},
  pages={1},
  year={2015}
}

@article{polshaw14,
  title={PESSTO spectroscopic classification of optical transients},
  author={Polshaw, J and Benitez, S and Nicholl, M and Smartt, SJ and Fraser, M and Elias-Rosa, N and Anderson, J and Benetti, S and Pastorello, A and Inserra, C and others},
  journal={The Astronomer's Telegram},
  volume={6089},
  pages={1},
  year={2014}
}

@article{shivvers16,
  title={SN 2015U: a rapidly evolving and luminous Type Ibn supernova},
  author={Shivvers, Isaac and Zheng, WeiKang and Mauerhan, Jon and Kleiser, Io KW and Van Dyk, Schuyler D and Silverman, Jeffrey M and Graham, Melissa L and Kelly, Patrick L and Filippenko, Alexei V and Kumar, Sahana},
  journal={Monthly Notices of the Royal Astronomical Society},
  volume={461},
  number={3},
  pages={3057--3074},
  year={2016},
  publisher={Oxford University Press}
}

@article{dintinjana11s,
  title={Supernova 2011hw= Psn J22261454+ 3412591},
  author={Dintinjana, B and Mikuz, H and Skvarc, J and Koff, RA and Valenti, S and Pastorello, A and Benetti, S and Tomasella, L and Bufano, F and Ochner, P},
  journal={Central Bureau Electronic Telegrams},
  volume={2906},
  pages={1},
  year={2011}
}

@article{ochner15,
  title={Asiago spectroscopic classification of PSN J07285387+ 3349106 in NGC 2388},
  author={Ochner, P and Benetti, S and Pastorello, A and Cappellaro, E and Elias-Rosa, N and Tartaglia, L and Terreran, G and Tomasella, L and Turatto, M and Patat, F},
  journal={The Astronomer's Telegram},
  volume={7105},
  pages={1},
  year={2015}
}

@article{sanders03,
  title={The IRAS revised bright galaxy sample},
  author={Sanders, DB and Mazzarella, JM and Kim, D-C and Surace, JA and Soifer, BT},
  journal={The Astronomical Journal},
  volume={126},
  number={4},
  pages={1607},
  year={2003},
  publisher={IOP Publishing}
}

@article{ben-ami2023,
  title={The Type Ibn Supernova 2019kbj: Indications for Diversity in Type Ibn Supernova Progenitors},
  author={Ben-Ami, Tom and Arcavi, Iair and Newsome, Megan and Farah, Joseph and Pellegrino, Craig and Terreran, Giacomo and Burke, Jamison and Hosseinzadeh, Griffin and McCully, Curtis and Hiramatsu, Daichi and others},
  journal={The Astrophysical Journal},
  volume={946},
  number={1},
  pages={30},
  year={2023},
  publisher={IOP Publishing}
}

@article{gangopadhyay22,
  title={Evolution of a Peculiar Type Ibn Supernova SN 2019wep},
  author={Gangopadhyay, Anjasha and Misra, Kuntal and Hosseinzadeh, Griffin and Arcavi, Iair and Pellegrino, Craig and Wang, Xiaofeng and Howell, D Andrew and Burke, Jamison and Zhang, Jujia and Kawabata, Koji and others},
  journal={The Astrophysical Journal},
  volume={930},
  number={2},
  pages={127},
  year={2022},
  publisher={IOP Publishing}
}

@misc{tonry19,
  title={Transient Name Server Discovery Report},
  author={Tonry, J and Denneau, L and Heinze, A and others},
  year={2019},
  publisher={IAU Supernova Working Group}
}

@misc{burke19,
  title={Transient Name Server Classification Report},
  author={Burke, J and Howell, DA and Arcavi, I and Hiramatsu, D and Mccully, C and Valenti, S},
  year={2019},
  publisher={TNS,}
}

@article{Disc23emq,
       author = {{Tonry}, J. and {Denneau}, L. and {Weiland}, H. and {Lawrence}, A. and {Siverd}, R. and {Erasmus}, N. and {Koorts}, W. and {Anderson}, J. and {Jordan}, A. and {Suc}, V. and {Smith}, K.~W. and {Srivastav}, S. and {Young}, D.~R. and {Smartt}, S.~J. and {Gillanders}, J. and {Fulton}, M. and {McCollum}, M. and {Moore}, T. and {Weston}, J. and {Shingles}, L. and {Rest}, A. and {Chen}, T.~W. and {Nicholl}, M. and {Stubbs}, C. and {Sommer}, J. and {Rhodes}, L. and {Andersson}, A.},
        title = "{ATLAS Transient Discovery Report for 2023-04-02}",
      journal = {Transient Name Server Discovery Report},
         year = 2023,
        month = apr,
       volume = {2023-698},
        pages = {1},
       adsurl = {https://ui.adsabs.harvard.edu/abs/2023TNSTR.698....1T},
}

@article{02aqdisc,
       author = {{Martin}, P. and {Li}, W.~D. and {Qiu}, Y.~L. and {West}, D.},
        title = "{Supernova 2002ao in UGC 9299}",
      journal = {\iaucirc},
         year = 2002,
        month = jan,
       volume = {7809},
        pages = {3},
       adsurl = {https://ui.adsabs.harvard.edu/abs/2002IAUC.7809....3M}
}

@article{14bkdisc,
       author = {{Morokuma}, T. and {Shibata}, T. and {Matsumoto}, E. and {Tsvetkov}, D. and {Pavlyuk}, N. and {Fukuda}, S. and {Tominaga}, N. and {Tanaka}, M. and {Stritzinger}, M. and {Hsiao}, E. and {Taddia}, F. and {Pastorello}, A.},
        title = "{Supernova 2014bk}",
      journal = {Central Bureau Electronic Telegrams},
         year = 2014,
        month = jun,
       volume = {3894},
        pages = {1},
       adsurl = {https://ui.adsabs.harvard.edu/abs/2014CBET.3894....1M},
}

@article{14avdisc,
       author = {{Xu}, Zhijian and {Gao}, Xing and {Ciabattari}, F. and {Mazzoni}, E. and {Luppi}, Federica and {Buzzi}, Luca and {Masi}, G. and {Nocentini}, F. and {Schmeer}, P. and {Zhang}, J. -J. and {Wang}, X. -F.},
        title = "{Supernova 2014av in UGC 4713 = Psn J09002002+5229280}",
      journal = {Central Bureau Electronic Telegrams},
         year = 2014,
        month = may,
       volume = {3865},
        pages = {1},
       adsurl = {https://ui.adsabs.harvard.edu/abs/2014CBET.3865....1X},
}

@article{19wepdisc,
       author = {{Zhang}, J. and {Xin}, Y. and {Wang}, X.},
        title = "{Transient Classification Report for 2019-01-10}",
      journal = {Transient Name Server Classification Report},
         year = 2019,
        month = jan,
       volume = {2019-70},
        pages = {1},
       adsurl = {https://ui.adsabs.harvard.edu/abs/2019TNSCR..70....1Z}
}

@article{wang23,
      title={A Low-Mass Helium Star Progenitor Model for the Type Ibn SN 2020nxt}, 
      author={Qinan Wang and Anika Goel and Luc Dessart and Ori D. Fox and Melissa Shahbandeh and Sofia Rest and Armin Rest and Jose H. Groh and Andrew Allan and Claes Fransson and Nathan Smith and Griffin Hosseinzadeh and Alexei V. Filippenko and Jennifer Andrews},
      year={2023},
      eprint={2305.05015},
      archivePrefix={arXiv},
      primaryClass={astro-ph.HE}
}

@article{Reguitti22,
   title={SN 2021foa, a transitional event between a Type IIn (SN 2009ip-like) and a Type Ibn supernova},
   volume={662},
   ISSN={1432-0746},
   url={http://dx.doi.org/10.1051/0004-6361/202243340},
   DOI={10.1051/0004-6361/202243340},
   journal={Astronomy \&amp; Astrophysics},
   publisher={EDP Sciences},
   author={Reguitti, A. and Pastorello, A. and Pignata, G. and Fraser, M. and Stritzinger, M. D. and Brennan, S. J. and Cai, Y.-Z. and Elias-Rosa, N. and Fugazza, D. and Gutierrez, C. P. and Kankare, E. and Kotak, R. and Lundqvist, P. and Mazzali, P. A. and Moran, S. and Salmaso, I. and Tomasella, L. and Valerin, G. and Kuncarayakti, H.},
   year={2022},
   month=jun, pages={L10} }

@book{jeffreys98,
  title={The theory of probability},
  author={Jeffreys, Harold},
  year={1998},
  publisher={OuP Oxford}
}

@article{jin23,
  title={Optical color of Type Ib and Ic supernovae and implications for their progenitors},
  author={Jin, Harim and Yoon, Sung-Chul and Blinnikov, Sergei},
  journal={The Astrophysical Journal},
  volume={950},
  number={1},
  pages={44},
  year={2023},
  publisher={IOP Publishing}
}

@article{barbarino21,
  title={Type Ic supernovae from the (intermediate) Palomar Transient Factory},
  author={Barbarino, Cristina and Sollerman, Jesper and Taddia, Francesco and Fremling, C and Karamehmetoglu, E and Arcavi, I and Gal-Yam, A and Laher, R and Schulze, S and Wozniak, P and others},
  journal={Astronomy \& Astrophysics},
  volume={651},
  pages={A81},
  year={2021},
  publisher={EDP Sciences}
}

@article{disc20nxt,
       author = {{Tonry}, J. and {Denneau}, L. and {Heinze}, A. and {Weiland}, H. and {Flewelling}, H. and {Stalder}, B. and {Rest}, A. and {Stubbs}, C. and {Smith}, K.~W. and {Smartt}, S.~J. and {Young}, D.~R. and {Srivastav}, S. and {McBrien}, O. and {O'Neill}, D. and {Clark}, P. and {Fulton}, M. and {Gillanders}, J. and {Dobson}, M. and {Chen}, T.~W. and {Wright}, D.~E. and {Anderson}, J. and {Townsend}, A.},
        title = "{ATLAS Transient Discovery Report for 2020-07-03}",
      journal = {Transient Name Server Discovery Report},
         year = 2020,
        month = jul,
       volume = {2020-2022},
        pages = {1},
       adsurl = {https://ui.adsabs.harvard.edu/abs/2020TNSTR2022....1T},
}

@article{class20nxt,
       author = {{Srivastav}, S. and {Smartt}, S.~J. and {McBrien}, O. and {Smith}, K.~W. and {Young}, D.~R. and {Gillanders}, J.},
        title = "{Transient Classification Report for 2020-07-15}",
      journal = {Transient Name Server Classification Report},
         year = 2020,
        month = jul,
       volume = {2020-2148},
        pages = {1},
       adsurl = {https://ui.adsabs.harvard.edu/abs/2020TNSCR2148....1S},
}

@article{disc21foa,
       author = {{Stanek} K. Z., & {Kochanek} C. S.},
      journal = {TNS Transient Report},
         year = 2021,
        month = mar,
       volume = {767},
}

@article{class21foa,
       author = {{Angus}, C.},
        title = "{YSE Transient Classification Report for 2021-04-09}",
      journal = {Transient Name Server Classification Report},
         year = 2021,
        month = apr,
       volume = {2021-1133},
        pages = {1-1133},
       adsurl = {https://ui.adsabs.harvard.edu/abs/2021TNSCR1133....1A},
}

@article{dist15ed,
       author = {{Fernandez}, J.~M. and {Holoien}, T.~W. -S. and {Stanek}, K.~Z. and {Kochanek}, C.~S. and {Danilet}, A.~B. and {Simonian}, G. and {Basu}, U. and {Goss}, N. and {Beacom}, J.~F. and {Thompson}, T.~A. and {Shappee}, B.~J. and {Prieto}, J.~L. and {Bersier}, D. and {Dong}, Subo and {Wozniak}, P.~R. and {Falco}, E. and {Brimacombe}, J. and {Szczygiel}, D. and {Pojmanski}, G. and {Krannich}, G. and {Kiyota}, S. and {Nicholls}, B. and {Wiethoff}, W.},
        title = "{ASAS-SN Discovery of A Probable Supernova in PGC 059030}",
      journal = {The Astronomer's Telegram},
         year = 2015,
        month = mar,
       volume = {7163},
        pages = {1},
       adsurl = {https://ui.adsabs.harvard.edu/abs/2015ATel.7163....1F},
}

@article{noebauer15,
  title={Asiago classification of PS15mb and ASASSN},
  author={Noebauer, U and Ishida, E and Taubenberger, S and Tomasella, L and Ochner, P and Benetti, S and Cappellaro, E and Elias-Rosa, N and Pastorello, A and Tartaglia, L and others},
  journal={The Astronomer's Telegram},
  volume={7219},
  pages={1},
  year={2015}
}

@article{pastorello15c,
  title={Massive stars exploding in a He-rich circumstellar medium--VII. The metamorphosis of ASASSN-from a narrow line Type Ibn to a normal Type Ib Supernova},
  author={Pastorello, Andrea and Prieto, JL and Elias-Rosa, N and Bersier, D and Hosseinzadeh, G and Morales-Garoffolo, A and Noebauer, UM and Taubenberger, S and Tomasella, Lina and Kochanek, CS and others},
  journal={Monthly Notices of the Royal Astronomical Society},
  volume={453},
  number={4},
  pages={3649--3661},
  year={2015},
  publisher={Oxford University Press}
}

@article{sharon20,
    author = {Sharon, Amir and Kushnir, Doron},
    title = "{The γ-ray deposition histories of core-collapse supernovae}",
    journal = {Monthly Notices of the Royal Astronomical Society},
    volume = {496},
    number = {4},
    pages = {4517-4545},
    year = {2020},
    month = {06},
    issn = {0035-8711},
    doi = {10.1093/mnras/staa1745},
    url = {https://doi.org/10.1093/mnras/staa1745},
    eprint = {https://academic.oup.com/mnras/article-pdf/496/4/4517/33503302/staa1745.pdf},
}

@article{galacticrecal,
  title={Measuring reddening with Sloan Digital Sky Survey stellar spectra and recalibrating SFD},
  author={Schlafly, Edward F and Finkbeiner, Douglas P},
  journal={The Astrophysical Journal},
  volume={737},
  number={2},
  pages={103},
  year={2011},
  publisher={IOP Publishing}
}

@article{galacticsurvey,
  title={Maps of dust infrared emission for use in estimation of reddening and cosmic microwave background radiation foregrounds},
  author={Schlegel, David J and Finkbeiner, Douglas P and Davis, Marc},
  journal={The Astrophysical Journal},
  volume={500},
  number={2},
  pages={525},
  year={1998},
  publisher={IOP Publishing}
}

@ARTICLE{Chevalier1981,
       author = {{Chevalier}, R.~A.},
        title = "{Exploding white dwarf models for type I SN.}",
      journal = {\apj},
         year = 1981,
        month = may,
       volume = {246},
        pages = {267-277},
          doi = {10.1086/158920},
       adsurl = {https://ui.adsabs.harvard.edu/abs/1981ApJ...246..267C}
}

@article{katz13,
  title={An exact integral relation between the Ni56 mass and the bolometric light curve of a type Ia supernova},
  author={Katz, Boaz and Kushnir, Doron and Dong, Subo},
  journal={arXiv preprint arXiv:1301.6766},
  year={2013}
}

@article{SN14av_class,
       author = {{Xu}, Zhijian and {Gao}, Xing and {Ciabattari}, F. and {Mazzoni}, E. and {Luppi}, Federica and {Buzzi}, Luca and {Masi}, G. and {Nocentini}, F. and {Schmeer}, P. and {Zhang}, J. -J. and {Wang}, X. -F.},
        title = "{Supernova 2014av in UGC 4713 = Psn J09002002+5229280}",
      journal = {Central Bureau Electronic Telegrams},
         year = 2014,
        month = may,
       volume = {3865},
        pages = {1},
       adsurl = {https://ui.adsabs.harvard.edu/abs/2014CBET.3865....1X}
}

@article{Shappee14,
       author = {{Shappee}, B.~J. and {Prieto}, J.~L. and {Grupe}, D. and {Kochanek}, C.~S. and {Stanek}, K.~Z. and {De Rosa}, G. and {Mathur}, S. and {Zu}, Y. and {Peterson}, B.~M. and {Pogge}, R.~W. and {Komossa}, S. and {Im}, M. and {Jencson}, J. and {Holoien}},
        title = "{The Man behind the Curtain: X-Rays Drive the UV through NIR Variability in the 2013 Active Galactic Nucleus Outburst in NGC 2617}",
      journal = {\apj},
         year = 2014,
        month = jun,
       volume = {788},
       number = {1},
        pages = {48},
          doi = {10.1088/0004-637X/788/1/48},
}

@article{holoien17,
       author = {{Holoien}, T.~W. -S. and {Stanek}, K.~Z. and {Kochanek}, C.~S. and {Shappee}, B.~J. and {Prieto}, J.~L. and {Brimacombe}, J. and {Bersier}, D. and {Bishop}, D.~W. and {Dong}, Subo and {Brown}, J.~S. and {Danilet}, A.~B. and {Simonian}, G.~V. and {Basu}, U. and {Beacom}, J.~F. and {Falco}, E. and {Pojmanski}, G. and {Skowron}, D.~M. and {Wo{\'z}niak}, P.~R. and {{\'A}vila}, C.~G. and {Conseil}, E. and {Contreras}, C. and {Cruz}, I. and {Fern{\'a}ndez}, J.~M. and {Koff}, R.~A. and {Guo}, Zhen and {Herczeg}, G.~J. and {Hissong}, J. and {Hsiao}, E.~Y. and {Jose}, J. and {Kiyota}, S. and {Long}, Feng and {Monard}, L.~A.~G. and {Nicholls}, B. and {Nicolas}, J. and {Wiethoff}, W.~S.},
        title = "{The ASAS-SN bright supernova catalogue - I. 2013-2014}",
      journal = {\mnras},
         year = 2017,
        month = jan,
       volume = {464},
       number = {3},
        pages = {2672-2686},
          doi = {10.1093/mnras/stw2273},
archivePrefix = {arXiv},
       eprint = {1604.00396},
 primaryClass = {astro-ph.HE},}

@article{SN23emqclass,
       author = {{Pursiainen}, M. and {Leloudas}, G.},
        title = "{Follow-up observations of Type Icn SN 2023emq: transition to a Type Ibn SN}",
      journal = {Transient Name Server AstroNote},
         year = 2023,
        month = apr,
       volume = {88},
        pages = {1},
       adsurl = {https://ui.adsabs.harvard.edu/abs/2023TNSAN..88....1P}
}

@article{pursiainen23,
  title={SN 2023emq: A flash-ionized Ibn supernova with possible C iii emission},
  author={Pursiainen, M and Leloudas, G and Schulze, Steve and Charalampopoulos, P and Angus, CR and Anderson, JP and Bauer, F and Chen, T-W and Galbany, L and Gromadzki, M and others},
  journal={The Astrophysical Journal Letters},
  volume={959},
  number={1},
  pages={L10},
  year={2023},
  publisher={IOP Publishing}
}

@article{gorbikov14,
  title={iPTF13beo: the double-peaked light curve of a Type Ibn supernova discovered shortly after explosion},
  author={Gorbikov, Evgeny and Gal-Yam, Avishay and Ofek, Eran O and Vreeswijk, Paul M and Nugent, Peter E and Chotard, Nicolas and Kulkarni, Shrinivas R and Cao, Yi and De Cia, Annalisa and Yaron, Ofer and others},
  journal={Monthly Notices of the Royal Astronomical Society},
  volume={443},
  number={1},
  pages={671--677},
  year={2014},
  publisher={Oxford University Press}
}

@article{OGLE12_disc,
       author = {{Wyrzykowski}, L. and {Udalski}, A. and {Kozlowski}, S.},
        title = "{18 supernovae candidates detected by the OGLE-IV survey}",
      journal = {The Astronomer's Telegram},
         year = 2012,
        month = oct,
       volume = {4495},
        pages = {1},
       adsurl = {https://ui.adsabs.harvard.edu/abs/2012ATel.4495....1W}
}

@article{OGLE12_class,
       author = {{Prieto}, J.~L. and {Morrell}, N.},
        title = "{Spectroscopic classification of optical transients at Las Campanas Observatory}",
      journal = {The Astronomer's Telegram},
         year = 2013,
        month = jan,
       volume = {4734},
        pages = {1},
       adsurl = {https://ui.adsabs.harvard.edu/abs/2013ATel.4734....1P}
}

@article{2019TNSTR.104....1I,
       author = {{Itagaki}, K.},
        title = "{Transient Discovery Report for 2019-01-17}",
      journal = {Transient Name Server Discovery Report},
         year = 2019,
        month = jan,
       volume = {2019-104},
        pages = {1},
       adsurl = {https://ui.adsabs.harvard.edu/abs/2019TNSTR.104....1I}
}

@article{moriya2016circumstellar,
  title={Circumstellar and explosion properties of Type Ibn supernovae},
  author={Moriya, Takashi J and Maeda, Keiichi},
  journal={The Astrophysical Journal},
  volume={824},
  number={2},
  pages={100},
  year={2016},
  publisher={IOP Publishing}
}

@article{ouchi2021stripped,
  title={Are Stripped Envelope Supernovae Really Deficient in 56Ni?},
  author={Ouchi, Ryoma and Maeda, Keiichi and Anderson, Joseph P and Sawada, Ryo},
  journal={The Astrophysical Journal},
  volume={922},
  number={2},
  pages={141},
  year={2021},
  publisher={IOP Publishing}
}

@article{gangopadhyay2025sn,
  title={SN 2021foa: the bridge between SN IIn and Ibn},
  author={Gangopadhyay, Anjasha and Dukiya, Naveen and Moriya, Takashi J and Tanaka, Masaomi and Maeda, Keiichi and Howell, D Andrew and Singh, Mridweeka and Singh, Avinash and Sollerman, Jesper and Kawabata, Koji S and others},
  journal={Monthly Notices of the Royal Astronomical Society},
  volume={537},
  number={3},
  pages={2898--2917},
  year={2025},
  publisher={Oxford University Press}
}

@article{strotjohann2021bright,
  title={Bright, months-long stellar outbursts announce the explosion of interaction-powered supernovae},
  author={Strotjohann, Nora L and Ofek, Eran O and Gal-Yam, Avishay and Bruch, Rachel and Schulze, Steve and Shaviv, Nir and Sollerman, Jesper and Filippenko, Alexei V and Yaron, Ofer and Fremling, Christoffer and others},
  journal={The Astrophysical Journal},
  volume={907},
  number={2},
  pages={99},
  year={2021},
  publisher={The American Astronomical Society}
}

@ARTICLE{astropy,
       author = {{Astropy Collaboration} and {Price-Whelan}, Adrian M. and {Lim}, Pey Lian and {Earl}, Nicholas and {Starkman}, Nathaniel and {Bradley}, Larry and {Shupe}, David L. and {Patil}, Aarya A. and {Corrales}, Lia and {Brasseur}, C.~E. and {N{\"o}the}, Maximilian and {Donath}, Axel and {Tollerud}, Erik and {Morris}, Brett M. and {Ginsburg}, Adam and {Vaher}, Eero and {Weaver}, Benjamin A. and {Tocknell}, James and {Jamieson}, William and {van Kerkwijk}, Marten H. and {Robitaille}, Thomas P. and {Merry}, Bruce and {Bachetti}, Matteo and {G{\"u}nther}, H. Moritz and {Aldcroft}, Thomas L. and {Alvarado-Montes}, Jaime A. and {Archibald}, Anne M. and {B{\'o}di}, Attila and {Bapat}, Shreyas and {Barentsen}, Geert and {Baz{\'a}n}, Juanjo and {Biswas}, Manish and {Boquien}, M{\'e}d{\'e}ric and {Burke}, D.~J. and {Cara}, Daria and {Cara}, Mihai and {Conroy}, Kyle E. and {Conseil}, Simon and {Craig}, Matthew W. and {Cross}, Robert M. and {Cruz}, Kelle L. and {D'Eugenio}, Francesco and {Dencheva}, Nadia and {Devillepoix}, Hadrien A.~R. and {Dietrich}, J{\"o}rg P. and {Eigenbrot}, Arthur Davis and {Erben}, Thomas and {Ferreira}, Leonardo and {Foreman-Mackey}, Daniel and {Fox}, Ryan and {Freij}, Nabil and {Garg}, Suyog and {Geda}, Robel and {Glattly}, Lauren and {Gondhalekar}, Yash and {Gordon}, Karl D. and {Grant}, David and {Greenfield}, Perry and {Groener}, Austen M. and {Guest}, Steve and {Gurovich}, Sebastian and {Handberg}, Rasmus and {Hart}, Akeem and {Hatfield-Dodds}, Zac and {Homeier}, Derek and {Hosseinzadeh}, Griffin and {Jenness}, Tim and {Jones}, Craig K. and {Joseph}, Prajwel and {Kalmbach}, J. Bryce and {Karamehmetoglu}, Emir and {Ka{\l}uszy{\'n}ski}, Miko{\l}aj and {Kelley}, Michael S.~P. and {Kern}, Nicholas and {Kerzendorf}, Wolfgang E. and {Koch}, Eric W. and {Kulumani}, Shankar and {Lee}, Antony and {Ly}, Chun and {Ma}, Zhiyuan and {MacBride}, Conor and {Maljaars}, Jakob M. and {Muna}, Demitri and {Murphy}, N.~A. and {Norman}, Henrik and {O'Steen}, Richard and {Oman}, Kyle A. and {Pacifici}, Camilla and {Pascual}, Sergio and {Pascual-Granado}, J. and {Patil}, Rohit R. and {Perren}, Gabriel I. and {Pickering}, Timothy E. and {Rastogi}, Tanuj and {Roulston}, Benjamin R. and {Ryan}, Daniel F. and {Rykoff}, Eli S. and {Sabater}, Jose and {Sakurikar}, Parikshit and {Salgado}, Jes{\'u}s and {Sanghi}, Aniket and {Saunders}, Nicholas and {Savchenko}, Volodymyr and {Schwardt}, Ludwig and {Seifert-Eckert}, Michael and {Shih}, Albert Y. and {Jain}, Anany Shrey and {Shukla}, Gyanendra and {Sick}, Jonathan and {Simpson}, Chris and {Singanamalla}, Sudheesh and {Singer}, Leo P. and {Singhal}, Jaladh and {Sinha}, Manodeep and {Sip{\H{o}}cz}, Brigitta M. and {Spitler}, Lee R. and {Stansby}, David and {Streicher}, Ole and {{\v{S}}umak}, Jani and {Swinbank}, John D. and {Taranu}, Dan S. and {Tewary}, Nikita and {Tremblay}, Grant R. and {de Val-Borro}, Miguel and {Van Kooten}, Samuel J. and {Vasovi{\'c}}, Zlatan and {Verma}, Shresth and {de Miranda Cardoso}, Jos{\'e} Vin{\'\i}cius and {Williams}, Peter K.~G. and {Wilson}, Tom J. and {Winkel}, Benjamin and {Wood-Vasey}, W.~M. and {Xue}, Rui and {Yoachim}, Peter and {Zhang}, Chen and {Zonca}, Andrea and {Astropy Project Contributors}},
        title = "{The Astropy Project: Sustaining and Growing a Community-oriented Open-source Project and the Latest Major Release (v5.0) of the Core Package}",
      journal = {\apj},
         year = 2022,
        month = aug,
       volume = {935},
       number = {2},
          eid = {167},
        pages = {167},
          doi = {10.3847/1538-4357/ac7c74},
archivePrefix = {arXiv},
       eprint = {2206.14220},
 primaryClass = {astro-ph.IM},
       adsurl = {https://ui.adsabs.harvard.edu/abs/2022ApJ...935..167A}
}

@article{wang24nxt,
  title={A low-mass helium star progenitor model for the Type Ibn SN 2020nxt},
  author={Wang, Qinan and Goel, Anika and Dessart, Luc and Fox, Ori D and Shahbandeh, Melissa and Rest, Sofia and Rest, Armin and Groh, Jose H and Allan, Andrew and Fransson, Claes and others},
  journal={Monthly Notices of the Royal Astronomical Society},
  volume={530},
  number={4},
  pages={3906--3923},
  year={2024},
  publisher={Oxford University Press}
}

@article{dessart2022helium,
  title={Helium stars exploding in circumstellar material and the origin of Type Ibn supernovae},
  author={Dessart, Luc and Hillier, D John and Kuncarayakti, Hanindyo},
  journal={Astronomy \& Astrophysics},
  volume={658},
  pages={A130},
  year={2022},
  publisher={EDP Sciences}
}

@article{dong24,
  title={SN2023fyq: A Type Ibn Supernova with Long-standing Precursor Activity Due to Binary Interaction},
  author={Dong, Yize and Tsuna, Daichi and Valenti, Stefano and Sand, David J and Andrews, Jennifer E and Bostroem, K Azalee and Hosseinzadeh, Griffin and Hoang, Emily and Jha, Saurabh W and Janzen, Daryl and others},
  journal={The Astrophysical Journal},
  volume={977},
  number={2},
  pages={254},
  year={2024},
  publisher={The American Astronomical Society}
}

@article{farias2026characterization,
  title={Characterization of Type Ibn Supernovae},
  author={Farias, D and Gall, C and Villar, VA and Auchettl, K and de Soto, KM and Gagliano, A and Hoogendam, WB and Narayan, G and Sedgewick, A and Yadavalli, SK and others},
  journal={Astronomy \& Astrophysics},
  volume={708},
  pages={A270},
  year={2026},
  publisher={EDP Sciences}
}
\bibliographystyle{aasjournalv7}

\end{document}